\pdfoutput=1
\documentclass[11pt,letterpaper]{article}

\usepackage[letterpaper,margin=1in]{geometry}
\usepackage{setspace}
\usepackage{graphicx}
\usepackage{amsmath}
\usepackage{amssymb}
\usepackage{amsthm}
\usepackage{bbm}
\usepackage{booktabs}
\usepackage{dcolumn}
\newcolumntype{d}{D{.}{.}{-1}}
\usepackage{longtable}
\usepackage{float}
\usepackage{placeins}
\usepackage{rotating}
\usepackage{caption}
\DeclareCaptionLabelSeparator{periodspace}{\textbf{.}\quad}
\usepackage{etoolbox}
\AtBeginEnvironment{table}{\setstretch{1}}
\AtBeginEnvironment{figure}{\setstretch{1}}
\AtBeginEnvironment{sidewaysfigure}{\setstretch{1}}
\AtBeginEnvironment{longtable}{\setstretch{1}}

\usepackage{titlesec}
\titleformat*{\section}{\normalfont\Large\bfseries\setstretch{1}\raggedright}
\titleformat*{\subsection}{\normalfont\large\bfseries\setstretch{1}\raggedright}
\titleformat*{\subsubsection}{\normalfont\normalsize\bfseries\setstretch{1}\raggedright}

\usepackage{url}
\usepackage[authoryear]{natbib}
\bibpunct{(}{)}{;}{a}{,}{,}

\usepackage[hidelinks]{hyperref}
\hypersetup{
  pdftitle={Design Calibration and Finite-Sample Inference for Bayesian Response-Adaptive Randomization with Normal Outcomes and Unknown Variances},
  pdfauthor={Philipp Besendorfer, Sofia Villar, and Thomas Jaki}
}

\theoremstyle{plain}

\newtheorem{lemma}{Lemma}
\newtheorem{corollary}{Corollary}
\newtheorem{proposition}{Proposition}

\newcommand{\simhead}[1]{\par\addvspace{\medskipamount}\noindent{\normalfont\normalsize\itshape #1}\par\nobreak\smallskip}

\title{Design Calibration and Finite-Sample Inference for\\
Bayesian Response-Adaptive Randomization with\\
Normal Outcomes and Unknown Variances}

\author{Philipp Besendorfer$^{1,*}$, Sof\'{\i}a Villar$^{2}$, and Thomas Jaki$^{1,2}$\\[0.6em]
\small $^{1}$Universit\"at Regensburg, Fakult\"at f\"ur Informatik und Data Science,\\
\small Bajuwarenstra\ss e~4, 93053~Regensburg, Deutschland\\
\small $^{2}$MRC Biostatistics Unit, University of Cambridge, East Forvie Building,\\
\small Forvie Site, Robinson Way, Cambridge CB2~0SR, United Kingdom\\[0.3em]
\small $^{*}$Corresponding author: \href{mailto:philipp.besendorfer01@gmail.com}{philipp.besendorfer01@gmail.com}}

\date{}

\begin{document}

{\setstretch{1}\maketitle}

\begin{abstract}
Bayesian response-adaptive randomization (BRAR) is one of the most widely used adaptive allocation paradigms in clinical trials, as it can substantially improve within-trial patient benefit. However, BRAR presents dual challenges in design and inference: tuning hyperparameters such as priors and burn-in often relies on ad hoc tricks, while standard hypothesis tests suffer from power loss or type~I error inflation. Focusing on two-arm BRAR trials with normal outcomes and unknown variances, we show that principled optimization directly resolves this design-calibration problem while pairing BRAR with finite-sample valid analysis methods. Specifically, we evaluate a simulation-calibrated allocation-probability (AP) test alongside a conditional randomization test and Welch's t-test. While Welch's t-test fails to control type~I error and pointwise-calibrated AP tests can inflate error under null-mean misspecification, we restore uniform finite-sample validity with prespecified confidence at the planning variance across an interval of common-mean nulls via a closed-form certificate combining exact binomial bounds with a sharp probit-Lipschitz bound. In a two-stage ``search-then-certify'' framework that maximizes expected patient benefit subject to power and error constraints, certified AP designs achieve higher patient benefit than randomization-test designs when uncertainty about the null mean is narrow, whereas randomization tests are preferable under wider uncertainty.
\end{abstract}


\medskip

\section{Introduction}

Clinical trials are essential to ensure that market access of new treatments is ethically justified and supported by reliable evidence on safety and efficacy. Within a trial, however, ethical questions also arise about how patients are allocated to treatments. Some response-adaptive randomization (RAR) designs update allocation probabilities during the study as evidence accumulates. This can increase patient benefit within the trial as a larger proportion of patients receive the better treatment \citep{Robertson2023}. At the same time, standard estimators may become biased, and classical tests can lose power or exceed their nominal type~I error rate \citep*{Simon2011, Thall2015}.

While several test procedures with asymptotic type~I error control have been proposed for RAR \citep*{BaldiAntogniniNovelliZagoraiou2021}, these asymptotic results often do not hold in clinical trial settings, where sample sizes are modest. According to \citet*{Baas2025}, approaches to controlling type~I error in finite samples within RAR designs fall into three categories: simulation-based tests \citep{Barnett2023, Deliu2025}, randomization tests \citep{Simon2011}, and an exact test for binary endpoints \citep*{Baas2025}. In simulation-based tests, the null distribution of the test statistic is approximated via Monte Carlo (MC) simulation under the experimental design \citep{Smith2018}, and the critical value is set to the $(1-\alpha)$-quantile of this distribution. Randomization tests instead rerandomize treatment assignments under the RAR mechanism while holding outcomes fixed, generating a null distribution that reflects the adaptive assignment \citep{Simon2011}.

Since allocation probabilities are updated based on observed outcomes, the adaptive randomization mechanism itself contains information about treatment effects. Recognizing this, recent contributions have incorporated these probabilities directly into the hypothesis-testing procedure. \citet{Barnett2023} proposed an AP test in the context of the forward-looking Gittins index and showed that power can be maintained even under aggressive adaptive randomization schemes. \citet{Deliu2025} extended the AP test to normal outcomes with known variances, established finite-sample and asymptotic error control, and demonstrated its effectiveness for Thompson sampling (TS), one of the most widely used Bayesian RAR (BRAR) algorithms \citep{Robertson2023}. Subsequent work compared generalized AP-test statistics under prespecified designs and reported further power gains for some forms of the test statistic \citep{Zetterstrom2026}.

Despite these advances, important limitations remain. Across the RAR literature binary endpoints have received the most attention, while normal outcomes with unknown variances are rarely studied despite their relevance in clinical trials. The AP test is no exception: existing work has addressed binary endpoints \citep{Barnett2023}, normal outcomes with known variances \citep{Deliu2025, Zetterstrom2026}, and exponential outcomes \citep{Zetterstrom2026}, leaving the unknown-variance normal case open.
In this paper, we therefore focus on these. We examine how BRAR parameter tuning affects the operating characteristics of RAR and develop a principled approach to optimizing these parameters, since these choices are in practice typically made ad hoc \citep{Robertson2023, Tang2025}. Whereas \citet{Pawel2026} avoid such ad hoc modifications by introducing a null hypothesis of equal effectiveness and averaging over models (null hypothesis BRAR), we instead retain standard BRAR and calibrate its design hyperparameters and inference. The main contributions are:
\begin{enumerate}
    \item We implement and evaluate AP testing for normal outcomes with unknown variances.
    \item We show that, under BRAR, AP tests can achieve the same power target as our motivating equal randomization (ER) design.
    \item We provide in-depth simulations of how design parameters affect power and patient benefit of the AP test, the randomization test, and Welch's $t$-test.
    \item We show that the AP test can notably inflate type~I error when the calibration null is violated.
    \item We extend its pointwise guarantee to an interval with a certificate that adapts the simulation guarantees of \citet*{Yang2022} using a sharp probit-scale Lipschitz bound \citep{Salman2019}.
    \item We calibrate BRAR parameters with a search-then-certify workflow to maximize patient benefit subject to type~I error control and a power target, complementing constrained optimization of adaptive designs \citetext{\citealp*{BaasBraaksmaBoucherie2025}; \citealp{young2026baton}}, and identify when AP tests are preferable to the randomization test.
\end{enumerate}

\section{Motivating Example}\label{sec:Motivating}
Consider the phase~2b trial designed to evaluate the efficacy and safety of Bexagliflozin, an orally administered sodium glucose co-transporter~2 inhibitor, in patients with type~2 diabetes \citep[][NCT02390050]{Theracos2015}. The trial planned to randomize $\sim$ 320 subjects equally across four study groups, 5, 10 or 20 mg of Bexagliflozin and placebo. Allowing for dropout, 70 evaluable subjects per group were needed to detect a placebo-corrected mean reduction of 0.5\% in HbA1c for the 20\,mg group with approximately 90\% power, using a two-sided $t$-test at the 5\% significance level and assuming normally distributed HbA1c changes with a pooled standard deviation of 0.9\%. Our evaluations are inspired by the data structure and design of this trial, with several simplifying assumptions to focus on methodology. Specifically, we restrict attention to two study groups (Bexagliflozin versus placebo), with 70 patients per group as in the original power calculation, using one-sided tests with type~I error rate of 2.5\%.

\section{The BRAR Framework}

\subsection{Defining the Family of BRAR Designs}
\label{sec:BRAR}
BRAR procedures update allocation probabilities according to posterior evidence for treatment superiority, an idea going back to \citet{Thompson1933}. Let $Y_{t,i}$ denote the outcome of patient $t$ assigned to arm $i \in \{0,1\}$, with an arm-specific outcome distribution. At time $t$, let $\mathcal{H}_{t-1}$ denote all previously observed outcomes and treatment assignments. In line with the motivating example we assume that lower outcomes indicate clinical improvement, and denote the posterior superiority probability of treatment arm~1 by $\pi_{t,1} = \Pr(\text{arm 1 superior} \mid \mathcal{H}_{t-1}, \theta)$, where $\theta$ collects the design hyperparameters fixed at the planning stage. In our evaluations, the Thall-Wathen transformed allocation probability $\pi^{c}_{t,1}$ \citep{Thall2007}, introduced below, is used. We make $\theta$ explicit in the notation to emphasize that these design choices shape the operating characteristics of a BRAR trial as much as the data-generating process itself. We distinguish two groups of hyperparameters within $\theta$:

\begin{itemize}
  \item \textbf{Prior parameters:}

  Each arm $i$ uses its own prior, since BRAR evaluates $\pi_{t,1}$ from arm-specific posteriors.
  \begin{itemize}
    \item \emph{Location parameter:}
    Center of the prior on the efficacy parameter under the chosen distribution (e.g.\ the mean for normally distributed outcomes).
    \item \emph{Effective sample size (ESS):} The number of hypothetical observations to which the prior of arm $i$ is equivalent under a chosen baseline analysis \citep*{Morita2008}.
  \end{itemize}
  The prior plays a dual role: it provides external information for Bayesian testing and influences the allocation procedure. Strong overestimation of effectiveness tends to promote early exploration, while strong underestimation accelerates exploitation. See Web Appendix~\ref{sec:appendixPriorMisspec} for examples.

  \item \textbf{Allocation control parameters:}

  These hyperparameters govern how $\pi_{t,1}$ is translated into an actual allocation rule.
  \begin{itemize}
    \item \emph{Burn-in ($N_{\mathrm{init}}$):} The number of initial patients allocated under ER before adaptation starts \citep[cf.][]{Gajewski2023}.
    \item \emph{$c$-parameter:} A tuning parameter applied as $\pi^{c}_{t,1}=(\pi_{t,1})^{c}/\{(\pi_{t,1})^{c}+(1-\pi_{t,1})^{c}\}$ for $c>0$, with $c<1$ yielding more conservative and $c>1$ more aggressive allocation \citep{Thall2007}.
    \item \emph{Clipping:} The restriction of allocation probabilities to remain within prespecified bounds to avoid extreme imbalances \citep*{Du2018}. We do not consider it, for reasons given in Web Appendix~\ref{sec:clipping}.
  \end{itemize}
\end{itemize}

\subsection{BRAR for Normal Outcomes with Unknown Variances}
\label{sec:BRARnormal}
We now consider the situation where outcomes follow a normal distribution with unknown means and variances, $Y_{t,i}\sim N(\mu_i,\sigma_i^2)$. We adopt conjugate normal inverse-gamma priors for each arm $i$, $\mathrm{NIG}(m_{0,i},\, V_{0,i},\, a_{0,i},\, b_{0,i})$, which we reparameterize as a normal inverse-$\chi^2$ distribution, $\mathrm{NIX}(\mu_{0,i},\, \kappa_{0,i},\, \nu_{0,i},\, \sigma^2_{0,i})$. For a chosen $\mathrm{ESS}_i$, we construct the prior from $\mathrm{ESS}_i$ hypothetical observations with mean $m_{0,i}$ and planned variance $\sigma^2_{\mathrm{true},i}$, giving
\[
V_{0,i}=\mathrm{ESS}_i,\qquad
 a_{0,i}=\frac{\mathrm{ESS}_i-1}{2},\qquad
 b_{0,i}=\frac{\mathrm{ESS}_i-1}{2}\sigma^2_{\mathrm{true},i}.
\]
Thus $\mu_i\mid\sigma_i^2\sim\mathcal N(m_{0,i},\sigma_i^2/V_{0,i})$ and $\sigma_i^2\sim\mathrm{Inv\text{-}Gamma}(a_{0,i},b_{0,i})$. In an actual trial, $\sigma^2_{\mathrm{true},i}$ is replaced by the prespecified planning variance. The choice $\mathrm{ESS}_i=2$ is the smallest integer yielding a proper prior for the variance \citep{Murphy2007}.

After observing $n_i$ patients in arm $i$, the prior is updated to the posterior $\mathrm{NIX}(\mu_{n,i},\allowbreak\, \kappa_{n,i},\allowbreak\, \nu_{n,i},\allowbreak\, \sigma^2_{n,i})$, and the posterior superiority probability $\pi_{t,1}=\Pr(\mu_1<\mu_0\mid\mathcal H_{t-1},\theta)$ is

\[
\pi_{t,1}
= \int_{-\infty}^{\infty}
F_{\mu_1 \mid \mathcal{H}_{t-1}, \theta}(x)\,
f_{\mu_0 \mid \mathcal{H}_{t-1}, \theta}(x)\, dx,
\quad\text{where}
\]
\[
F_{\mu_1 \mid \mathcal{H}_{t-1}, \theta}(x)
= F_{t_{\nu_{n,1}}}\!\left(
\frac{x - \mu_{n,1}}{\sqrt{\sigma^2_{n,1}/\kappa_{n,1}}}
\right),
\qquad
f_{\mu_0 \mid \mathcal{H}_{t-1}, \theta}(x)
= \frac{1}{\sqrt{\sigma^2_{n,0}/\kappa_{n,0}}}\,
f_{t_{\nu_{n,0}}}\!\left(
\frac{x - \mu_{n,0}}{\sqrt{\sigma^2_{n,0}/\kappa_{n,0}}}
\right).
\]

The full derivation of these allocation probabilities is provided in Web Appendix~\ref{sec:appendixA}. In the rest of this work, we evaluate these probabilities via the Welch-Satterthwaite approximation, which replaces each integral with a single Student-$t$ CDF call and is ${\sim}200$-fold faster than Gauss-Legendre quadrature (16 nodes) at comparable accuracy (see Web Appendix~\ref{sec:ws}).

\subsection{Trial Objectives}

\subsubsection{Inferential Objective}
The inferential objective is usually dominant, as a clinical trial seeks to generate reliable experimental evidence, an overarching aim that remains essential even under RAR designs \citep{Deliu2025}. Formally, we test the null hypothesis of no treatment benefit
\[H_0:\ \mu^{\mathrm{true}}_1 \geq \mu^{\mathrm{true}}_0 \quad \text{vs.} \quad H_1:\ \mu^{\mathrm{true}}_1 < \mu^{\mathrm{true}}_0,\]
where $\mu^{\mathrm{true}}_0$ and $\mu^{\mathrm{true}}_1$ denote the true mean outcome parameters of arms $0$ and $1$, respectively. Note that, in line with our motivating example, we assume that a reduction of the outcome is desirable.
\paragraph{Testing Procedures}
We consider three procedures for testing $H_0$ under RAR: the Welch $t$-test, the randomization test, and the AP test. The AP test uses the last-block modification \citep{Zetterstrom2026} of the original AP statistic \citep{Barnett2023} and rejects $H_0$ when $\mathrm{AP}_T^{\mathrm{next}}=\pi^{c}_{T+1,1}$, the transformed allocation probability of a hypothetical next patient computed from all $T$ outcomes, exceeds a critical value calibrated by simulation under the null. Because the $c$-transformation is increasing for fixed $c$, this is a threshold on the posterior superiority probability $\pi_{T+1,1}$, that is, a Bayesian decision rule. For numerical stability, the statistic is computed on the log-odds scale, $c\,\mathrm{logit}(\pi_{T+1,1})$, leaving the test unchanged. Full details of all three procedures, including their test statistics and the construction of their critical values, are provided in Web Appendix~\ref{sec:testprocedures}. Note that applying the $t$-test to data obtained from a trial using RAR violates the assumptions of the test. It is therefore not recommended, but included to highlight the need for dedicated methods accounting for the use of RAR.

\subsubsection{Within-Trial Patient-Benefit Objective}
Let $P_T^*$ denote the proportion of the $T$ patients allocated to the superior arm, and let $p^*(\theta,\mu)=E_{\theta,\mu}(P_T^*)$ be its expectation under design hyperparameters $\theta$ and arm means $\mu=(\mu_0,\mu_1)$. We adopt a mixed objective balancing inference and within-trial patient benefit, seeking high power while increasing $p^*$.
\section{Simulation Study}
\subsection{Study Design and Setup}

We report the simulation study using the ADEMP framework of \cite*{Morris2019}. The simulation study had three objectives. First, it assessed whether, under the assumptions of the motivating example, RAR combined with an appropriate test could achieve power close to the 90\% target of the original ER design. Second, it investigated how the main design hyperparameters govern the trade-off between inferential performance and within-trial patient benefit. Third, it compared the AP test, the randomization test, and Welch's \(t\)-test. Data generation mirrors the motivating trial \citep[][NCT02390050]{Theracos2015}, with total sample size $T=140$ and common standard deviation $\sigma=0.9$. In control-treatment order, arm means are $(0,0)$ under the common-mean null and $(0,-0.5)$ under the directional alternative, improving the lower-is-better endpoint by $0.5$ units. This matches the planning scenario of 90\% power for a one-sided test at a 2.5\% type~I error rate under ER.

The treatment-arm $\mathrm{ESS}_1$ was fixed at $2$, while the control-arm $\mathrm{ESS}_0$ varied across scenarios to reflect the greater information often available on the control arm. The simulation grid varied two prior parameters, the common prior location $m_{0,0}=m_{0,1}$ from \(-1.8\) to \(1.8\) in increments of \(0.225\) and $\mathrm{ESS}_0\in\{2,5,10,20\}$, and two allocation control parameters, burn-in length $N_{\mathrm{init}}$ from \(4\) to \(140\) in increments of \(4\) and tuning parameter $c\in\{0.25,0.5,0.75,1,1.5,2.0,2.5,3.0\}$. Because burn-in allocation uses balanced block randomization, $N_{\mathrm{init}}\geq4$ ensures at least two observations per arm and hence a defined $t$ statistic. For computational feasibility, we explored this grid in two complementary studies. The first varied \(c\), \(m_{0,i}\), and \(\mathrm{ESS}_0\) with $N_{\mathrm{init}}$ fixed at its minimum of \(4\), so that RAR operates throughout nearly the entire trial and the role of \(c\) under early adaptive allocation is isolated. The second varied $N_{\mathrm{init}}$, \(m_{0,i}\), and \(\mathrm{ESS}_0\) with \(c\) fixed at \(1\), isolating the interplay between $N_{\mathrm{init}}$ and prior specification.

The primary performance measures were the type~I error rate and power for inference, and $p^*$ for within-trial patient benefit. For each scenario, all procedures were evaluated on identical simulated datasets under the alternative to ensure comparability. The simulations were implemented in Julia~1.11.5 \citep{Bezanson2017}, and results were aggregated and visualized in R~4.6.1 \citep{RCoreTeam2026}. Each scenario used 50{,}000 Monte Carlo repetitions, chosen to keep Monte Carlo standard errors (MCSEs) small relative to the differences of substantive interest, typically around \(0.01\) or below (Web Appendix~\ref{sec:mcse}).

\subsection{Results: Comprehensive Evaluation of Different Hyperparameter Combinations}

In illustrative configurations (Web Table~\ref{table_examples}, Web Appendix~\ref{sec:illustrative_scenarios}), both the AP test and the randomization test achieve approximately $90\%$ power while improving $p^*$ over ER ($0.71$ to $0.80$ for AP and $0.57$ to $0.58$ for the randomization test).

\subsubsection{Type I Error Control}
\label{sec:type1_error}
\begin{figure}[t]
  \centering
  \includegraphics[width=\textwidth]{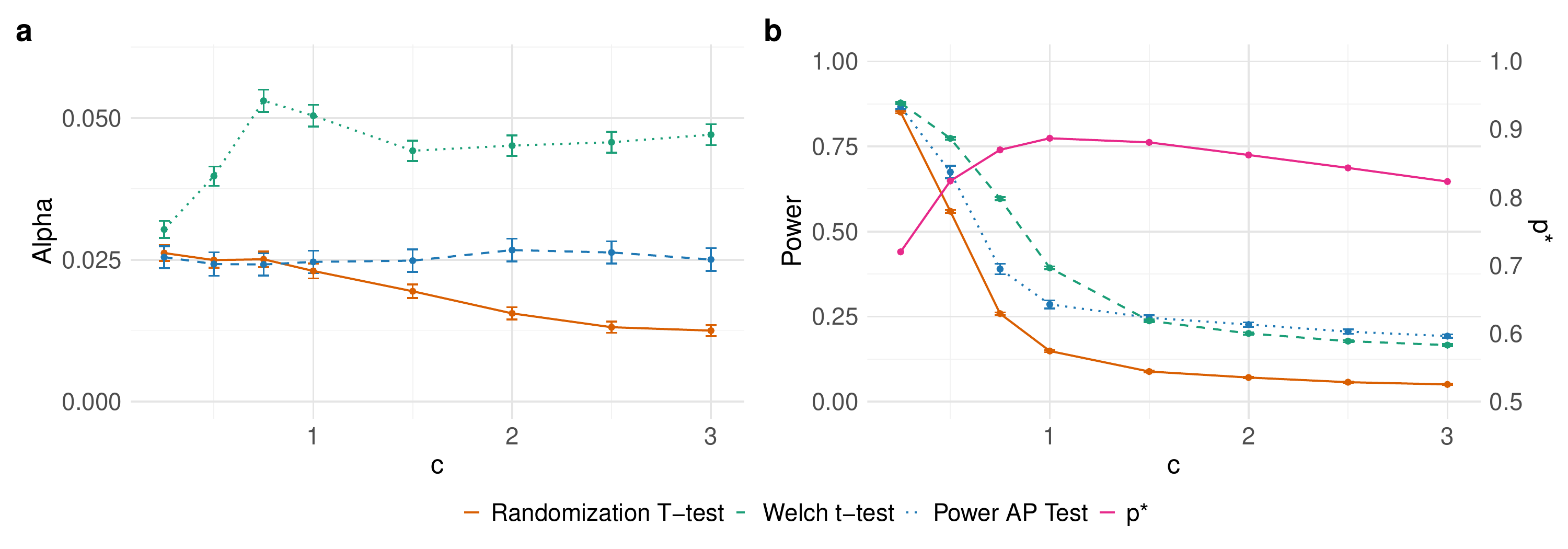}
  \caption[Type~I error and $p^*$-power trade-off for varying $c$]{Type~I error and $p^*$-power trade-off for varying~$c$ ($\mathrm{ESS}_0 = \mathrm{ESS}_1 = 2$, $m_{0,i} = 1.125$, $N_{\mathrm{init}} = 4$, $T = 140$). \textbf{(a)}~Type~I error at the prespecified calibration null. \textbf{(b)}~$p^*$-power trade-off under the alternative, with a tipping point at $c = 1$.}
  \label{fig:combined-typeI-power}
  \par\smallskip\noindent\small\textit{Alt text:} Two-panel line plot across tuning parameter $c$ from 0.25 to 3. Panel (a) shows type~I error with error bars, where Welch's $t$-test rises above 0.05, the AP test stays near 0.025, and the randomization test declines below 0.025 as $c$ increases. Panel (b) shows power declining with $c$ for all three tests alongside expected patient benefit $p^*$, which peaks near 0.89 at $c = 1$ and then declines.
\end{figure}

Figure~\ref{fig:combined-typeI-power}(a) shows type~I error at the prespecified calibration null. For the AP test this rate is estimated on null simulations independent of those used to calibrate its critical value. The randomization test maintains the nominal level within MC uncertainty but can become conservative under aggressive allocation.

Under the alternative, Figure~\ref{fig:combined-typeI-power}(b) shows that power decreases rapidly for all tests as $c$ increases. Patient benefit remains consistently high, with up to 89\% of patients allocated to the better treatment. For less aggressive rules, the Welch $t$-test has the highest power (with type~I error inflation). The AP test has higher power than the randomization test at every $c$, clearly so for $c\ge0.5$. Because the $t$-test fails to control type~I error under RAR \citep{Smith2018}, it is not considered further in the main text.

The hyperparameters systematically affect $p^*$ and power. Larger values of $c$ generally yield higher $p^*$, up to a tipping point (Figure~\ref{fig:combined-typeI-power}). Higher values of $m_{0,i}$ are likewise associated with higher $p^*$ (Web Figure~\ref{fig:combined-m} in Web Appendix~\ref{sec:appendixM}), with larger $\mathrm{ESS}_0$ amplifying this influence. Increasing $N_{\mathrm{init}}$ generally decreases $p^*$ because more patients are allocated under ER before adaptation begins (Web Figure~\ref{fig:burnin} in Web Appendix~\ref{sec:appendixC}). Although these relationships hold across most scenarios, interactions among the prior specification, $\mathrm{ESS}_0$, $c$, and $N_{\mathrm{init}}$ can arise.

\subsection{Results: Power and \texorpdfstring{$p^*$}{p*} Relationship}

In the first simulation study, the AP test had higher power than the randomization test in 99.26\% of configurations (Web Table~\ref{tab:power_comparison_rt_vs_ap} in Web Appendix~\ref{sec:appendixC}). The randomization test had higher power only in four configurations, all with $\mathrm{ESS}_0=20$, $m_{0,i}=-1.8$, and $c\ge1.5$. Across both simulation studies, Spearman correlations between $p^*$ and power were negative for both tests. For the randomization test the correlations were strongly negative for all $\mathrm{ESS}_0$ values, whereas for the AP test the association was similarly strong at small $\mathrm{ESS}_0$ but weakened as $\mathrm{ESS}_0$ increased (Web Table~\ref{tab:spearman_rho_combined} in Web Appendix~\ref{sec:appendixC}).

\subsubsection{Impact of Hyperparameters on Power and \texorpdfstring{$p^*$}{p*}}

For both procedures, dispersion in the $p^*$-power relationship increased with larger $\mathrm{ESS}_0$, as expected, since a larger $\mathrm{ESS}_0$ amplifies the influence of $m_{0,i}$ and thus the variability in realized allocation.

\begin{figure}[htbp]
    \centering
    \includegraphics[width=\textwidth]{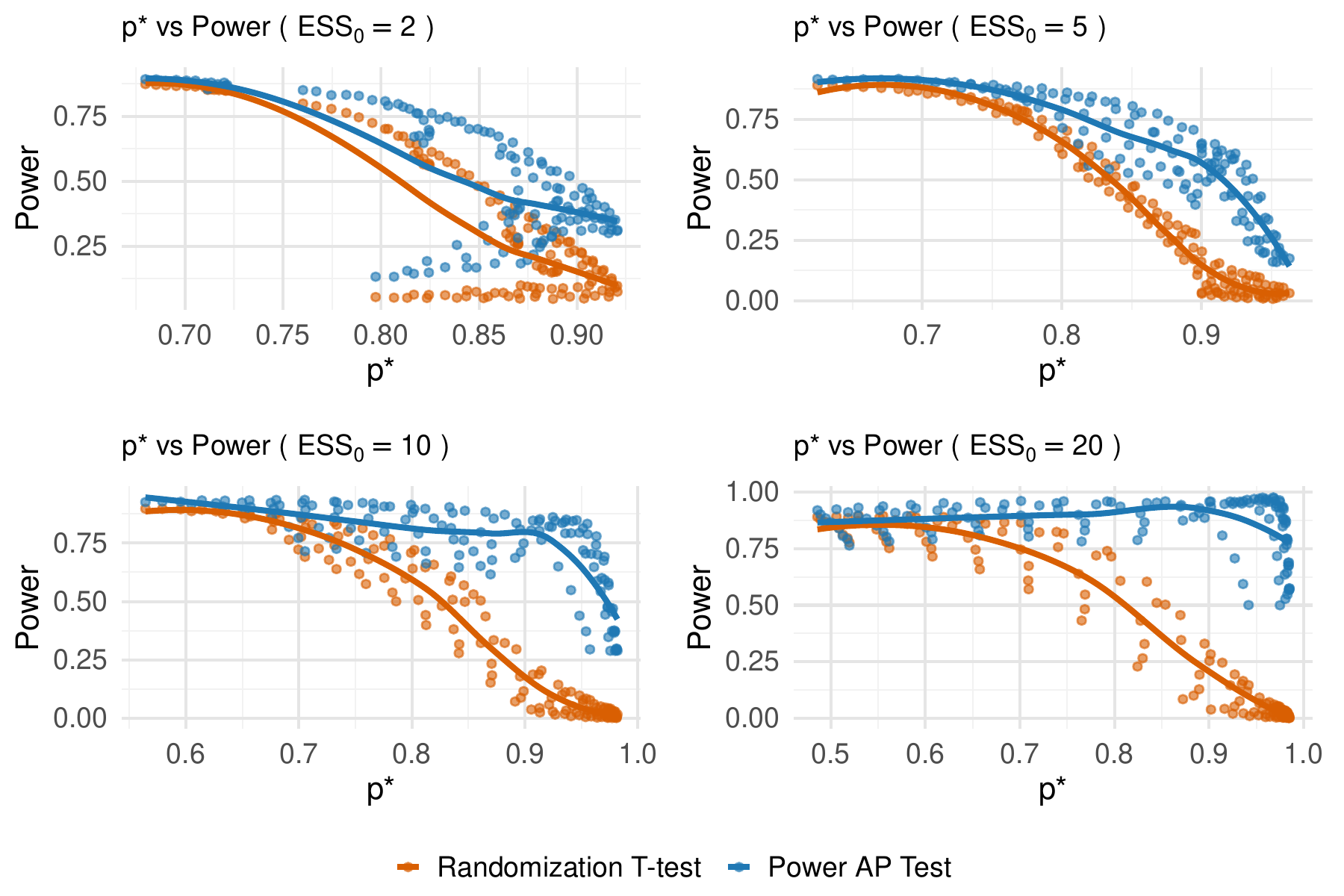}
    \caption{Scatterplot of the $p^*$-power relationship across all simulated configurations in the first simulation study (varying $c$, $m_{0,i}$, and $\mathrm{ESS}_0$).}
    \label{fig:ens_power_tradeoff}
    \par\smallskip\noindent\small\textit{Alt text:} Four-panel scatterplot with smoothed curves showing power versus expected patient benefit $p^*$ for control prior effective sample sizes 2, 5, 10, and 20. Blue points and curves represent the AP test and orange points and curves represent the randomization test. Across all four panels, the AP test maintains higher power than the randomization test as $p^*$ increases, with the largest gap at effective sample sizes 10 and 20.
\end{figure}

Figure~\ref{fig:ens_power_tradeoff} shows the first simulation study, each point giving the power and $p^*$ of one hyperparameter combination. The points are ordered by $p^*$ along the horizontal axis. Since the $p^*$ values are unique across scenarios, this also induces an implicit ordering over configurations. For the randomization test, the inverse $p^*$-power relationship broke down once a tipping point in $p^*$ was reached: the design parameters altered allocation very aggressively, yet yielded no further $p^*$ gains while power decreased substantially. This occurred across all $\mathrm{ESS}_0$ values but was most pronounced for $\mathrm{ESS}_0=2$. For the AP test, it occurred less often, mainly with $\mathrm{ESS}_0=2$ or $\mathrm{ESS}_0=20$. Figure~\ref{fig:combined-typeI-power} illustrates such a tipping-point scenario, where increasing $c$ beyond $1$ yields neither more $p^*$ nor more power. Hence, selecting $c$ beyond the tipping point is suboptimal regardless of whether the objective is formulated in terms of $p^*$ or power.

For highly informative priors, $p^*$ could already reach values close to its theoretical maximum, so further increases in design aggressiveness resulted mainly in a plateau rather than additional gains in $p^*$. In the 32 configurations with $\mathrm{ESS}_0=20$ and $m_{0,i}\ge1.125$, for every value of $c$, the asymmetric prior ESS across treatment arms induced a strong allocation bias toward arm~1, with on average 104 to 137 of the 140 patients on arm~1 even under the null. In these configurations the AP test had power between $0.50$ and $0.89$, and the randomization test at most $0.25$.

When varying the burn-in $N_{\mathrm{init}}$ together with $m_{0,i}$ and $\mathrm{ESS}_0$, and with $c = 1.0$, the same qualitative patterns were observed, with $N_{\mathrm{init}}$ playing a role analogous to $c$ but inverse in direction. Full results are reported in Web Appendix~\ref{sec:appendixC}.

\subsection{Sensitivity of Type I Error Control to Null Misspecification}
\label{sec:type1_misspec}

In our evaluations so far, the null configuration used for critical-value calibration has matched the data-generating mechanism. While the randomization test does not require specification of this common mean to calculate the critical value, the AP critical value does. To investigate this sensitivity, we shift both true means by $u\sigma$ relative to the calibration null and evaluate type~I error and power for $u\in[-1,1]$.

\begin{table}[h]
\centering
\caption{Observed type~I error and power of the AP and randomization tests when both true arm means are shifted by $u\sigma$ under the null and the alternative ($\sigma = 0.9$, $T = 140$, $\mathrm{ESS}_0 = 10$, $\mathrm{ESS}_1 = 2$, $m_{0,i} = 0$, $N_{\mathrm{init}} = 4$, $c = 1$, $\alpha = 0.025$).}
\label{tab:type1_misspec}
\begin{tabular}{ddddd}
\toprule
 & \multicolumn{2}{c}{AP test} & \multicolumn{2}{c}{Randomization test} \\
\cmidrule(lr){2-3} \cmidrule(lr){4-5}
\multicolumn{1}{c}{$u$} & \multicolumn{1}{c}{Type~I error} & \multicolumn{1}{c}{Power} & \multicolumn{1}{c}{Type~I error} & \multicolumn{1}{c}{Power} \\
\midrule
-1.0 & 0.5701 & 0.9956 & 0.0190 & 0.0372 \\
-0.8 & 0.4046 & 0.9920 & 0.0216 & 0.0455 \\
-0.6 & 0.2452 & 0.9820 & 0.0235 & 0.0570 \\
-0.4 & 0.1231 & 0.9641 & 0.0246 & 0.0768 \\
-0.2 & 0.0569 & 0.9192 & 0.0251 & 0.1116 \\
0.0 & 0.0259 & 0.8491 & 0.0256 & 0.1891 \\
0.2 & 0.0128 & 0.7469 & 0.0255 & 0.3027 \\
0.4 & 0.0054 & 0.6305 & 0.0254 & 0.4419 \\
0.6 & 0.0025 & 0.5271 & 0.0252 & 0.5634 \\
0.8 & 0.0011 & 0.4246 & 0.0238 & 0.6614 \\
1.0 & 0.0004 & 0.3304 & 0.0240 & 0.7246 \\
\bottomrule
\end{tabular}
\end{table}

Table~\ref{tab:type1_misspec} shows that the randomization test remains near or below the nominal $2.5\%$ level throughout this shift grid. The AP test is calibrated at $u=0$ but inflates severely for negative shifts, reaching $0.570$ at $u=-1.0$, and becomes strongly conservative for positive shifts. The decline is monotone in $u$, as it was across the practically relevant configurations we simulated. For a monotone curve the error over a shift interval is largest at an endpoint, so a critical value calibrated at that endpoint controls it over the whole interval. Monotonicity, however, is not a general law, as Web Appendix~\ref{sec:type1_nonmonotone} gives a design whose error curve peaks at $0.206$ at $u=-2.4$, above its values at either endpoint of an interval containing that peak, which a calibration at the interval endpoints alone would miss.

The two procedures rest on different validity arguments. The randomization test uses its conditional rerandomization distribution and therefore controls the type~I error for any allocation rule. By contrast, the AP test calibrated at a single common mean provides only pointwise control at that calibration null. The certificate in the next section is designed to extend this pointwise guarantee for a fixed AP design to the entire prespecified common-mean null subfamily without assuming monotonicity.

\section{Interval Certificate for a Fixed AP Test}
\label{sec:certificate}

We therefore implement a certificate for a fixed AP design and threshold over the prespecified common-mean null interval. It is based on the continuous simulation extension of \citet{Yang2022}, which we specialize to the common-mean null of a two-arm BRAR trial with normal outcomes.

\subsection{Robustness Interval and Null Subfamily}
\label{sec:cert_setup}

Let $\mu_{\mathrm{ref}}=0$ denote the planning reference value for the common arm mean under $H_0$, and let the robustness radius $k$, in units of the planned outcome standard deviation $\sigma$, express how far the true common mean may deviate from it. Writing $u$ for the standardized common-null shift, the equality subfamily over which control is claimed is
\begin{equation}
\mathcal{S}_0^{=}(k)=\{(\mu_{\mathrm{ref}}+u\sigma,\mu_{\mathrm{ref}}+u\sigma):u\in[-k,k]\}.
\label{eq:null_subfamily}
\end{equation}

\subsection{Probit-Lipschitz Bound}
\label{sec:probit_lipschitz_main_sec}

For a fixed design $\theta$ with AP statistic $\mathcal{T}_\theta=\mathrm{AP}_T^{\mathrm{next}}$ and threshold $q$, write $\alpha_{\theta,q}(u)=P_u\{\mathcal{T}_\theta>q\}$ for the type~I error curve over the interval. Bounding this curve from simulations at finitely many grid points requires a continuity guarantee. Write $g(u)=\Phi^{-1}\{\alpha_{\theta,q}(u)\}$ for the curve on the probit scale and let $M$ denote the number of outcomes on which the AP statistic depends, so that $M=T=140$.

\begin{proposition}
\label{thm:probit_lipschitz_main}
For a fixed non-degenerate AP design and threshold, under the common-variance Gaussian null the probit-scale type~I error curve satisfies
\begin{equation}
  |g(u_1)-g(u_2)|\le\sqrt{M}\,|u_1-u_2|,\qquad u_1,u_2\in[-k,k].
  \label{eq:probit_lipschitz_main}
\end{equation}
The constant $\sqrt M$ is universal over designs and thresholds and is sharp.
\end{proposition}

The inequality is a property of Gaussian smoothing: for any function $f$ with values in $[0,1]$, $\Phi^{-1}$ of its convolution with a standard normal density is 1-Lipschitz \citep{Salman2019}. The same bound underlies certified robustness under randomized smoothing \citep*{Cohen2019}. Proposition~\ref{thm:probit_lipschitz_main} transfers it to BRAR. Under the common-mean null both arms have the same outcome distribution, so the adaptive mechanism cancels from the likelihood ratio between two shifts and the ratio depends on the data only through the outcome sum \citep{Yang2022}. The error curve is therefore a Gaussian smoothing of the conditional rejection probability given that sum, and the bound applies with constant $\sqrt M$. Web Appendix~\ref{sec:lipschitz_proof} gives a self-contained proof for completeness, based on the same Neyman-Pearson tail rearrangement \citep{NeymanPearson1933}. There, non-degeneracy means $0<\alpha_{\theta,q}(u)<1$, which holds on the whole interval once it holds at one shift. The constant $\sqrt M$ is attained by a one-sided $z$-test of the common mean with known $\sigma$, equivalently a fixed threshold on the outcome sum.
\subsection{The Certificate}
\label{sec:cert_construction}

Combining Clopper-Pearson upper bounds at the grid points with the Lipschitz bound between them yields an upper confidence bound $\mathrm{CERT}(\theta,q,k)$ for the supremum of the type~I error over the entire interval (Web Appendix~\ref{sec:lipschitz_certificate}). This construction follows the continuous simulation extension of \citet{Yang2022}, which extends Clopper-Pearson bounds at simulated grid points to the gaps between them using a tilt bound derived from H\"older's inequality. In the Gaussian location model that tilt bound is not sharp \citep{Yang2022}. The probit bound of Proposition~\ref{thm:probit_lipschitz_main} is sharp and yields the certificate in closed form. The design, the interval $[-k,k]$, the validation grid and simulation budgets are fixed before the validation data are generated, and the certificate is evaluated on independent simulations.

To avoid an unnecessarily conservative final test, the threshold is refined by bisection over $K$ prespecified stages, starting from $q^{\mathrm{end}}$. Each stage certifies the current candidate on fresh simulations, and the bracket moves down if the candidate is certified and up otherwise. The reported $q^{\mathrm{cert}}$ is the smallest certified candidate, not necessarily the smallest certifiable threshold. If no stage certifies, the design fails, and no resimulation-until-passing is permitted.

The global false-certification budget $\delta=0.025$ is allocated in advance over the 90 grid-study AP designs and their threshold stages. The conditional fixed-threshold guarantee and union bounds then cover the adaptive stage decisions and the complete grid-study AP design family. Full details are given in Web Appendix~\ref{sec:cert_impl}, with proofs in Web Appendix~\ref{sec:lipschitz_proof}. Beyond the proofs, we checked the implemented procedure against a design for which independent simulations established type~I error inflation: a critical value was lowered until its rejection probability exceeded $\alpha$ at a fixed common-null location, and the fixed-threshold certificate was applied to this test one thousand times on independent validation streams. No repetition certified it (Web Appendix~\ref{sec:cert_empirical_validation}). This checks the implementation at one design and one threshold rather than confirming the guarantee, which rests on the proofs.

\section{Optimization}
\label{sec:optimization}

BRAR hyperparameters are typically chosen ad hoc. We instead calibrate them by optimization, under a scientific objective: maximize patient benefit subject to type~I error control and a power target. This section first states this problem, then develops how each test realizes it, since the two differ in what their search must accomplish.
\subsection{Common Optimization Problem}
\label{sec:problem_formulation}

Power and patient benefit are evaluated against alternatives that shift with the same robustness radius $k$ as the null subfamily of equation~\eqref{eq:null_subfamily}. In the same control-treatment order and with the planning effect $\Delta=0.5$, the alternative family is $\mathcal{S}_a(k)=\{(\mu_{\mathrm{ref}}+u\sigma,\mu_{\mathrm{ref}}+u\sigma-\Delta):u\in[-k,k]\}$, evaluated on a finite prespecified grid $\mathcal{G}_a(k)\subset\mathcal{S}_a(k)$.

For both procedures we propose the same constrained optimization: maximize the expected patient benefit
\begin{equation}
\bar{p}^*(\theta)=\frac{1}{\lvert \mathcal{G}_a(k)\rvert}\sum_{\mu_a^{(j)}\in\mathcal{G}_a(k)}p^*\!\left(\theta,\mu_a^{(j)}\right),
\label{eq:pstar_objective}
\end{equation}
subject to type~I error control at $\alpha=0.025$ uniformly over the common-mean subfamily $u\in[-k,k]$ and an $80\%$ power target at every alternative in $\mathcal{G}_a(k)$. We adopt the conventional $80\%$ rather than the single-null $90\%$ target because robust calibration can reduce attainable power.

The two procedures enter this problem under different conditions, developed in Section~\ref{sec:opt_tests}. Writing $P_j(\theta,q)$ for the power at $\mu_a^{(j)}\in\mathcal{G}_a(k)$, the ideal target for the AP test is
\begin{equation}
\begin{aligned}
(\theta^{\mathrm{ideal}},q^{\mathrm{ideal}})\in\arg\max_{(\theta,q)}\ &\bar{p}^*(\theta)\\
\text{subject to}\ &\sup_{u\in[-k,k]}\alpha_{\theta,q}(u)\le\alpha,\quad\min_j P_j(\theta,q)\ge0.80,
\end{aligned}
\label{eq:opt_problem}
\end{equation}
with the randomization-test analog taken over $\theta$ alone, since rerandomization determines the rejection region and meets the type~I error condition by construction.

Because both quantities are estimated by simulation, the implementation treats them differently. Type~I error control is a strict constraint. For the AP test with $k>0$, it rests on the certificate of Section~\ref{sec:certificate}, which bounds the worst-case error over $[-k,k]$ from above by $\mathrm{CERT}(\theta,q^{\mathrm{cert}},k)$, and a design is accepted only if $\mathrm{CERT}\le\alpha$. The power target only guides the search, in which a candidate is feasible if its estimated power is at least $0.80$ at every alternative. The power of the selected design is then re-estimated on independent simulations and reported.
\subsection{Test-Specific Realization}
\label{sec:opt_tests}

For the randomization test the type~I error constraint is satisfied by construction: its conditional rerandomization distribution supplies exact control at every $u$, whatever design the search returns. The optimization therefore reduces to maximizing $\bar p^*(\theta)$ subject to the power target alone.

\begin{sidewaysfigure}[p]
    \centering
    \includegraphics[width=0.98\textheight,height=0.80\textwidth,keepaspectratio]{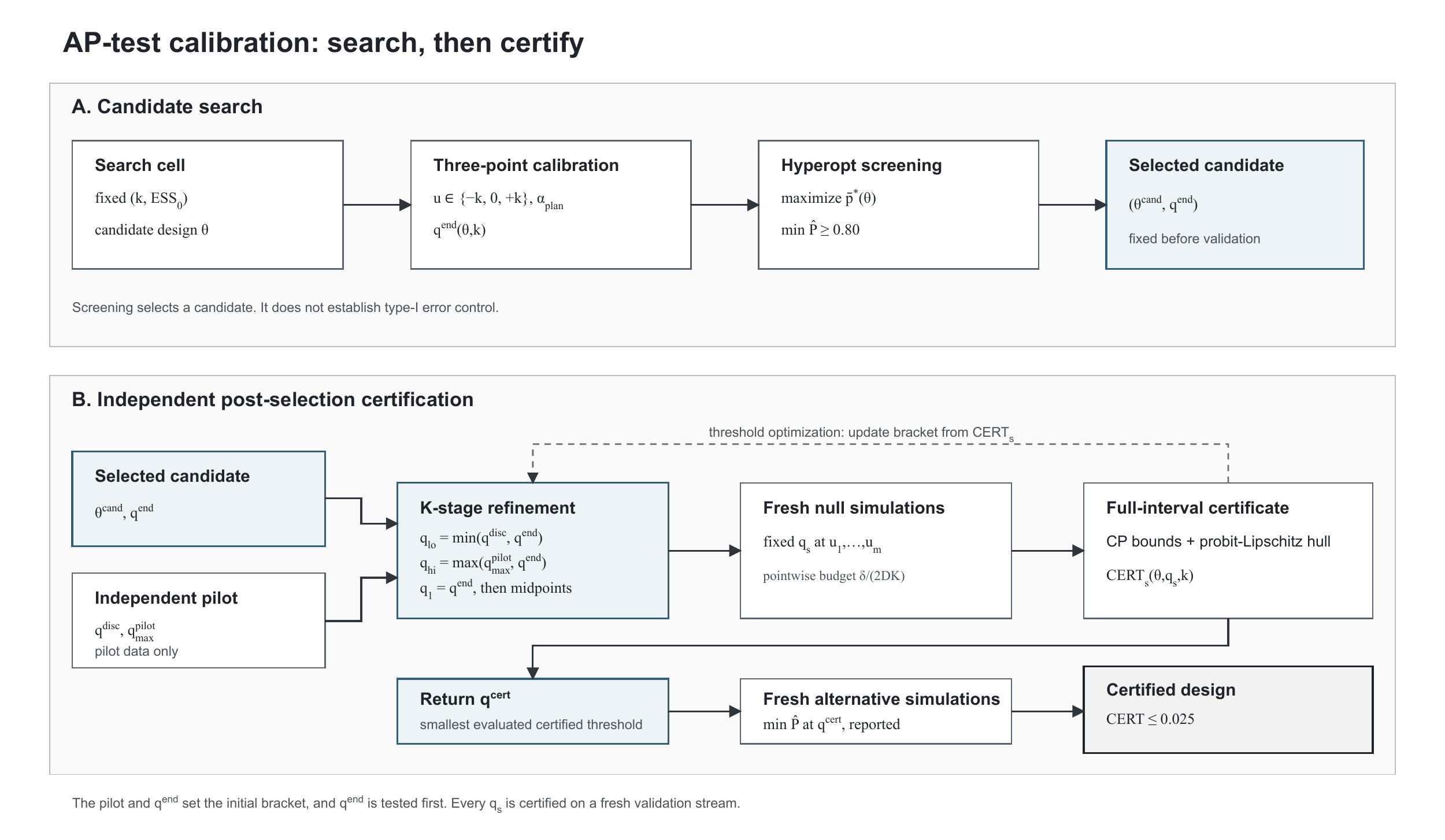}
    \caption{Search-then-certify workflow for AP-test calibration.}
    \label{fig:search_then_certify}
    \par\smallskip\noindent\small\textit{Alt text:} Two-part flowchart of the search-then-certify AP-test calibration workflow. Part A shows candidate search moving from the search cell through three-point calibration and Hyperopt screening to a selected candidate design and screening threshold. Part B shows independent post-selection certification combining the selected candidate and an independent pilot in $K$-stage threshold refinement, fresh null simulations, and full-interval Clopper-Pearson plus probit-Lipschitz certification, followed by fresh alternative simulations yielding a certified design.
\end{sidewaysfigure}

For the AP test the type~I error constraint is established by the certificate of Section~\ref{sec:certificate}. Running that certificate inside the optimizer is not computationally feasible: it simulates a dense grid of null configurations with a large budget at each point, while a stochastic optimizer performs hundreds of noisy evaluations per scenario. Conversely, any calibration cheap enough for the inner loop cannot itself support a claim over the continuum. General-purpose constrained calibration of adaptive trials \citep{young2026baton} likewise treats type~I error as a simulated constraint within the search. The procedure is therefore split into two phases with strictly separated roles, summarized in Figure~\ref{fig:search_then_certify}: a candidate search that proposes a design, and the certification of Section~\ref{sec:certificate} that validates it once fixed.

In the search, for fixed $\theta$ and a level $a$, let $q_a(\theta,u)$ denote the simulated $(1-a)$-quantile of the AP statistic $\mathcal{T}_\theta$ under common-null shift $u$. Each candidate is calibrated with the screening threshold
\begin{equation}
q^{\mathrm{end}}(\theta,k)=\max\{q_{\alpha_{\mathrm{plan}}}(\theta,-k),\,q_{\alpha_{\mathrm{plan}}}(\theta,0),\,q_{\alpha_{\mathrm{plan}}}(\theta,+k)\},
\label{eq:endpoint_critical}
\end{equation}
evaluated at a planning level $\alpha_{\mathrm{plan}}<\alpha$, and the power at this threshold and $p^*$ drive the Hyperopt search.

The purpose of $\alpha_{\mathrm{plan}}$ is to anticipate the power that certification will cost. The Clopper-Pearson tail and the between-grid mesh allowance push the certified threshold above the one a calibration at $\alpha$ alone would suggest, so a candidate screened at $\alpha$ would be selected as if that cost did not exist and would have to absorb it after selection. Screening at $\alpha_{\mathrm{plan}}<\alpha$, fixed before the search from the certificate's own budget arithmetic, prices the cost in during the search, so the selected design already carries the reserve that certification consumes. 

Evaluating three null configurations relies on the type~I error curve being monotone in $u$, as it was across the practically relevant configurations we simulated (Section~\ref{sec:type1_misspec}). The limits of this rationale are discussed in Web Appendix~\ref{sec:endpoint_limitations}. Each selected design is then fixed for certification, with $q^{\mathrm{end}}$ evaluated first and the staged refinement reporting the smallest certified threshold $q^{\mathrm{cert}}$. 

\subsection{Optimization-Study Design and Computational Settings}

We examine the candidate search through two complementary studies. The first is a \emph{grid study} that maps how the best candidate found by Hyperopt changes with the required robustness radius and prior information. The second is a \emph{reliability study} that fixes one scenario and repeats the search to assess how reproducibly the optimizer selects the hyperparameters. The implemented workflow approximates the ideal target in equation~\eqref{eq:opt_problem}.

\subsubsection{Grid Study}

The validity-constrained optimization is run over the exact two-dimensional grid $k\in\{0,0.1,\ldots,1.0\}$ and $\mathrm{ESS}_0\in\{2,3,\ldots,10\}$, yielding 99 cells. For each $(k,\mathrm{ESS}_0)$ pair, a separate optimization is conducted. Every grid point is optimized twice: once with the AP test, using $q^{\mathrm{end}}$ during candidate search and the post-selection certificate for final validation, and once with the randomization test under its own randomization-based validity argument. At $k=0$ the null subfamily of equation~\eqref{eq:null_subfamily} is the single assumed null, so the critical value calibrated there already applies at the only configuration under which control is claimed and no certificate is needed. The three scenarios below then coincide, so in that row candidate search and final evaluation run at the single point $u=0$, and final evaluation recalibrates the critical value on 100{,}000 fresh null replications in place of $q^{\mathrm{cert}}$. The 90 cells with $k>0$ form the certified design family. The procedures are compared on the same uncertainty and alternative-scenario grids, but their validity guarantees are not treated as identical. The alternative grid uses the same standardized shift range as the certification interval: $\mathcal{G}_a(k)=\{(\mu_{\mathrm{ref}}+u\sigma,\mu_{\mathrm{ref}}+u\sigma-\Delta):u\in U_a(k)\}$, where $U_a(k)=\{-k,0,+k\}$, the same three nodes as the screening rule of equation~\eqref{eq:endpoint_critical}. With $\sigma=0.9$, these are the mean shifts $\{-0.9k,0,0.9k\}$.

\subsubsection{Reliability Study}
\label{sec:reliability_study}

Because the optimization objective is evaluated by MC simulation and the search itself is stochastic, a single optimization run yields only one of many possible solutions. To assess how reliably the optimizer identifies a near-optimal design, we fix a single scenario at $k = 0.2$ with $\mathrm{ESS}_0 = 5$ and repeat the AP-test optimization $50$ times independently. The search ranges are those of the grid study, and we examine the variability of the resulting configurations across these repetitions.

\subsubsection{Computational Optimization Settings}

We use Hyperopt \citep*{Bergstra2013}, selected in a pre-study (Web Appendix~\ref{sec:appendixOptImpl}), over $m_{0,0}=m_{0,1}\in[-4,4]$, $N_{\mathrm{init}}\in\{4,6,\ldots,100\}$, and $c\in[0.01,2.0]$. Each search uses 500 evaluations on $u\in\{-k,0,k\}$, with 50{,}000 MC replications per scenario and evaluation for AP screening at $q^{\mathrm{end}}$ and 10{,}000 (with $B=1{,}000$ rerandomizations) for the randomization test, reflecting their different MC error structures (Web Appendix~\ref{sec:mcse}).

For $k>0$, only the selected AP candidate enters an independent pilot (setting the bisection bracket without a validity claim) followed by $K=8$ prespecified certification stages of 100{,}000 fresh replications per validation location. The randomization test has no pilot or certification phase. Final power is evaluated on 100{,}000 independent replications per alternative for both procedures, at $q^{\mathrm{cert}}$ for certified AP designs and with $B=1{,}000$ for the randomization test. Full budgets are given in Web Appendices~\ref{sec:cert_protocol} and~\ref{sec:appendixOptImpl}.

\subsection{Optimization Results}

\subsubsection{Candidate-Search Results: Grid Study}

All 90 selected AP designs with $k>0$ were certified. Every comparison below therefore places AP designs whose type~I error is pointwise calibrated at the single assumed null for $k=0$ and certified for $k>0$, against randomization-test designs under their separate randomization-based validity argument. On independent re-evaluation, the worst-case power of all selected designs lay close to the $80\%$ target. Both searches targeted the same power, but certified AP designs mostly reached slightly higher power than randomization-test designs, which tilts the following comparison of patient benefit slightly toward the randomization test. Design-level results are given in Web Appendix~\ref{sec:cert_results}.

\begin{figure}[ht]
    \centering
    \includegraphics[width=\textwidth]{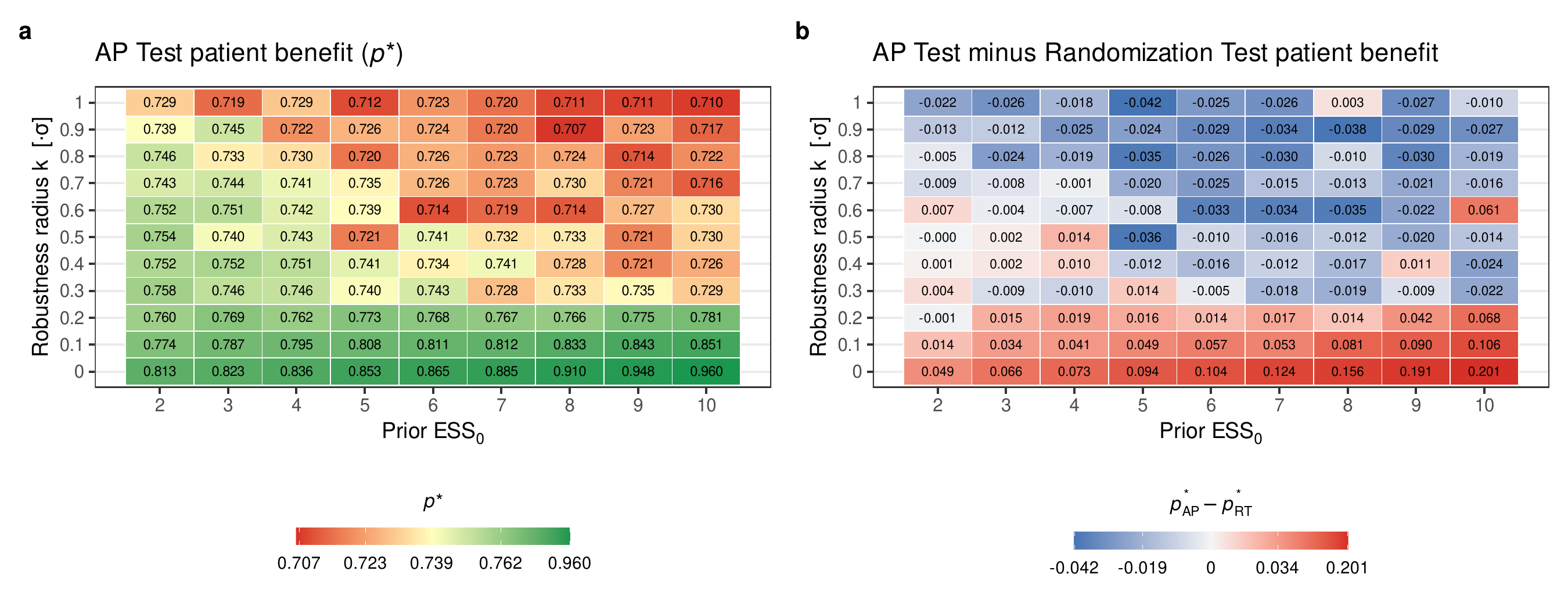}
    \caption{Design-search results across robustness radius $k$ and $\mathrm{ESS}_0$. (a) Expected patient benefit $\bar{p}^*_{\mathrm{AP}}$ of the selected AP design. (b) Difference $\bar{p}^*_{\mathrm{AP}}-\bar{p}^*_{\mathrm{RT}}$ relative to the randomization-test solution evaluated on the same scenario grid. Colors show ranks in (a) and signed ranks in (b), and tiles give exact values.}
    \label{fig:heatmap_diff_pstar}
    \par\smallskip\noindent\small\textit{Alt text:} Two side-by-side heatmaps over control prior effective sample size 2 to 10 on the horizontal axis and robustness radius $k$ from 0 to 1 on the vertical axis. Panel (a) displays expected patient benefit of the AP design, ranging from 0.960 at $k = 0$ and effective sample size 10 down to 0.707 at $k = 0.9$ and effective sample size 8. Panel (b) displays the AP minus randomization-test difference, showing positive red tiles up to +0.201 for $k$ at most 0.2, near-zero values for $k$ between 0.3 and 0.6, and mostly negative blue tiles down to -0.042 for $k$ at least 0.7.
\end{figure}

Figure~\ref{fig:heatmap_diff_pstar}(a) reveals a clear interaction between the robustness level $k$ and the prior informativeness $\mathrm{ESS}_0$: at small $k$, the AP patient benefit $\bar{p}^*_{\mathrm{AP}}$ generally increases with $\mathrm{ESS}_0$, whereas at larger $k$ the relationship reverses and $\bar{p}^*_{\mathrm{AP}}$ tends to decrease as the prior becomes more informative. This sign reversal is consistent with prior informativeness aiding patient benefit when misspecification risk is low but tightening the robustness constraint when it is high. 
Panel~(b) shows the AP test ahead in expected patient benefit in most cells with $k\le0.2$. At $k=0.3$ to $0.6$ the two procedures are nearly balanced. From $k=0.7$, the randomization test is ahead in almost every cell.

\subsubsection{Candidate-Search Reliability}

\begin{figure}[ht]
    \centering
    \includegraphics[width=\textwidth]{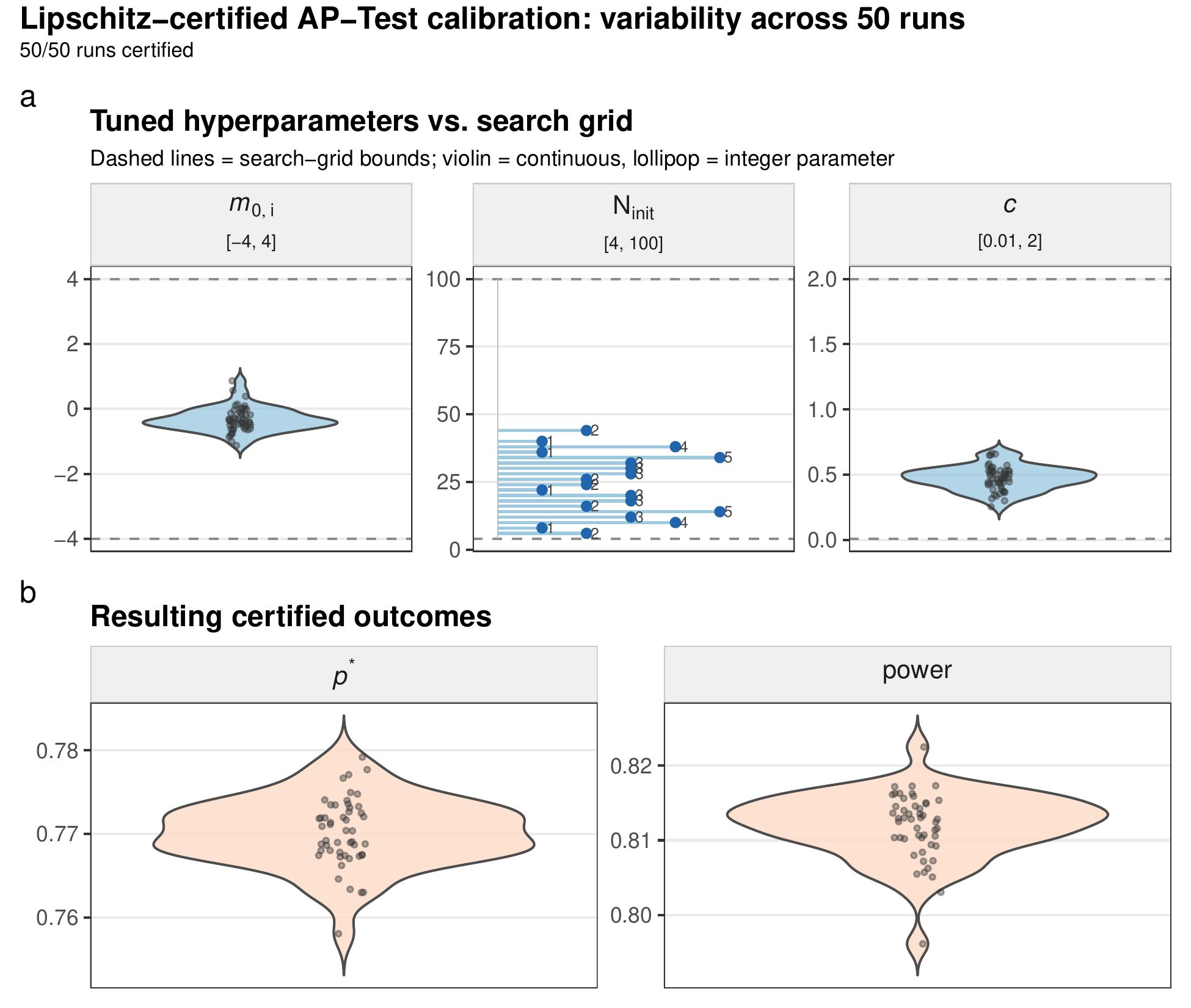}
    \caption{Variability of AP candidate selection across 50 independent Hyperopt runs for a single scenario ($k=0.2$, $\mathrm{ESS}_0=5$). (a) Selected hyperparameters against their search-grid bounds (dashed lines), shown as violins for continuous and as lollipops with counts for integer parameters. (b) Patient benefit $\bar p^*$ and power of the resulting certified designs.}
    \label{fig:violin_hyperparams}
    \par\smallskip\noindent\small\textit{Alt text:} Two-row distribution plot across 50 independent certified Hyperopt runs at $k = 0.2$ and control prior effective sample size 5. Panel (a) shows selected hyperparameters within their dashed search bounds: prior mean $m_{0,i}$ centered just below 0, burn-in $N_{\mathrm{init}}$ spread across even integers from 6 to 44, and tuning parameter $c$ unimodal between 0.26 and 0.67. Panel (b) shows tightly concentrated certified outcomes, with $p^*$ between 0.758 and 0.779 and power between 0.796 and 0.823.
\end{figure}

Figure~\ref{fig:violin_hyperparams} summarizes 50 independent runs at $k=0.2$ with $\mathrm{ESS}_0=5$. Every run produced a design certified under a separate error budget of its own, yet the selected hyperparameters varied widely: $m_{0,i}$ from $-1.13$ to $0.86$ (7 of 50 positive), $N_{\mathrm{init}}$ from 6 to 44, and $c$ from $0.26$ to $0.67$ (unimodal). The operating characteristics were far more stable, with $\bar p^*$ between $0.76$ and $0.78$ and power between $0.80$ and $0.82$. Widely differing configurations purchase nearly the same patient benefit and power, indicating a broad region of similarly performing designs that stochastic optimizations cannot pin down.

\FloatBarrier
\section{Discussion}
We presented a constrained design-calibration framework for two-arm BRAR with normal outcomes and unknown variances, pairing optimized burn-in, prior, and tuning parameters with a simulation-calibrated AP test or a randomization test. The two procedures rest on different validity arguments. The randomization test obtains control from rerandomization conditional on the outcomes, whereas an AP critical value calibrated at one common mean need not control type~I error once that mean is shifted. The Lipschitz certificate closes this gap for a fixed design over a prespecified interval, without treating endpoint maximality as a property of the AP test.

Which testing procedure to prefer therefore turns on how much is known about the null. Where the common mean under $H_0$ can be pinned down narrowly, the AP test is the better choice: it had higher power than the randomization test under a correctly specified null in most configurations, well-calibrated designs match the power of ER while substantially improving $p^*$, and at the smallest radii the AP designs led clearly on expected patient benefit. As the interval to be covered widens the advantage erodes from both sides, since the price of the interval guarantee tends to grow with $k$ (Web Appendix~\ref{sec:cert_results}) while the randomization test attains control without interval-specific calibration and its solutions reach clearly higher $\bar p^*$ at the upper end of the range. For an investigator with little confidence in the assumed null, the randomization test is the safer choice.

The calibration framework itself is not specific to the AP test. It gives either procedure a reproducible route to a design that maximizes patient benefit subject to a power target, in place of an ad hoc choice of burn-in, prior, and tuning parameters. Because the search and certificate do not depend on the specific allocation rule, the same framework could also tune the prior mass on equal treatment effects in a null hypothesis BRAR design \citep{Pawel2026}.

What the certificate establishes is a valid test in the type~I error sense over a whole interval of null configurations rather than at the single point at which the critical value was calibrated, which is the guarantee a simulation-calibrated test needs when the null is not known exactly. Its scope is correspondingly explicit. The statement covers the prespecified common-variance Gaussian null on $[-k,k]$ and does not extend to variance misspecification, unequal variances across arms, or a different outcome model, and its dense grid keeps it outside the inner optimization loop, which is precisely why search and certification are separated. As in the framework of \citet{Yang2022}, the certificate does not use the form of the test statistic, so within the same Gaussian model it applies equally to other simulation-based tests whose critical values are calibrated at an assumed null. The remaining conclusions rest on a two-arm normal-outcome setting with fixed sample size and a conjugate NIX prior, and extensions to other outcomes, delayed outcomes, time trends, allocation rules, or effect sizes may change the trade-offs.

The critical value used here comes entirely from pre-trial planning simulations. A natural extension is to recalibrate it once trial data accrue, for instance by matching the assumed null mean and variance to those observed in the control arm, and more generally to use the accruing data themselves as the simulation basis for the null distribution \citep{Zetterstrom2026}. The gain would be twofold, since a better located null also narrows the interval that must be covered, which is where the AP test with its certificate is strongest. Simulating under a null estimated from the same data as the statistic would need its own validity argument. In an illustrative optimized AP design, only $0.4\%$ of simulated trials allocated more patients to the inferior arm (Web Appendix~\ref{sec:inferior_allocation}, with all scenarios in the R~Shiny application), and the optimization framework could directly constrain or minimize this probability. Broader models, multi-arm designs, guardrails against near-exclusive post-burn-in allocation (Web Appendix~\ref{sec:cert_results}), and faster calibration remain open.

\section*{Acknowledgements}
The authors acknowledge the use of large language models (LLMs) to assist with generating figures, coding, and refining grammar and wording in this paper. The LLMs were not used for interpretation, or original scientific writing. All content has been carefully reviewed and verified by the authors, who take full responsibility for the integrity and accuracy of the work. S.V. and T.J. received funding from the UK Medical Research Council (MC\_UU\_00040/03). P.B. was supported by a scholarship from the Studienstiftung des deutschen Volkes (German Academic Scholarship Foundation). For the purpose of open access, the author has applied a Creative Commons Attribution (CC BY) license to any Author Accepted Manuscript version arising.

\section*{Conflict of Interest}
The authors declare no conflict of interest.

\section*{Data Availability}
No individual patient data were analyzed. All results are based on simulated data generated as described in the paper. The accompanying R~Shiny application and the complete publication code are available in the GitHub repository \url{https://github.com/PhBroom/Optimizing-AP-Tests-for-Normal-Outcome-Response-Adaptive-Randomized-Trials}.

\section*{Supplementary Materials}
The Web Appendices, Web Tables, and Web Figures referenced in the main text are appended below. The R~Shiny application and the complete Julia, R, and Python code are available at \url{https://github.com/PhBroom/Optimizing-AP-Tests-for-Normal-Outcome-Response-Adaptive-Randomized-Trials}.

\clearpage
\appendix
\setcounter{secnumdepth}{3}
\setcounter{section}{0}
\setcounter{subsection}{0}
\setcounter{subsubsection}{0}
\renewcommand{\thesection}{\Alph{section}}
\renewcommand{\thesubsection}{\Alph{section}.\arabic{subsection}}
\renewcommand{\thesubsubsection}{\Alph{section}.\arabic{subsection}.\arabic{subsubsection}}
\renewcommand{\theHsection}{appendix.\Alph{section}}
\renewcommand{\theHsubsection}{appendix.\Alph{section}.\arabic{subsection}}
\renewcommand{\theHsubsubsection}{appendix.\Alph{section}.\arabic{subsection}.\arabic{subsubsection}}
\titleformat{\section}[block]{\normalfont\Large\bfseries\setstretch{1}\raggedright}{Web Appendix \thesection:}{0.5em}{}

\numberwithin{equation}{section}
\setcounter{equation}{0}
\renewcommand{\theHequation}{app.\thesection.\arabic{equation}}

\renewcommand{\figurename}{Web Figure}
\renewcommand{\tablename}{Web Table}
\setcounter{figure}{0}
\setcounter{table}{0}
\renewcommand{\thefigure}{\arabic{figure}}
\renewcommand{\thetable}{\arabic{table}}
\renewcommand{\theHfigure}{W\arabic{figure}}
\renewcommand{\theHtable}{W\arabic{table}}

\setcounter{theorem}{0}
\setcounter{lemma}{0}
\setcounter{corollary}{0}
\setcounter{proposition}{0}
\renewcommand{\thetheorem}{\arabic{theorem}}
\renewcommand{\thelemma}{\arabic{lemma}}
\renewcommand{\thecorollary}{\arabic{corollary}}
\renewcommand{\theproposition}{\arabic{proposition}}
\renewcommand{\theHtheorem}{W\arabic{theorem}}
\renewcommand{\theHlemma}{W\arabic{lemma}}
\renewcommand{\theHcorollary}{W\arabic{corollary}}
\renewcommand{\theHproposition}{W\arabic{proposition}}

\section{BRAR Model and Allocation Probabilities}
\label{sec:appendixA}

\subsection{Prior Specification}
\label{sec:priorspec}
For each arm $i$, the NIG prior of Section~\ref{sec:BRARnormal} is used in the NIX parameterization
\[
p(\mu_i,\sigma_i^2)=\mathrm{NIX}(\mu_{0,i},\kappa_{0,i},\nu_{0,i},\sigma_{0,i}^2),
\]
with reparameterization
\[
\mu_{0,i}=m_{0,i}, \qquad
\kappa_{0,i}=V_{0,i}, \qquad
\nu_{0,i}=2a_{0,i}, \qquad
\sigma_{0,i}^2=\frac{b_{0,i}}{a_{0,i}}.
\]
Under the ESS construction of Section~\ref{sec:BRARnormal},
\[
\kappa_{0,i}=\mathrm{ESS}_i,\qquad \nu_{0,i}=\mathrm{ESS}_i-1,\qquad \sigma_{0,i}^2=\sigma_{\mathrm{true},i}^2.
\]

\subsection{Posterior Updating}
\label{sec:posterior}
Let $y_i=(y_{i,1},\dots,y_{i,n_i})$ denote the observed outcomes in group $i$, with sample mean $\bar y_i$. Given a NIX prior
\[
(\mu_i,\sigma_i^2)\sim \mathrm{NIX}(\mu_{0,i},\kappa_{0,i},\nu_{0,i},\sigma_{0,i}^2),
\]
the posterior is again NIX:
\[
(\mu_i,\sigma_i^2 \mid y_i)\sim \mathrm{NIX}(\mu_{n,i},\kappa_{n,i},\nu_{n,i},\sigma_{n,i}^2),
\]
where
\[
\kappa_{n,i}=\kappa_{0,i}+n_i,
\]
\[
\nu_{n,i}=\nu_{0,i}+n_i,
\]
\[
\mu_{n,i}=\frac{\kappa_{0,i}\mu_{0,i}+n_i\bar y_i}{\kappa_{0,i}+n_i},
\]
and
\[
\sigma_{n,i}^2=
\frac{1}{\nu_{n,i}}
\left(
\nu_{0,i}\sigma_{0,i}^2
+
\sum_{j=1}^{n_i}(y_{i,j}-\bar y_i)^2
+
\frac{n_i\kappa_{0,i}}{\kappa_{0,i}+n_i}(\bar y_i-\mu_{0,i})^2
\right).
\]

\subsection{Marginal Posterior of the Mean}
\label{sec:marginal}
Integrating out $\sigma_i^2$ yields the marginal posterior of $\mu_i$:
\[
p(\mu_i \mid \mathcal{H}_{t-1},\theta)
=
\int_0^\infty p(\mu_i,\sigma_i^2 \mid \mathcal{H}_{t-1},\theta)\,d\sigma_i^2.
\]
Under the NIX parameterization, this marginal distribution is Student-$t$ with location $\mu_{n,i}$, scale $\sqrt{\sigma_{n,i}^2/\kappa_{n,i}}$, and $\nu_{n,i}$ degrees of freedom:
\[
\mu_i \mid \mathcal{H}_{t-1},\theta \sim t_{\nu_{n,i}}
\left(
\mu_{n,i},\,
\sqrt{\frac{\sigma_{n,i}^2}{\kappa_{n,i}}}
\right).
\]

\subsection{Standardized Student-t Form}
\label{sec:studentt}
For $x\in\mathbbm{R}$, define
\[
z_{n,i}(x)=\frac{x-\mu_{n,i}}{\sqrt{\sigma_{n,i}^2/\kappa_{n,i}}}.
\]
Then the marginal density and cumulative distribution function of $\mu_i$ are
\[
f_{\mu_i\mid \mathcal{H}_{t-1},\theta}(x)
=
\frac{1}{\sqrt{\sigma_{n,i}^2/\kappa_{n,i}}}
\,f_{t_{\nu_{n,i}}}\!\bigl(z_{n,i}(x)\bigr),
\]
\[
F_{\mu_i\mid \mathcal{H}_{t-1},\theta}(x)
=
F_{t_{\nu_{n,i}}}\!\bigl(z_{n,i}(x)\bigr),
\]
where $f_{t_\nu}$ and $F_{t_\nu}$ denote the standard Student-$t$ density and distribution function with $\nu$ degrees of freedom.

\subsection{Allocation Probability Computation}
\label{sec:allocprob}
Let arm $0$ denote control and arm $1$ treatment. Since lower outcome values indicate clinical improvement, the posterior superiority probability for arm $1$ is
\[
\pi_{t,1}
=
\Pr(\mu_1<\mu_0 \mid \mathcal{H}_{t-1},\theta).
\]
Hence
\[
\pi_{t,1}
=
\int_{-\infty}^{\infty}
F_{\mu_1\mid \mathcal{H}_{t-1},\theta}(x)\,
f_{\mu_0\mid \mathcal{H}_{t-1},\theta}(x)\,dx.
\]
Equivalently, for a standard Student-$t$ variate $Z\sim t_{\nu_{n,0}}$,
\[
\pi_{t,1}
=
\mathbbm{E}_Z
\left[
F_{t_{\nu_{n,1}}}
\left(
\frac{(\mu_{n,0}-\mu_{n,1})+\sqrt{\sigma_{n,0}^2/\kappa_{n,0}}\,Z}
{\sqrt{\sigma_{n,1}^2/\kappa_{n,1}}}
\right)
\right].
\]

The integrand has no closed-form antiderivative. The difference $\mu_1-\mu_0$ of two independent non-standard Student-$t$ variates with unequal degrees of freedom is the Bayesian analogue of the classical Behrens-Fisher problem~\citep{behrens1929,fisher1935}.

\subsubsection{Welch-Satterthwaite Approximation}
\label{sec:ws}
The Welch-Satterthwaite (WS) approximation~\citep{satterthwaite1946,welch1947} replaces the integral by a single Student-$t$ CDF evaluation. With marginal posterior scales
\[
\tau_i^2 \;=\; \frac{\sigma_{n,i}^2}{\kappa_{n,i}},\qquad i\in\{0,1\},
\]
matching the first two moments of $\tau_0^2V_0+\tau_1^2V_1$, $V_i\sim\chi^2_{\nu_{n,i}}/\nu_{n,i}$, to a scaled chi-square gives
\[
\nu_{\mathrm{eff}}
\;=\;
\frac{\bigl(\tau_0^2+\tau_1^2\bigr)^{2}}
{\dfrac{\tau_0^{4}}{\nu_{n,0}}+\dfrac{\tau_1^{4}}{\nu_{n,1}}},
\]
but does not derive the distribution of $\mu_1-\mu_0$, whose Student-$t$ components are scale mixtures over inverse chi-squares. By analogy with the frequentist Behrens-Fisher problem, WS treats the standardized difference
$\{(\mu_1-\mu_0)-(\mu_{n,1}-\mu_{n,0})\}/\sqrt{\tau_0^2+\tau_1^2}$ as standard Student-$t$ with
$\nu_{\mathrm{eff}}$ degrees of freedom, yielding
\[
\widehat{\pi}_{t,1}^{\,\mathrm{WS}}
\;=\;
F_{t_{\nu_{\mathrm{eff}}}}\!\left(
\frac{\mu_{n,0}-\mu_{n,1}}{\sqrt{\tau_0^2+\tau_1^2}}
\right).
\]
With $\nu_{n,i}=\nu_{0,i}+n_i$, both posteriors tend to normal as $\min(\nu_{n,0},\nu_{n,1})\to\infty$, and WS recovers the exact normal limit.

\subsubsection{Accuracy and Runtime Benchmark}
\label{sec:ws_sim}

\simhead{Simulation Study Design}

To quantify the practical cost of using the WS approximation of Web Appendix~\ref{sec:ws} instead of an exact numerical evaluation of the posterior superiority probability $\pi_{t,1}$ of Web Appendix~\ref{sec:allocprob}, we benchmark it against fixed-node Gauss-Legendre (GL) quadrature with $n\in\{4,16,32\}$ nodes, applied after the substitution $Z=\tan(\pi v/2)$, $v\in(-1,1)$. The reference solution is adaptive Gauss-Kronrod quadrature from \texttt{QuadGK.jl}~\citep{QuadGK} with relative tolerance $10^{-12}$ and absolute tolerance $10^{-14}$, whose residual quadrature error lies several orders of magnitude below any approximation under test and is therefore treated as exact.

Test cases span all $\mathrm{ESS}\in\{2,3,\ldots,140\}$ and five prior locations $m_{0,i}\in\{-1.8,-0.9,0,0.9,1.8\}$, each evaluated both as the prior alone and as the posterior after $n=70$ observations per arm. Both arms share the prior ESS and location and follow the ESS construction of Web Appendix~\ref{sec:priorspec}. Each posterior case uses one simulated data set drawn with the planning alternative means, $\mu^{\mathrm{true}}_1=-0.5$ and $\mu^{\mathrm{true}}_0=0$. To stress WS where the Student-$t$ collapse is most likely to deteriorate, the control-arm variance takes three levels,
\[
\sigma_{\mathrm{true},0}^2\in\{0.81,\,0.2025,\,3.24\}=\sigma_{\mathrm{true},1}^2\cdot\{1,\,\tfrac{1}{4},\,4\},
\]
with $\sigma_{\mathrm{true},1}^2=0.81$ fixed. With common random numbers across regimes, only the variance asymmetry varies. For each (ESS, regime, method) triple we record the maximum absolute and root-mean-square errors of the estimated $\pi_{t,1}$ against the QuadGK reference, and the median wall-clock runtime per evaluation (prior case with $m_{0,i}=0$) reported by \texttt{BenchmarkTools.jl}~\citep{BenchmarkTools}. All benchmarks ran single-threaded on an AMD EPYC~9734 (Zen-4c) core under Julia~1.11.5 \citep{Bezanson2017}, with aggregation and plotting in R~4.5.2 \citep{RCoreTeam2025}.

\simhead{Simulation Study Results}

\begin{figure}[H]
    \centering
    \includegraphics[width=\textwidth]{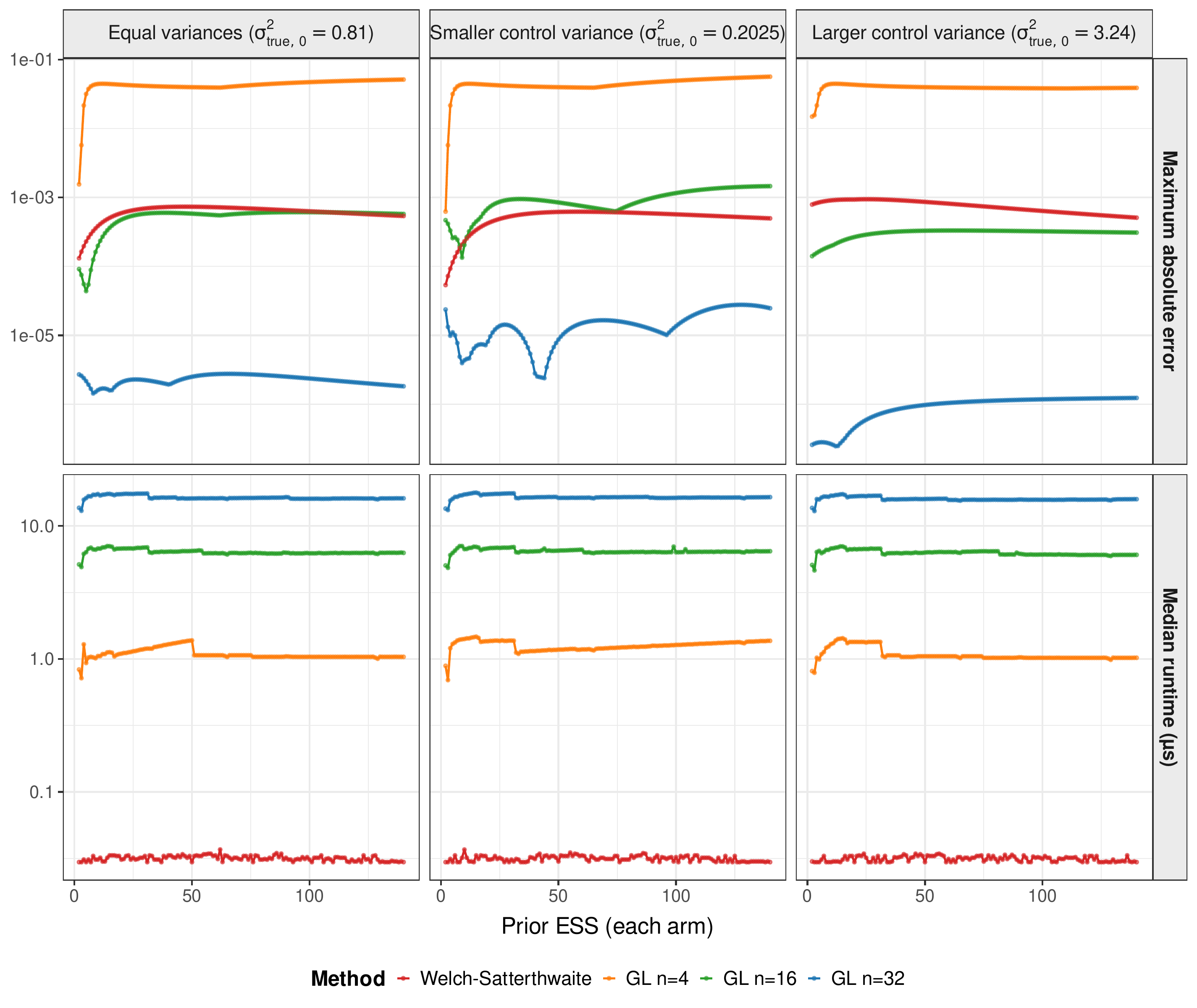}
    \caption{Maximum absolute error relative to the QuadGK reference (top) and median runtime per evaluation (bottom) of the Welch-Satterthwaite approximation and Gauss-Legendre quadrature ($n\in\{4,16,32\}$ nodes), by prior ESS of each arm and variance regime.}
    \label{fig:gl-vs-ws}
\end{figure}

Web Table~\ref{tab:gl-vs-ws} and Web Figure~\ref{fig:gl-vs-ws} summarize accuracy and runtime. WS attains a mean maximum absolute error of $6.3\times 10^{-4}$, comparable to that of a 16-node GL rule (ratio of mean maximum errors $0.94$), while being roughly $200$ times faster per evaluation. Because $\pi_{t,1}$ is evaluated at every interim allocation and rerandomization step, the per-call cost dominates the simulation budget.

\begin{table}[H]
\centering
\caption{Runtime and accuracy of Gauss-Legendre quadrature relative to the Welch-Satterthwaite approximation, averaged over the full ESS grid and the three variance regimes. Runtime ratio: mean of the cellwise ratios of GL to WS runtime. Error ratio: mean GL maximum error divided by mean WS maximum error (values $>1$ indicate WS is more accurate).}
\label{tab:gl-vs-ws}
\begin{tabular}{lrr}
\toprule
Method & Runtime ratio (GL/WS) & Error ratio (GL/WS) \\
\midrule
GL $n=4$  & $36.3\times$   & $67.4\times$    \\
GL $n=16$ & $202.1\times$  & $0.94\times$    \\
GL $n=32$ & $515.6\times$  & $0.00959\times$ \\
\bottomrule
\end{tabular}
\end{table}

\subsection{Prior Deviation from the Ground Truth and the Exploration-Exploitation Balance}
\label{sec:appendixPriorMisspec}
\label{sec:appendixPrior}

The prior's sequential-design effect on allocation (Section~\ref{sec:BRAR}) turns the position of $m_{0,i}$ relative to the true data-generating means $\mu_i^{\mathrm{true}}$ into a design lever rather than a modeling assumption that is simply right or wrong. Deviations in either direction predictably tilt early allocation, making $m_{0,i}$ worth optimizing alongside $N_{\mathrm{init}}$ and $c$. Because BRAR allocates on posterior superiority and lower outcome values indicate better effectiveness in our setting, the two directions act as follows:
\begin{itemize}
    \item \emph{A prior that overstates effectiveness promotes exploration.} Suppose the true data-generating means $\mu_i^{\mathrm{true}}$ are around $10$ while the priors are centered at $5$. The first sampled patient yields an observation well above $5$, raising that arm's posterior mean and making it appear less effective. The unsampled arm, still anchored at the optimistic prior of $5$, now appears more effective, raising its allocation probability and promoting exploration.
    \item \emph{A prior that understates effectiveness accelerates exploitation.} Conversely, if the priors are centered well above the true data-generating means (e.g., at $15$), the first sampled patient yields an observation well below $15$, sharply lowering that arm's posterior mean while the unsampled arm remains anchored at $15$. The sampled arm now looks substantially more effective, accelerating early exploitation.
\end{itemize}
Neither direction is an error to be avoided. The preferred direction depends on the trial objective. The calibration search range $m_{0,0}=m_{0,1}\in[-4,4]$ therefore deliberately extends well beyond the planning value on both sides.

\section{Testing Procedures and Monte Carlo Standard Errors}
\label{sec:testprocedures}

\subsection{Welch \texorpdfstring{$t$}{t}-Test}

The Welch $t$-test uses the statistic
\[
t \;=\; \frac{\bar{Y}_1-\bar{Y}_0}{\sqrt{\frac{s_1^2}{n_1}+\frac{s_0^2}{n_0}}},
\]
where $\bar{Y}_1$ and $\bar{Y}_0$ denote the sample means of the treatment and control arms, respectively. Large negative values of $t$ favor $H_1$, and $H_0$ is rejected whenever
\[
t < -t_{1-\alpha,\nu}
\]
for a one-sided test at level $\alpha$, where $t_{1-\alpha,\nu}$ is the critical value of the $t$-distribution with $\nu$ Satterthwaite degrees of freedom~\citep{satterthwaite1946}. However, RAR data violate the test's assumption of independently generated data \citep{Deliu2025, Villar2015}.

\subsection{Randomization Test}

The randomization test is commonly used with RAR data. \citet{Simon2011} introduced a general framework for these tests covering arbitrary outcome types. The observed outcome sequence \(Y\) is treated as fixed, and the RAR rule with hyperparameters \(\theta\) is replayed under the null hypothesis to generate new treatment-assignment vectors \(A^\ast\), for each of which the test statistic $\mathrm{RT}$, the Welch $t$-statistic, is recomputed. Following \citet{Simon2011}, the null distribution of $\mathrm{RT}$ is the distribution of \(\mathrm{RT}(Y,A^\ast)\) conditional on \(Y\).

Inference is based on a one-sided Monte Carlo randomization $p$-value, following \citet{north2002}. The $p$-value is the conditional lower-tail probability
\[
p \;=\; \Pr\!\bigl(\mathrm{RT}(Y,A^\ast)\le \mathrm{RT}_{\mathrm{obs}} \mid Y\bigr),
\qquad \mathrm{RT}_{\mathrm{obs}} = \mathrm{RT}(Y,A).
\]
This probability is approximated by generating $B$ independent assignment vectors $A^{(1)},\dots,A^{(B)}$ according to the randomization rule, computing $\mathrm{RT}^{(b)} = \mathrm{RT}\!\bigl(Y, A^{(b)}\bigr)$, and estimating the $p$-value as
\[
\hat p \;\approx\; \frac{1+\sum_{b=1}^B \mathbbm{1}\!\left(\mathrm{RT}^{(b)} \le \mathrm{RT}_{\mathrm{obs}}\right)}{B+1}.
\]
The null hypothesis is rejected at level $\alpha$ if $\hat p \le \alpha$.

\subsection{AP Test}
\label{sec:aptest}

\citet{Barnett2023} build their approach on patient-benefit-oriented RAR, which skews allocation probabilities towards the currently better-performing arm. Under such algorithms, a truly superior experimental arm tends to drive the posterior superiority probability $\pi_{t,1}$ above $0.5$ more frequently, and the transformed allocation probability $\pi^c_{t,1}$ inherits this drift. Under symmetric and well-calibrated designs with equal treatment effects, no directional drift is expected. In asymmetric prior settings, however, allocation probabilities may drift even under $H_0$, which is why the AP critical value must be calibrated under the full design-specific null mechanism.

Adapted to our design, the statistic of \citet{Barnett2023} is
\[
\mathrm{AP}_T = \sum_{t = t_{\min}}^{T} \mathbbm{1}\{\pi^c_{t,1} > 0.5\},
\]

which counts how often the transformed allocation probability exceeds $0.5$ after the run-in period $t_{\min}$, excluding initial allocation probabilities. Larger values of $\mathrm{AP}_T$ therefore provide evidence that the observed allocation path is more consistent with a truly superior experimental treatment than with the design-specific null. We use the last-block AP test of \citet{Zetterstrom2026}, based solely on the final allocation probability,
\[
\mathrm{AP}_T^{\mathrm{next}} = \pi^{c}_{T+1,1}.
\]

As only this probability enters, the run-in $t_{\min}$ drops out, simplifying the statistic. Critical values reported in this supplement are on the log-odds scale $c\,\mathrm{logit}(\pi_{T+1,1})$.

The null distribution of the test statistic is obtained by design-specific simulation, since an analytical derivation is intractable. The null hypothesis is rejected at level $\alpha$ if $\mathrm{AP}_T^{\mathrm{next}} > q_\alpha$, where $q_\alpha$ is the $(1-\alpha)$-quantile of the simulated null distribution.

\subsection{Monte Carlo Standard Errors}
\label{sec:mcse}

For the $t$-test, each simulated trial yields a rejection indicator. Thus, for a power or type~I error estimate based on \(n_{\mathrm{sim}}\) independent simulated trials, the usual binomial MCSE applies:
\begin{equation}
  \label{eq:mcse_binomial}
  \mathrm{MCSE}_{\text{bin}}(\hat{P})
  =
  \sqrt{\frac{\hat{P}(1-\hat{P})}{n_{\mathrm{sim}}}}.
\end{equation}
The same expression applies to the implemented randomization test with \(B\) rerandomizations per trial, if the finite-\(B\) procedure itself is the procedure evaluated. In each simulated trial, the null is rejected independently if \(\hat p \le \alpha\). The finite number of rerandomizations can introduce additional within-trial simulation noise and may slightly change the operating characteristics relative to the ideal \(B=\infty\) randomization test \citep{davidson2000}. However, this noise is independent across trials and creates no common threshold error shared by all \(n_{\mathrm{sim}}\) trials. Hence equation~\eqref{eq:mcse_binomial} approximates the across-trial MCSE of the implemented randomization test well. With \(B=1{,}000\), we treat the remaining finite-\(B\) effect as negligible relative to the main simulation error.

For the AP~test, the critical value
\(\hat q_\alpha\) is the empirical \((1-\alpha)\)-quantile of the null distribution of \(\mathrm{AP}_T^{\mathrm{next}}=\pi^{c}_{T+1,1}\), estimated once from the \(n_{\mathrm{sim}}\) simulated \(H_0\) trials. This same estimated critical value is then applied to a second, independent set of \(n_{\mathrm{sim}}\) simulated trials under the alternative. Consequently, errors in \(\hat q_\alpha\) affect all alternative trials in the same direction and do not average out across the \(n_{\mathrm{sim}}\) rejection indicators.

Let
\[
  \hat q_\alpha =
  Q_{1-\alpha}\!\left(\pi^{(1)}_{H_0},\ldots,\pi^{(n_{\mathrm{sim}})}_{H_0}\right),
  \qquad
  \hat P =
  \frac{1}{n_{\mathrm{sim}}}\sum_{i=1}^{n_{\mathrm{sim}}}
  \mathbbm{1}\!\left\{\pi^{(i)}_{H_A} > \hat q_\alpha\right\}.
\]
Applying the law of total variance gives
\[
  \mathrm{Var}(\hat P)
  =
  E\!\left[\mathrm{Var}(\hat P\mid \hat q_\alpha)\right]
  +
  \mathrm{Var}\!\left(E[\hat P\mid \hat q_\alpha]\right).
\]
The first term is the usual binomial component, conditional on the estimated critical value. The second term is non-zero because
\[
  E[\hat P\mid \hat q_\alpha]
  =
  1-F_1(\hat q_\alpha),
\]
where \(F_1\) denotes the distribution function of \(\mathrm{AP}_T^{\mathrm{next}}\) under \(H_A\).

Under the usual regularity conditions for sample quantiles \citep[Theorem~2.3.3]{serfling1980},
\begin{equation}
  \label{eq:quantile_var}
  \mathrm{Var}(\hat q_\alpha)
  \approx
  \frac{\alpha(1-\alpha)}
       {n_{\mathrm{sim}}\, f_0(q_\alpha)^2},
\end{equation}
where \(f_0(q_\alpha)\) is the density of \(\mathrm{AP}_T^{\mathrm{next}}\) under \(H_0\) at the true critical value \(q_\alpha\). Applying the delta method to
\(P=1-F_1(q_\alpha)\) yields
\begin{equation}
  \label{eq:mcse_ap}
  \mathrm{MCSE}_{\mathrm{AP}}(\hat P)
  \approx
  \sqrt{
    \frac{\hat P(1-\hat P)}{n_{\mathrm{sim}}}
    +
    \frac{f_1(\hat q_\alpha)^2\,\alpha(1-\alpha)}
         {n_{\mathrm{sim}}\,f_0(\hat q_\alpha)^2}
  },
\end{equation}
where \(f_1(\hat q_\alpha)\) denotes the corresponding density under \(H_A\). Thus, unlike for the $t$-test and the randomization test, $\mathrm{MCSE}_{\mathrm{AP}}$ contains an additional critical-value estimation component. This component is large when \(f_1(q_\alpha)/f_0(q_\alpha) \gg 1\), which happens when a small \(\alpha\) places \(q_\alpha\) far into the tail of the \(H_0\) distribution, where \(f_0(q_\alpha)\) is small, while at moderate power (\(P \approx 0.5\)) \(q_\alpha\) falls near the center of the \(H_A\) distribution, where \(f_1(q_\alpha)\) is large. This component is structurally analogous to the problem analyzed by \citet{davidson2000} for bootstrap tests, where the critical value is likewise estimated from a finite number of resamples rather than known analytically.

The shared critical value is a property of the implementation rather than of the AP~test itself. Estimating \(\hat q_\alpha\) for each simulated \(H_A\) trial from its own independent \(H_0\) sample would make the threshold errors independent across trials, so that they average out and the across-trial MCSE reduces to the binomial expression of equation~\eqref{eq:mcse_binomial}. The randomization test has this structure through its \(B\) rerandomizations per trial. The price is a separate null simulation for each alternative trial, which multiplies the simulation effort by \(n_{\mathrm{sim}}\) and is not attractive at the budgets used here. We therefore retain the shared critical value and account for its contribution through the bootstrap of Web Appendix~\ref{sec:mcse_bootstrap}.

\subsubsection{Practical MCSE Estimation via Two-Sample Bootstrap}
\label{sec:mcse_bootstrap}

Equation~\eqref{eq:mcse_ap} is useful for interpretation, but direct evaluation requires density estimation at an extreme quantile, which introduces finite-sample bias due to the convexity of \(1/f_0^2\) \citep[cf.][Section~3]{koehler2009}. We therefore estimate the MCSE of the AP~test using a two-sample bootstrap that avoids estimating \(f_0\) and \(f_1\) directly.

For each bootstrap replication \(b=1,\ldots,B_{\mathrm{boot}}\), we draw independently with replacement one bootstrap sample each from the simulated \(H_0\) and \(H_A\) values. We then recompute both the critical value and the power estimate:
\[
  \hat q^{*}_{\alpha,b}
  =
  Q_{1-\alpha}\!\left(\pi^{(1)*}_{H_0,b},\ldots,\pi^{(n_{\mathrm{sim}})*}_{H_0,b}\right),
  \qquad
  \hat P^{*}_{b}
  =
  \frac{1}{n_{\mathrm{sim}}}\sum_{i=1}^{n_{\mathrm{sim}}}
  \mathbbm{1}\!\left\{\pi^{(i)*}_{H_A,b} > \hat q^{*}_{\alpha,b}\right\}.
\]
The AP~MCSE is estimated by
\begin{equation}
  \label{eq:mcse_boot}
  \widehat{\mathrm{MCSE}}_{\mathrm{AP}}(\hat P)
  =
  \mathrm{sd}\!\left(\hat P^{*}_{1},\ldots,\hat P^{*}_{B_{\mathrm{boot}}}\right).
\end{equation}
The key feature is that \(\hat q^{*}_{\alpha,b}\) and \(\hat P^{*}_{b}\) are computed jointly within each replication: a more extreme bootstrap critical value reduces the bootstrap power estimate and vice versa. This coupling propagates the quantile-estimation variance from equation~\eqref{eq:quantile_var} into the bootstrap standard deviation without requiring evaluation of \(f_0\) at \(q_\alpha\). For type~I error, the same procedure is applied with an independent second \(H_0\) evaluation sample in place of the \(H_A\) sample. Reusing the \(H_0\) sample that estimates \(\hat q_\alpha\) for evaluation would artificially constrain the empirical rejection rate near \(\alpha\). We used \(B_{\mathrm{boot}} = 2{,}000\) bootstrap replications.

\section{Additional Simulation Studies}
\label{sec:additional_simulations}

\subsection{Clipping}
\label{sec:clipping}

\simhead{Simulation Study Design}

We simulated BRAR to isolate the effect of clipping. This known-variance example follows a higher-is-better endpoint convention, unlike the main HbA1c setting, and the allocation and testing rules are oriented accordingly. Under the alternative hypothesis, treatment outcomes followed \(N(\mu^{\mathrm{true}}_1,1)\) with \(\mu^{\mathrm{true}}_1=10.3\), and control outcomes followed \(N(\mu^{\mathrm{true}}_0,1)\) with \(\mu^{\mathrm{true}}_0=10\), whereas under the null hypothesis both arms followed \(N(10,1)\). The total sample size was \(T=100\), with $N_{\mathrm{init}}=4$, prior mean \(\mu_{\mathrm{prior}}=10.0\), prior standard deviation \(\sigma_{\mathrm{prior}}=1.0\), tuning parameter \(c=0.5\), and one-sided significance level \(\alpha=0.10\).

Clipping was varied from \(0.50\) to \(0.99\) in increments of \(0.01\), with allocation probabilities constrained to the interval \([1-\text{clipping},\,\text{clipping}]\). For each clipping value, the AP test and the randomization test were evaluated, the latter with a pooled \(t\)-statistic recalculated under each of \(1{,}000\) rerandomizations per trial. Each scenario was simulated with \(100{,}000\) Monte Carlo repetitions. The AP critical value was the empirical $(1-\alpha)$-quantile of the statistic in the null trials, which were simulated independently of the trials under the alternative. We assessed power and $p^*$.

\simhead{Simulation Study Results}
The results show a trade-off between $p^*$ and power across the testing procedures considered. As clipping becomes more restrictive, $p^*$ decreases because tighter bounds force a non-negligible allocation probability to the inferior arm. For the randomization test, power increases with more restrictive clipping and approaches that of a \(t\)-test under ER, because strong clipping suppresses adaptivity and moves the design towards fixed randomization.

\begin{figure}[H]
    \centering
    \includegraphics[width=\textwidth]{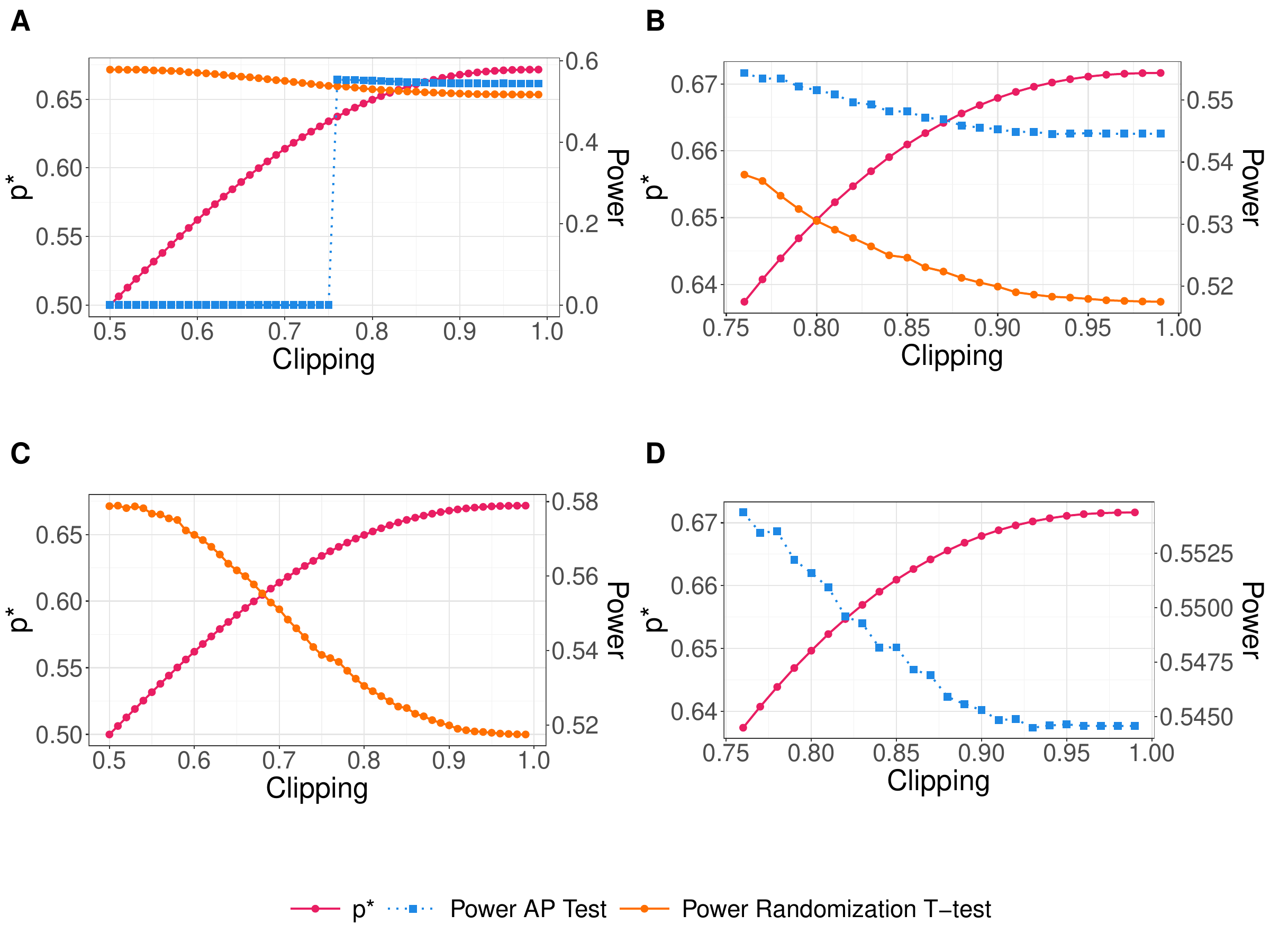}
    \caption{Effect of clipping on $p^*$ and statistical power of the AP test and the randomization test in the known-variance scenario.}
    \label{fig:clipping}
\end{figure}

For the AP test, the same qualitative trade-off is observed only once clipping is sufficiently weak to permit positive power. Under restrictive clipping, the AP test has zero power (panel~A of Web Figure~\ref{fig:clipping}). This occurs because the test statistic is the clipped allocation probability, which under \(H_0\) sits at the clipping bound with probability greater than \(\alpha\), so the calibrated critical value equals that bound and the strict rejection rule never rejects. Once clipping is relaxed beyond this threshold, the AP test exhibits the same trade-off between $p^*$ and power as the randomization test (panels~B to~D of Web Figure~\ref{fig:clipping}).

A test based on the unclipped posterior superiority probability would avoid the boundary ties that eliminate power under restrictive clipping. We did not pursue this alternative.

\subsection{Illustrative Calibrated Scenarios}
\label{sec:illustrative_scenarios}

Web Table~\ref{table_examples} reports four configurations from the two simulation studies attaining approximately $90\%$ power, alongside the $t$-test under ER as a benchmark. For the AP test, the critical value was calibrated at the common-mean null $(0,0)$, whereas the randomization test used its conditional rerandomization distribution.

\begin{table}[H]
\centering
\caption{Example hyperparameter combinations achieving approximately 90\% power, with the $t$-test under ER as a baseline.}
\label{table_examples}
\setlength{\tabcolsep}{3.5pt}
\begin{tabular}{ldddddd}
\toprule
& \multicolumn{2}{c}{Prior specification} & \multicolumn{2}{c}{Allocation control} & \multicolumn{2}{c}{Trial operating characteristics} \\
\cmidrule(lr){2-3}\cmidrule(lr){4-5}\cmidrule(lr){6-7}
Test type & \multicolumn{1}{c}{$m_{0,i}$} & \multicolumn{1}{c}{$\mathrm{ESS}_0$} & \multicolumn{1}{c}{$N_{\mathrm{init}}$} & \multicolumn{1}{c}{$c$} & \multicolumn{1}{c}{Power (\%)} & \multicolumn{1}{c}{$p^*$} \\
\midrule
AP test  & 0.00 & 10 & 52 & 1.0 & 90.7 & 0.796 \\
AP test  & -1.80 & 5 & 68 & 1.0 & 90.3 & 0.709 \\
Randomization test & -1.575 & 10 & 4 & 0.25 & 89.6 & 0.579 \\
Randomization test & -1.35 & 20 & 108 & 1.0 & 90.1 & 0.568 \\
\midrule
$t$-test (equal rand.) & \multicolumn{4}{c}{--} & \multicolumn{1}{c}{$\approx 90$} & 0.500 \\
\bottomrule
\end{tabular}
\end{table}

\subsection{Type~I Error and Power as a Function of the Prior Location \texorpdfstring{$m_{0,i}$}{m0i}}
\label{sec:appendixM}

\begin{figure}[H]
  \centering
  \includegraphics[width=\textwidth]{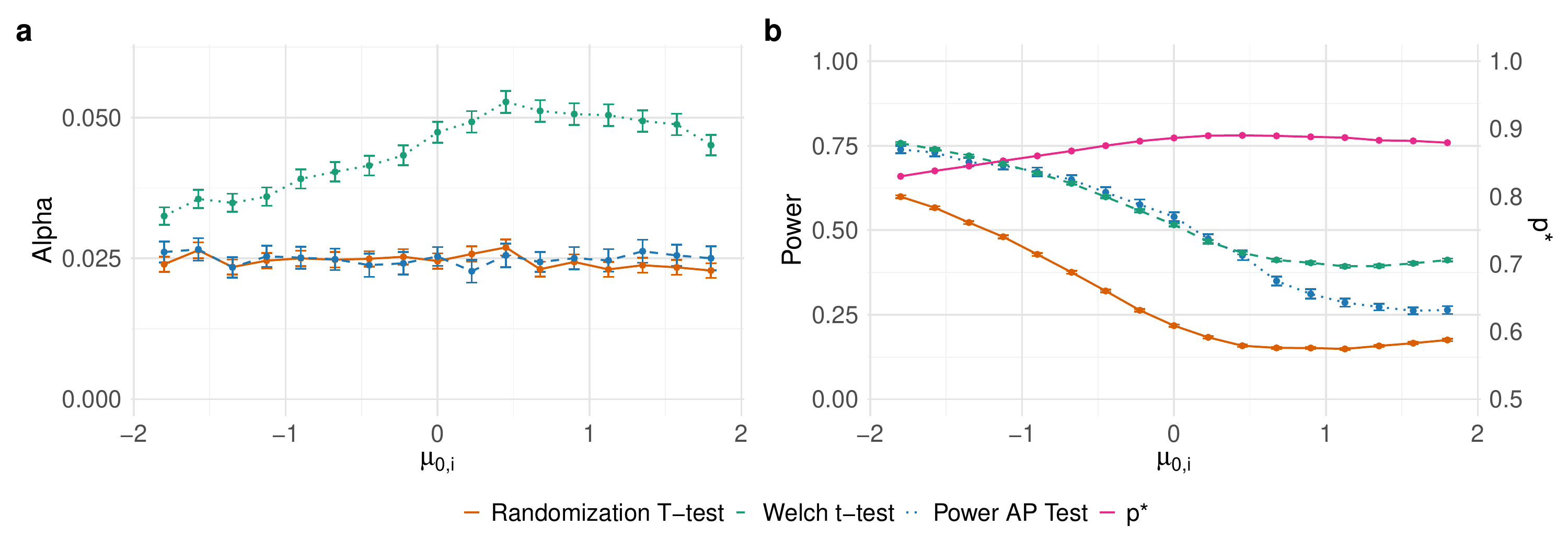}
  \caption[Type~I error and $p^*$-power trade-off for varying prior location $m_{0,i}$]{Type~I error and $p^*$-power trade-off for varying prior location $m_{0,i}$ ($\mathrm{ESS}_0 = \mathrm{ESS}_1 = 2$, $c = 1$, $N_{\mathrm{init}} = 4$, $T = 140$). \textbf{(a)}~Type~I error. The randomization test and the AP test remain at the nominal level throughout, while the Welch $t$-test's type~I error rate exceeds it for every $m_{0,i}$, most near $m_{0,i} = 0.45$. \textbf{(b)}~$p^*$ increases with $m_{0,i}$ and plateaus once $m_{0,i}$ exceeds approximately $0.5$.}
  \label{fig:combined-m}
\end{figure}

Web Figure~\ref{fig:combined-m} shows the type~I error and power-$p^*$ trade-off for varying $m_{0,i}$.

In Web Figure~\ref{fig:combined-m}(a), the Welch $t$-test is uncalibrated for RAR. Its type~I error rate depends systematically on $m_{0,i}$ through the exploration-versus-exploitation mechanism described in Web Appendix~\ref{sec:appendixPriorMisspec}, since $m_{0,i}$ shifts the allocation trajectory even under $H_0$. The power and $p^*$ pattern in panel~(b) matches that in Section~\ref{sec:type1_error}.

\subsection{Second Simulation Study: Effects of Burn-in, Prior Location, and \texorpdfstring{$\mathrm{ESS}_0$}{ESS0}}
\label{sec:appendixC}

\begin{table}[H]
  \centering
  \caption{Number of simulation scenarios and share in which the randomization test has higher or lower estimated power than the AP test, split by simulation study and combined.}
  \label{tab:power_comparison_rt_vs_ap}
  \begin{tabular}{lrrr}
    \toprule
    Simulation study
      & Scenarios
      & Power$_{\text{Rand}} >$ Power$_{\text{AP}}$
      & Power$_{\text{Rand}} <$ Power$_{\text{AP}}$ \\
    \midrule
    First (varying $c$)                  & 544    & 4 \;(0.74\,\%)  & 540 \;(99.26\,\%) \\
    Second (varying $N_{\mathrm{init}}$) & 2\,380 & 6 \;(0.25\,\%)  & 2\,374 \;(99.75\,\%) \\
    \midrule
    \textbf{Combined}                    & 2\,924 & 10 \;(0.34\,\%) & 2\,914 \;(99.66\,\%) \\
    \bottomrule
  \end{tabular}
\end{table}

\begin{figure}[H]
    \centering
    \includegraphics[width=\textwidth]{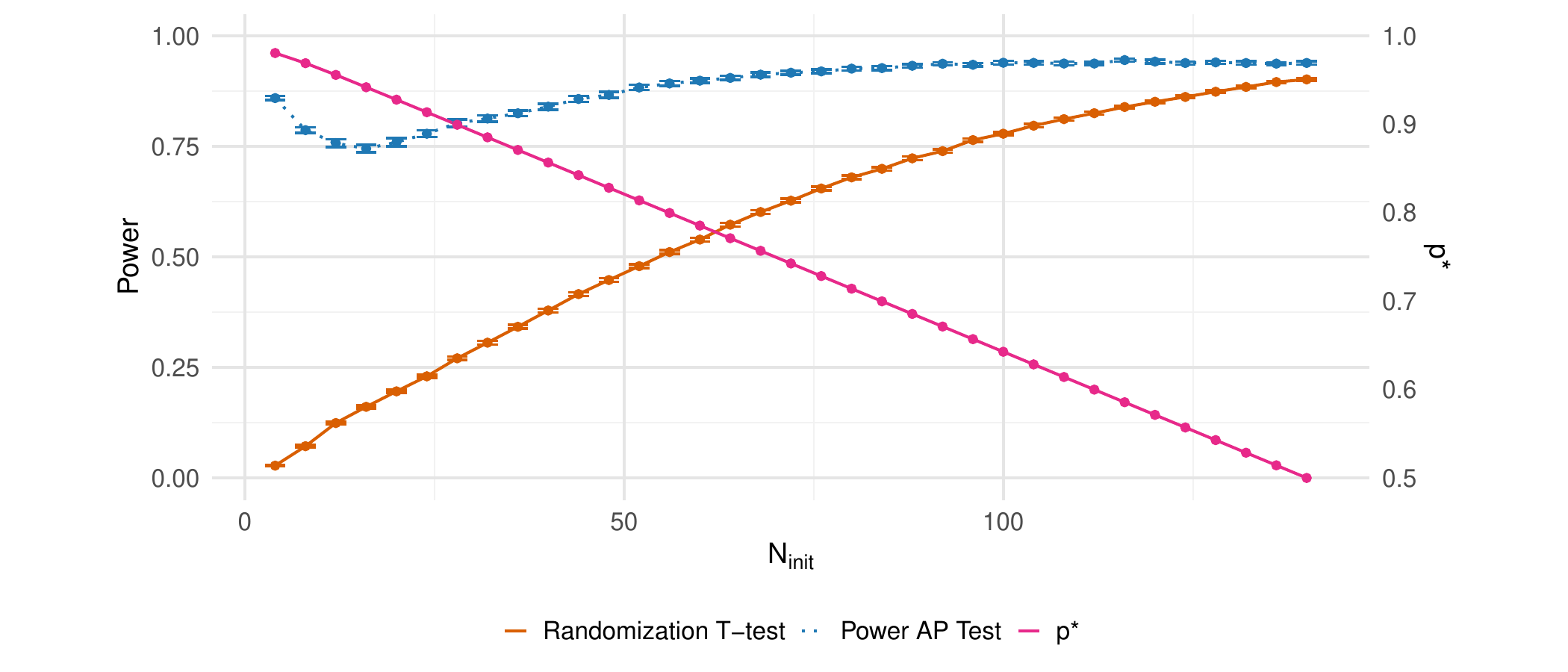}
    \caption{Example of a $p^*$-power trade-off for varying $N_{\mathrm{init}}$, with $c = 1$, $\mathrm{ESS}_0=20$, $\mathrm{ESS}_1=2$, $m_{0,i} = 1.125$, and total sample size $T = 140$.}
    \label{fig:burnin}
\end{figure}

\begin{figure}[H]
    \centering
    \includegraphics[width=\textwidth]{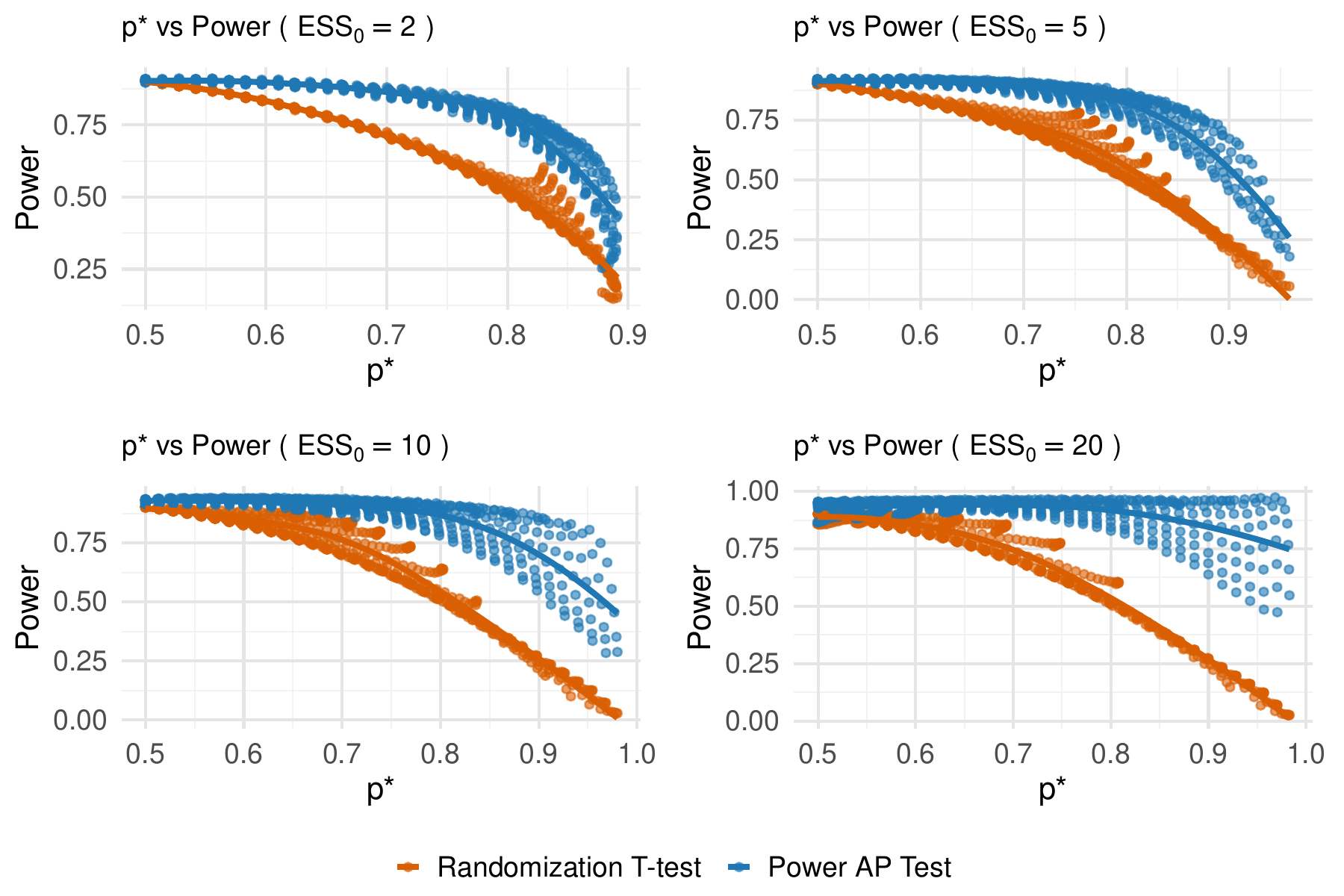}
    \caption{Scatterplot of the $p^*$-power relationship across all simulated configurations in the second simulation study.}
    \label{fig:ens_power_tradeoff_burnin}
\end{figure}

The second simulation study (Web Figure~\ref{fig:ens_power_tradeoff_burnin}) fixed $c$ at $1.0$ and varied $N_{\mathrm{init}}$, $m_{0,i}$, and $\mathrm{ESS}_0$. For $\mathrm{ESS}_0 = 20$ and $m_{0,i} \ge 1.125$, a short burn-in lowered AP power below $0.80$, to minima of $0.75$, $0.66$, $0.56$, and $0.47$ for $m_{0,i} = 1.125$, $1.35$, $1.575$, and $1.8$, respectively (Web Figure~\ref{fig:burnin} shows $m_{0,i} = 1.125$), while the randomization test reached at most $0.38$ for $N_{\mathrm{init}} \le 40$. Larger deviations of $m_{0,i}$ from the true mean require larger $N_{\mathrm{init}}$ to maintain AP power at or above $0.80$, from $N_{\mathrm{init}} = 28$ at $m_{0,i} = 1.125$ to $52$ at $m_{0,i} = 1.8$.

In every configuration with $N_{\mathrm{init}}<T$, the AP test had higher estimated power than the randomization test (Web Table~\ref{tab:power_comparison_rt_vs_ap}).

\begin{table}[H]
\centering
\begin{tabular}{lcccc}
\toprule
Test & $\mathrm{ESS}_0=2$ & $\mathrm{ESS}_0=5$ & $\mathrm{ESS}_0=10$ & $\mathrm{ESS}_0=20$ \\
\midrule
Randomization test & $-0.967$ & $-0.968$ & $-0.955$ & $-0.944$ \\
AP test            & $-0.972$ & $-0.952$ & $-0.845$ & $-0.152$ \\
\bottomrule
\end{tabular}
\caption{Spearman rank correlation between $p^*$ and power for each $\mathrm{ESS}_0$, combining both simulation studies.}
\label{tab:spearman_rho_combined}
\end{table}

\subsection{Non-Monotonic Type~I Error Under a Misspecified Common Null}
\label{sec:type1_nonmonotone}

\simhead{Simulation Study Design}

The type~I error of the AP test need not decrease monotonically in $u$, as it does in Table~\ref{tab:type1_misspec}. The counterexample is a BRAR design with unknown variance, common prior location $m_{0,0}=m_{0,1}=0$, $\mathrm{ESS}_0=3$, $\mathrm{ESS}_1=2$, $c=1$, $N_{\mathrm{init}}=4$, $T=140$, and common standard deviation $\sigma=0.9$. The critical value is calibrated once from $20{,}000$ null trials at $u=0$ (nominal $\alpha=0.025$), and $\alpha(u)=P_u(\text{reject }H_0)$ was estimated from $20{,}000$ Monte Carlo trials per grid point.

\simhead{Simulation Study Results}

\begin{figure}[H]
    \centering
    \includegraphics[width=\textwidth]{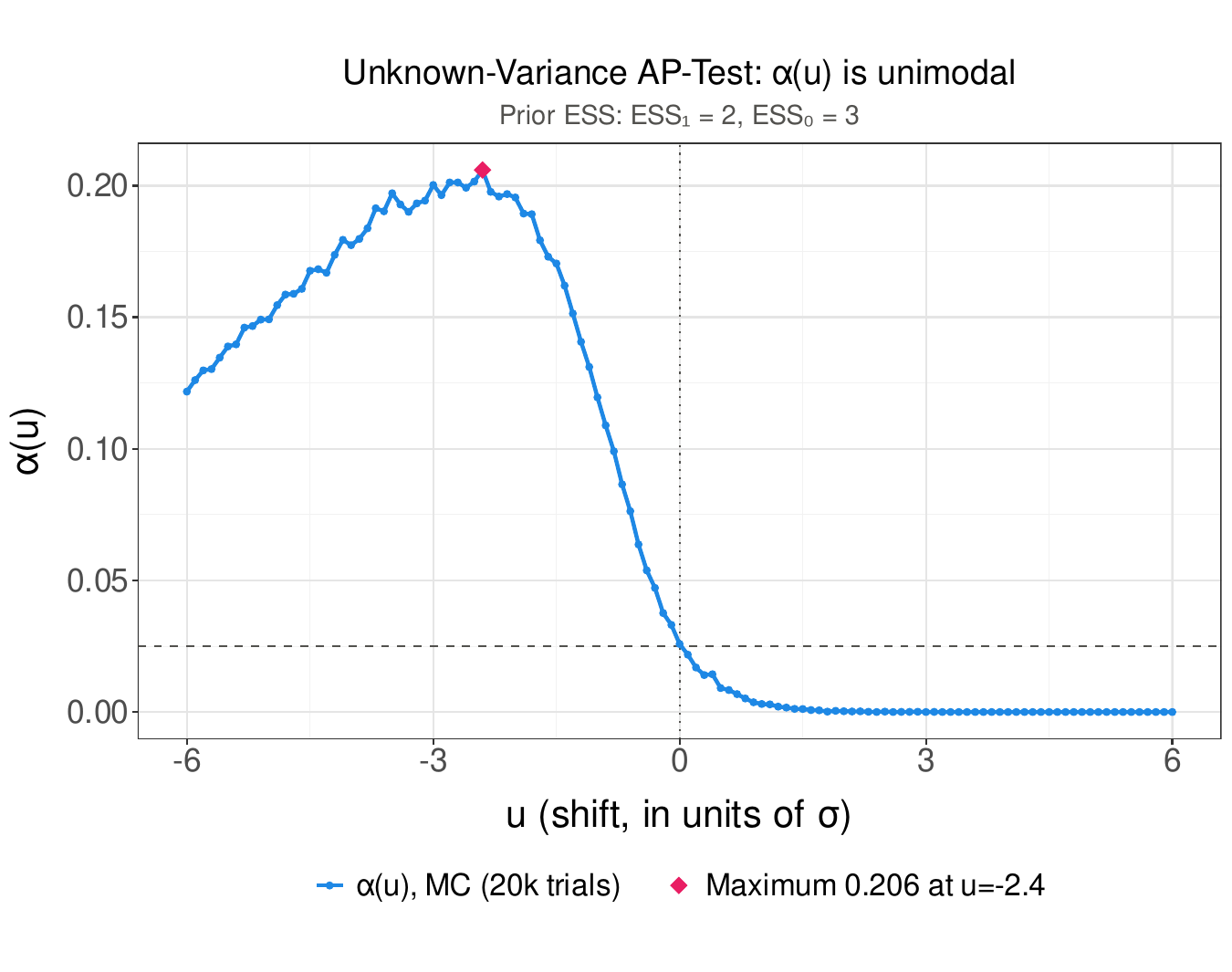}
    \caption{Type~I error $\alpha(u)$ under a misspecified common null (dashed line: nominal $\alpha=0.025$).}
    \label{fig:type1_nonmonotone}
\end{figure}

Web Figure~\ref{fig:type1_nonmonotone} shows that $\alpha(u)$ is unimodal rather than monotonic, peaking at $0.206$ for $u=-2.4$, well above the values at both displayed boundaries. For intervals with $k>2.4$ that contain this peak, an endpoint check at $u=\pm k$ therefore understates the true worst-case type~I error, which is why the screening threshold in equation~\eqref{eq:endpoint_critical} is treated only as a candidate-selection heuristic, not a certified bound (Section~\ref{sec:optimization}).

\section{Interval Certificate for a Fixed AP Test}
\label{sec:lipschitz_certificate}

\subsection{Assumptions and Fixed Test}
\label{sec:cert_assumptions}

Let $M=T=140$ denote the number of outcomes on which $\mathrm{AP}_T^{\mathrm{next}}$ depends. Since the certificate constant $\sqrt M$ below increases in $M$, any upper bound on $M$ remains valid and conservative. Let $u\in[-k,k]$ denote a standardized common-null shift. The following conditions are used:
\begin{enumerate}
  \item The BRAR rule and its internal randomization are fixed before validation. Its allocation kernel may depend on the observed history, but its functional form does not depend on the unknown true shift $u$.
  \item Under the null, conditional on the past and the allocation, each outcome has distribution
  \[
    Y_t\sim N(\mu_{\mathrm{ref}}+u\sigma,\sigma^2),
  \]
  with a common fixed $\sigma>0$ in both arms. The variance may be unknown to the analysis, but the certificate is for this common-variance data-generating model.
  \item The design parameters $\theta$, the candidate rejection thresholds, interval $[-k,k]$, validation locations, simulation budgets, and error-budget allocation are fixed before their corresponding fresh validation samples are generated.
  \item Validation simulations use random-number streams independent of candidate search, screening calibration, and pilot calculations.
  \item The fixed test is non-degenerate, so that $0<\alpha_{\theta,q}(u)<1$ throughout the interval.
\end{enumerate}
These conditions allow candidate search and pilot calculations to be arbitrary heuristics. The guarantee begins only after the selected design has been fixed and independent validation starts.

\subsection{Probit-Lipschitz Bound}
\label{sec:probit_lipschitz_bound}

Write $W=\mathbbm{1}\{\mathcal T_\theta>q\}$ for the rejection indicator and
\[
  \alpha(u)=E_u(W),
  \qquad
  g(u)=\Phi^{-1}\{\alpha(u)\},
\]
so that $g$ is the type~I error curve on the probit scale.

\begin{proposition}
\label{thm:probit_lipschitz}
Under conditions~1-5 of Web Appendix~\ref{sec:cert_assumptions}, for all $u_1,u_2\in[-k,k]$,
\begin{equation}
  |g(u_1)-g(u_2)|
  \le \sqrt M\,|u_1-u_2|.
  \label{eq:probit_lipschitz}
\end{equation}
The constant $\sqrt M$ is universal over designs and thresholds and is sharp: equality is attained by a fixed one-sided threshold test based on the sum of all $M$ outcomes.
\end{proposition}

Proposition~\ref{thm:probit_lipschitz} is a special case of a known result on Gaussian smoothing. For any measurable $f:\mathbbm{R}^n\to[0,1]$, the map $x\mapsto\Phi^{-1}\{(f*\varphi_n)(x)\}$ is 1-Lipschitz, where $\varphi_n$ is the standard Gaussian density on $\mathbbm{R}^n$ \citep[Appendix~A, Lemma~2]{Salman2019}. By Lemma~\ref{lem:esscher}, the sum $S$ of the outcomes centered at $\mu_{\mathrm{ref}}$ is sufficient for $u$, so $h(s)=E_u(W\mid S=s)$ does not depend on $u$, and under $P_u$ the standardized sum $S/(\sqrt M\sigma)$ is $N(\sqrt M u,1)$. Hence
\[
  \alpha(u)=E\bigl[\tilde h(\sqrt M\,u+Z)\bigr],\qquad Z\sim N(0,1),\quad \tilde h(x)=h(\sqrt M\sigma x),
\]
is the one-dimensional Gaussian smoothing of $\tilde h$ evaluated at $\sqrt M u$, and the cited lemma gives equation~\eqref{eq:probit_lipschitz}. Under the common-mean null this representation holds for every BRAR design, because the adaptive assignment mechanism cancels from the likelihood ratio. The same device, embedding an adaptive design in an iid outcome model, is used by \citet[Section~9]{Yang2022}.

Equation~\eqref{eq:probit_lipschitz} bounds the absolute slope of the error curve but says nothing about its sign. It therefore proves neither monotonicity, nor boundary optimality, nor the location of a maximizer. In the certificate, it replaces these unavailable structural assumptions.

The resulting profile $\varphi\{\Phi^{-1}(a)\}$ and the extremality of threshold events are the one-dimensional Gaussian half-space structure associated with Gaussian isoperimetry \citep{Borell1975}.

\subsection{Certificate for a Fixed Critical Value}
\label{sec:cert_fixed_crit}

Fix a threshold $q$ and let $-k\le u_1<\cdots<u_m\le k$ be the prespecified validation locations. At $u_i$, simulate $n_i$ independent trials under the fixed design and threshold, recording $x_i$ rejections. Then
\[
  x_i\sim\operatorname{Bin}\{n_i,\alpha(u_i)\}.
\]
Let $\bar\alpha_i$ be an exact one-sided Clopper-Pearson upper bound with miss probability at most a prespecified pointwise budget $\delta_i$. In the degenerate case $x_i=n_i$ the bound is set to $\bar\alpha_i=1$, so the certificate fails rather than extrapolate. Define
\[
  \bar g_i=\Phi^{-1}(\bar\alpha_i),
  \qquad
  \overline H(u)=
  \min_{1\le i\le m}
  \{\bar g_i+\sqrt M\,|u-u_i|\}.
\]
Because $\overline H$ is piecewise linear with slopes $\pm\sqrt M$, its maximum over $[-k,k]$ is bounded by the closed-form Piyavskii-Shubert sawtooth expression \citep{Piyavskii1972,Shubert1972}
\begin{equation}
  \begin{split}
  \max_{u\in[-k,k]}\overline H(u)
  \le\bar g_{\mathrm{saw}}(\theta,q,k)
  =\max\Bigl\{&
    \bar g_1+\sqrt M\,(u_1+k),\;
    \bar g_m+\sqrt M\,(k-u_m),\\
  &\max_{1\le i<m}\tfrac12(\bar g_i+\bar g_{i+1})+\tfrac{\sqrt M}{2}(u_{i+1}-u_i)
  \Bigr\}.
  \end{split}
  \label{eq:sawtooth}
\end{equation}
The reported upper certificate is
\begin{equation}
  \mathrm{CERT}(\theta,q,k)
  =\Phi\{\bar g_{\mathrm{saw}}(\theta,q,k)\}.
  \label{eq:certificate}
\end{equation}
Coverage of the pointwise bounds at the grid points adjacent to a maximizer of the true error curve and equation~\eqref{eq:probit_lipschitz} imply
\begin{equation}
  P\!\left[
    \sup_{u\in[-k,k]}\alpha_{\theta,q}(u)
    \le \mathrm{CERT}(\theta,q,k)
  \right]
  \ge1-\bar\delta,
  \qquad
  \bar\delta=\max\Bigl\{\delta_1,\,\delta_m,\,\max_{1\le i<m}(\delta_i+\delta_{i+1})\Bigr\},
  \label{eq:certificate_coverage}
\end{equation}
so that $\bar\delta=2\rho$ for a common pointwise budget $\rho$ (Corollary~\ref{cor:certificate}). Hence the probability of reporting $\mathrm{CERT}\le\alpha$ while the true interval supremum exceeds $\alpha$ is at most $\bar\delta$. This repeated-sampling false-certification bound is not a posterior probability that a passing design is valid.

\citet[Section~6]{Yang2022} use a tilt bound derived from H\"older's inequality, which covers exponential families and canonical generalized linear models but is not sharp in the Gaussian location model \citep[Section~4.3]{Yang2022}. Here the extension uses the sharp probit envelope of Proposition~\ref{thm:probit_lipschitz}, which makes the bound the closed-form sawtooth of equation~\eqref{eq:sawtooth}.

If an equally spaced grid contains both endpoints and has spacing $h$, the purely geometric allowance in equation~\eqref{eq:sawtooth} is at most
\[
  \frac{\sqrt M\,h}{2}
\]
on the probit scale. To make this component no larger than a prespecified $\varepsilon_{\mathrm{probit}}>0$, it is sufficient to use
\begin{equation}
  m\ge
  1+\frac{\sqrt M\,(2k)}{2\varepsilon_{\mathrm{probit}}}
  =1+\frac{\sqrt M\,k}{\varepsilon_{\mathrm{probit}}}.
  \label{eq:certificate_grid_size}
\end{equation}
Nonuniform grids chosen during the pilot stage may reduce the practical cost, provided they are fixed before the validation data used in equation~\eqref{eq:certificate} are generated.

\section{AP-Test Certification Algorithm and Production Protocol}
\label{sec:cert_impl}

\subsection{Staged Refinement of the Critical Value}
\label{sec:staged_bisection}

For fixed $\theta$ and $u$, the true rejection probability $\alpha_{\theta,q}(u)$ is nonincreasing in the threshold $q$, so an unnecessarily large threshold wastes power. The realized Monte Carlo certificate, however, need not be samplewise monotone because every stage uses fresh simulations. The implementation therefore performs a prespecified $K$-stage bracket refinement and reports the smallest threshold among the stage candidates actually evaluated and certified, not the globally smallest certifiable threshold. Writing $\delta_{\mathrm{cell}}$ for the error budget of the design under certification, the stages are:
\begin{enumerate}
  \item A pilot simulation at all $m$ locations, on random-number streams disjoint from every later computation, supplies the initial bracket
  \[
    q_{\mathrm{lo}}=\min\bigl(q^{\mathrm{disc}},q^{\mathrm{end}}\bigr),
    \qquad
    q_{\mathrm{hi}}=\max\bigl(q^{\mathrm{pilot}}_{\max},q^{\mathrm{end}}\bigr),
  \]
  where $q^{\mathrm{disc}}$ is the three-point threshold, the largest empirical $(1-\alpha)$ quantile of the test statistic at $u\in\{0,\pm k\}$, and $q^{\mathrm{pilot}}_{\max}$ is the largest statistic observed anywhere in the pilot. The three-point threshold provides a natural lower target empirically calibrated at three discrete points, while no pilot draw exceeds the upper end. The minimum and maximum bracket the screening threshold $q^{\mathrm{end}}$, which is fixed as the first stage candidate before any certificate data are generated. From stage~2 onwards it is itself a bracket endpoint.
  \item At stage $s=1,\dots,K$, the current candidate threshold is evaluated with the fixed-threshold certificate of Web Appendix~\ref{sec:cert_fixed_crit}, using fresh simulations at all $m$ locations from random-number streams disjoint across stages and from all earlier computations, with pointwise miss probability $\delta_{\mathrm{cell}}/(2K)$.
  \item If $\mathrm{CERT}\le\alpha$, the candidate is certified and the bracket moves down. Otherwise, it moves up. The next candidate is the bracket midpoint.
  \item After $K$ stages, the smallest certified candidate is reported as $q^{\mathrm{cert}}$ together with its $\mathrm{CERT}$ value. If no stage certifies, the design fails and $\mathrm{CERT}=1$ is reported.
\end{enumerate}
Because every stage uses fresh data and a budget of $\delta_{\mathrm{cell}}/K$, a union bound over the $K$ stages shows that the probability that any stage falsely certifies is at most $\delta_{\mathrm{cell}}$, even though later candidates depend on earlier stage outcomes (Proposition~\ref{prop:staged} in Web Appendix~\ref{sec:lipschitz_proof}). Pilot data influence only the bracket and never enter the certificate, so pilot quality affects the sharpness of $q^{\mathrm{cert}}$ but not the validity of the reported bound. The reported $q^{\mathrm{cert}}$ may fall below or above $q^{\mathrm{end}}$.

In the grid study $q^{\mathrm{end}}>q^{\mathrm{disc}}$ in all 90 cells, so the lower end was always the three-point threshold, and stage~1 certified in 89 of the 90 cells. All 90 cells used all $K=8$ stages, leaving final log-odds brackets of median width $0.00068$ and maximum $0.030$. This width bounds the additional threshold reduction obtainable by continuing the search within the final bracket.

\subsection{Error Budget for the Design Family}
\label{sec:family_budget}

The grid study reports $D=90$ selected designs. The global false-certification budget $\delta$ is divided as $\delta_{\mathrm{cell}}=\delta/D$ per design and further as $\delta/(2DK)$ per location and stage within each design. By a union bound over designs (Proposition~\ref{prop:family} in Web Appendix~\ref{sec:lipschitz_proof}), with probability at least $1-\delta$ no certified design in the entire reported grid has a true interval supremum exceeding its reported $\mathrm{CERT}$. All familywise certification claims in the main text refer to this simultaneous guarantee.

\subsection{Planning Level for Candidate Screening}
\label{sec:alpha_plan}

Before the search, Phase~A computes its screening level $\alpha_{\mathrm{plan}}<\alpha$ from the certificate's budget arithmetic in three steps. First, the geometric mesh allowance of Web Appendix~\ref{sec:cert_fixed_crit}, here $\varepsilon_{\mathrm{mesh}}=\sqrt M\,k/(m-1)$ on the probit scale, tightens the certification target from $\Phi^{-1}(\alpha)$ to $\Phi^{-1}(\alpha)-\varepsilon_{\mathrm{mesh}}$. Second, the per-location tail $\rho=\delta/(2DK)$ determines, by inverting the Clopper-Pearson bound, the largest rejection count $x^*$ at a validation location for which the certificate still meets the tightened target. Third, $\alpha_{\mathrm{plan}}$ is set to the largest level for which the binomial pass calculation meets a prespecified planning tolerance $\eta$ if the true rejection probability were no larger than $\alpha_{\mathrm{plan}}$ at every validation location and stage entering that calculation. This premise is not established by observing the three Phase-A screening points. The construction is therefore only a planning reserve against Clopper-Pearson and mesh conservatism: it may increase the chance that a selected candidate passes without a power-costly threshold adjustment, but it carries no part of the validity guarantee. Because the reserve is fixed before any candidate is evaluated, it is in general not exhausted by the selected design.

\subsection{Production Configuration and Prespecified Protocol}
\label{sec:cert_protocol}

For the AP-test candidates, the production configuration fixes $\alpha=0.025$, $\delta=0.025$, $\eta=0.05$, $D=90$, $K=8$, and $m=360$ equally spaced validation locations including both endpoints, with $100{,}000$ validation trials per location and stage, $20{,}000$ pilot trials per location, six additional batches of $20{,}000$ for the discrete three-point diagnostic, and $200{,}000$ independent trials for an alpha diagnostic at the pilot argmax, for $T=140$, $\sigma=0.9$, and $M=T=140$. The resulting per-location, per-stage miss probability $\delta/(2DK)=0.025/1{,}440\approx1.74\times10^{-5}$ equals the tail $\rho$ used to construct $\alpha_{\mathrm{plan}}$, so planning and certification share the same prespecified budget arithmetic. The planning calculation still uses $J=DKm=259{,}200$ location and stage pairs, because its sufficient pass condition requires every count to be at most $x^*$. With these inputs the planning level of Web Appendix~\ref{sec:alpha_plan} lies between $0.0190$ and $0.0205$ depending on $k$, so candidates are screened well below the nominal level.

The implementation follows these steps:
\begin{enumerate}
  \item Hyperopt uses $q^{\mathrm{end}}$ at level $\alpha_{\mathrm{plan}}$ and the finite alternative grid to identify one candidate for each of the 90 $(k,\mathrm{ESS}_0)$ cells with $k>0$.
  \item Independent pilot simulations determine the bisection bracket. Neither the pilot nor the diagnostic simulations contribute to the certificate.
  \item The design, interval, validation locations, budgets, and stage count are fixed. Fresh simulations drive the staged threshold search of Web Appendix~\ref{sec:staged_bisection} and, subsequently, an independent final power evaluation at $q^{\mathrm{cert}}$.
  \item Each design receives one certification pass and there is no resimulation-until-passing rule. If the staged search certifies no threshold, that result is final and no interval-specific validity claim is made for the cell.
  \item A cell is reported as certified if $\mathrm{CERT}\le0.025$. The independently evaluated power at $q^{\mathrm{cert}}$ is reported but does not enter this decision.
\end{enumerate}
Conditional on $q^{\mathrm{cert}}$, each final power estimate is a binomial proportion, with MCSE given by equation~\eqref{eq:mcse_binomial}. The familywise budget of Web Appendix~\ref{sec:family_budget} covers the type~I error certificates alone, not the reported power.

During candidate search, a lower confidence bound on minimum power is recorded, with the two-sample bootstrap of Web Appendix~\ref{sec:mcse_bootstrap} for the selected AP candidate and with the binomial Wald standard error for every randomization-test candidate, but it enters no decision.

\section{Proofs for the AP-Test Interval Certificate and Certification Protocol}
\label{sec:lipschitz_proof}

This section proves Proposition~\ref{thm:probit_lipschitz}, the coverage statement in equation~\eqref{eq:certificate_coverage}, and the two union-bound propositions invoked by the staged threshold search and the familywise budget, all under conditions~1-5 of Web Appendix~\ref{sec:cert_assumptions}, which are the standing hypotheses of every statement below. Throughout, the design and threshold are fixed, $M$ is the number of outcomes on which the AP statistic depends, and outcomes are centered at $\mu_{\mathrm{ref}}$, so that the common-null shift $u$ means $Y_t\sim N(u\sigma,\sigma^2)$ in both arms.

\subsection{Change of Measure Under Adaptive Allocation}
\label{sec:proof_change_measure}

A simulated trial is described by the trajectory
\[
  X=(\omega,A_1,Y_1,\dots,A_M,Y_M),
\]
where $\omega$ collects the design's internal randomization (with distribution $P_\omega$), $A_t$ is the assignment of patient $t$ drawn from the design kernel $\kappa_t(\cdot\mid\omega,\mathcal H_{t-1})$ with history $\mathcal H_{t-1}=(A_1,Y_1,\dots,A_{t-1},Y_{t-1})$, and $Y_t$ is the outcome. Conditions~1 and~2 of Web Appendix~\ref{sec:cert_assumptions} state that $P_\omega$ and the kernels $\kappa_t$ do not depend on $u$, and that under $P_u$ each outcome, given the past and the assignment, is $N(u\sigma,\sigma^2)$ in both arms. The joint law therefore factorizes by the Ionescu-Tulcea theorem \citep{IonescuTulcea1949} as
\begin{equation}
  P_u(\mathrm dX)
  =P_\omega(\mathrm d\omega)\prod_{t=1}^{M}
  \kappa_t(\mathrm dA_t\mid\omega,\mathcal H_{t-1})\,
  f_{u\sigma}(Y_t)\,\mathrm dY_t,
  \label{eq:factorization}
\end{equation}
where $f_{m}$ denotes the $N(m,\sigma^2)$ density. Write $S=\sum_{t=1}^M Y_t$.

\begin{lemma}
\label{lem:esscher}
Under conditions~1-2, $P_u\ll P_0$ with
\[
  \frac{\mathrm dP_u}{\mathrm dP_0}(X)
  =\exp\!\left(\frac{uS}{\sigma}-\frac{Mu^2}{2}\right),
\]
and under $P_u$ the outcomes $(Y_1,\dots,Y_M)$ are unconditionally iid $N(u\sigma,\sigma^2)$. In particular, $S\sim N(Mu\sigma,M\sigma^2)$.
\end{lemma}

\begin{proof}
The measures $P_u$ and $P_0$ share the factorization~\eqref{eq:factorization} and differ only in the outcome density, $f_{u\sigma}$ versus $f_0$. Both Gaussian densities are strictly positive on $\mathbbm{R}$, so integrating any $P_0$-null set layer by layer in equation~\eqref{eq:factorization} shows that it is also $P_u$-null. Hence $P_u\ll P_0$ and the density $\mathrm dP_u/\mathrm dP_0$ exists by the Radon-Nikodym theorem \citep{Rudin1987}. By condition~1, the $u$-free internal randomization $P_\omega$ and allocation kernels $\kappa_t$ cancel in the ratio of the two factorizations, leaving the product of single-outcome density ratios:
\[
  \frac{\mathrm dP_u}{\mathrm dP_0}(X)
  =\frac{P_\omega(\mathrm d\omega)\prod_{t}\kappa_t(\mathrm dA_t\mid\omega,\mathcal H_{t-1})\,f_{u\sigma}(Y_t)\,\mathrm dY_t}
        {P_\omega(\mathrm d\omega)\prod_{t}\kappa_t(\mathrm dA_t\mid\omega,\mathcal H_{t-1})\,f_{0}(Y_t)\,\mathrm dY_t}
  =\prod_{t=1}^{M}\frac{f_{u\sigma}(Y_t)}{f_{0}(Y_t)}.
\]
The single-outcome ratio is a special case of the general Gaussian density ratio. Writing $f_{m,s}$ for the $N(m,s^2)$ density, the ratio of $N(m_1,\sigma_1^2)$ over $N(m_0,\sigma_0^2)$ is
\[
  \frac{f_{m_1,\sigma_1}(y)}{f_{m_0,\sigma_0}(y)}
  =\frac{\sigma_0}{\sigma_1}\exp\!\left(-\frac{(y-m_1)^2}{2\sigma_1^2}+\frac{(y-m_0)^2}{2\sigma_0^2}\right),
\]
whose exponent, expanded and collected by powers of $y$, is
\[
  y^2\!\left(\frac{1}{2\sigma_0^2}-\frac{1}{2\sigma_1^2}\right)
  +y\!\left(\frac{m_1}{\sigma_1^2}-\frac{m_0}{\sigma_0^2}\right)
  +\left(\frac{m_0^2}{2\sigma_0^2}-\frac{m_1^2}{2\sigma_1^2}\right).
\]
Under the common-mean null both arms share a single variance, so specializing to $\sigma_0=\sigma_1=\sigma$, $m_0=0$, and $m_1=u\sigma$ makes the prefactor $\sigma_0/\sigma_1$ equal to one and annihilates the $y^2$ term. The coefficient of $y$ becomes $u/\sigma$ and the constant $-u^2/2$. The single-outcome ratio is therefore log-linear in $y$,
\[
  \frac{f_{u\sigma}(y)}{f_{0}(y)}
  =\exp\!\left(-\frac{(y-u\sigma)^2}{2\sigma^2}+\frac{y^2}{2\sigma^2}\right)
  =\exp\!\left(\frac{uy}{\sigma}-\frac{u^2}{2}\right).
\]
Because this exponent is linear in $y$, the product over the $M$ outcomes collapses to a function of the outcome sum $S=\sum_{t=1}^M Y_t$:
\[
  \frac{\mathrm dP_u}{\mathrm dP_0}(X)
  =\prod_{t=1}^{M}\exp\!\left(\frac{uY_t}{\sigma}-\frac{u^2}{2}\right)
  =\exp\!\left(\frac{u}{\sigma}\sum_{t=1}^{M}Y_t-\frac{Mu^2}{2}\right)
  =\exp\!\left(\frac{uS}{\sigma}-\frac{Mu^2}{2}\right).
\]
The linear term $uS/\sigma$ is the classical Esscher tilt \citep{Esscher1932} in the sufficient statistic $S$ with tilting parameter $u/\sigma$, and the cumulant term $-Mu^2/2$ renormalizes the tilt to a probability measure. Moving the shift $u$ from the measure into a fixed-measure weight lets every later step work under the single reference law $P_0$.

For the iid claim, integrate $\omega$ and the assignments out of equation~\eqref{eq:factorization} in reverse time order. Because under the common-mean null both arms have the same outcome law, the outcome factors $f_{u\sigma}(Y_t)$ do not involve the $A_t$, while each kernel is a probability measure and integrates to one. Integrating the last allocation first and proceeding backwards therefore telescopes,
\[
  \int\kappa_M(\mathrm dA_M\mid\cdots)=1,\quad
  \int\kappa_{M-1}(\mathrm dA_{M-1}\mid\cdots)=1,\quad\dots,\quad
  \int P_\omega(\mathrm d\omega)=1,
\]
and leaves the joint law $\prod_{t=1}^{M} f_{u\sigma}(Y_t)\,\mathrm dY_t$, so $(Y_1,\dots,Y_M)$ are unconditionally iid $N(u\sigma,\sigma^2)$ however strongly the assignments depend on past outcomes. The moments of $S$ then follow by adding the $M$ independent summands:
\begin{align*}
  E_u[S]
  &=E_u\Big[\sum_{t=1}^{M}Y_t\Big]
  =\sum_{t=1}^{M}E_u[Y_t]
  =\sum_{t=1}^{M}u\sigma
  =Mu\sigma,\\
  \operatorname{Var}_u(S)
  &=\operatorname{Var}_u\Big(\sum_{t=1}^{M}Y_t\Big)
  =\sum_{t=1}^{M}\operatorname{Var}_u(Y_t)
  =\sum_{t=1}^{M}\sigma^2
  =M\sigma^2,
\end{align*}
the first line by linearity of expectation and the second by independence of the $Y_t$. Since a sum of independent normals is normal, $S\sim N(Mu\sigma,M\sigma^2)$. In particular, $S\sim N(0,M\sigma^2)$ under $P_0$. This also confirms the normalization of the density: by the normal moment generating function, $E_0[\exp(uS/\sigma)]=\exp(Mu^2/2)$, so $E_0[\mathrm dP_u/\mathrm dP_0]=e^{-Mu^2/2}\exp(Mu^2/2)=1$.
\end{proof}

\subsection{Score Identity and Rearrangement Bound}
\label{sec:proof_score}

Recall $W=\mathbbm{1}\{\mathcal T_\theta>q\}$, $\alpha(u)=E_u(W)$, and $g=\Phi^{-1}\circ\alpha$.

\begin{lemma}
\label{lem:score}
The function $\alpha$ is the restriction to $\mathbbm{R}$ of an entire function, hence real analytic, and
\[
  \alpha'(u)
  =\frac1\sigma E_u[W(S-Mu\sigma)]
  =\frac1\sigma\operatorname{Cov}_u(W,S)
  =\sqrt M\,E_u(WZ_u),
  \qquad
  Z_u=\frac{S-Mu\sigma}{\sqrt M\,\sigma},
\]
with $Z_u\sim N(0,1)$ under $P_u$.
\end{lemma}

\begin{proof}
\emph{Reduction to a single measure.} By Lemma~\ref{lem:esscher} and the change of measure,
\[
  \alpha(u)=E_u[W]=E_0\!\left[W\tfrac{\mathrm dP_u}{\mathrm dP_0}\right]=e^{-Mu^2/2}F(u),
  \qquad
  F(u):=E_0\!\left[W\exp\!\left(\frac{uS}{\sigma}\right)\right],
\]
so it suffices to study $F$ under the single fixed law $P_0$.

\emph{Analyticity.} Extend $F$ to $z\in\mathbbm{C}$ by $F(z)=E_0[W\exp(zS/\sigma)]$. On any compact $K\subset\mathbbm{C}$ with $a:=\max_{z\in K}|\operatorname{Re}z|$,
\[
  \left|W\exp\!\left(\frac{zS}{\sigma}\right)\right|
  =|W|\exp\!\left(\frac{(\operatorname{Re}z)\,S}{\sigma}\right)
  \le\exp\!\left(\frac{a|S|}{\sigma}\right)
  \le\exp\!\left(\frac{aS}{\sigma}\right)+\exp\!\left(-\frac{aS}{\sigma}\right).
\]
Because $S\sim N(0,M\sigma^2)$ under $P_0$, the normal moment generating function gives $E_0[\exp(\pm aS/\sigma)]=\exp(Ma^2/2)$, so the dominating bound is $P_0$-integrable with $E_0[\exp(a|S|/\sigma)]\le2\exp(Ma^2/2)<\infty$. For each fixed trajectory the map $z\mapsto W\exp(zS/\sigma)$ is entire. The integrable bound makes $F$ continuous by dominated convergence, and for the boundary $\Gamma$ of any triangle, Fubini and Cauchy's theorem give
\[
  \oint_{\Gamma}F(z)\,\mathrm dz
  =E_0\!\left[W\oint_{\Gamma}e^{zS/\sigma}\,\mathrm dz\right]=0,
\]
so $F$ is entire by Morera's theorem. Hence $A(z)=e^{-Mz^2/2}F(z)$ is entire and equals $\alpha$ on $\mathbbm{R}$, which proves $\alpha$ real analytic. This is the standard analyticity argument for one-parameter exponential families \citep{Brown1986,LehmannRomano2005}.

\emph{Differentiation under the expectation.} For real $u$ and $|h|\le1$, writing the exponential difference quotient as $(e^{(u+h)S/\sigma}-e^{uS/\sigma})/h=(S/\sigma)\int_0^1 e^{(u+th)S/\sigma}\,\mathrm dt$ gives the dominating bound
\[
  \left|W\,\frac{e^{(u+h)S/\sigma}-e^{uS/\sigma}}{h}\right|
  \le\frac{|S|}{\sigma}\,e^{(|u|+1)|S|/\sigma}
  \le e^{(|u|+2)|S|/\sigma},
\]
integrable by the calculation above with $a=|u|+2$. Dominated convergence then yields $F'(u)=E_0[W(S/\sigma)e^{uS/\sigma}]$.

\emph{Score and covariance form.} The product rule applied to $\alpha(u)=e^{-Mu^2/2}F(u)$ gives
\[
  \alpha'(u)
  =e^{-Mu^2/2}\left[F'(u)-MuF(u)\right]
  =E_0\!\left[We^{uS/\sigma-Mu^2/2}\!\left(\frac{S}{\sigma}-Mu\right)\right]
  =\frac1\sigma E_u[W(S-Mu\sigma)],
\]
the last equality by the change of measure of Lemma~\ref{lem:esscher}. Since $E_u[S]=Mu\sigma$ and $E_u[W]=\alpha(u)$,
\[
  \operatorname{Cov}_u(W,S)=E_u[WS]-\alpha(u)\,Mu\sigma=E_u[W(S-Mu\sigma)],
\]
so $\alpha'(u)=\sigma^{-1}\operatorname{Cov}_u(W,S)$. Finally, with $Z_u=(S-Mu\sigma)/(\sqrt M\,\sigma)$, which is $N(0,1)$ under $P_u$ by Lemma~\ref{lem:esscher}, $\sigma^{-1}E_u[W(S-Mu\sigma)]=\sqrt M\,E_u(WZ_u)$.
\end{proof}

Applying $\Phi^{-1}$ to $\alpha$ requires $\alpha(u)\in(0,1)$ throughout the interval. The next lemma shows that this non-degeneracy is a single-point condition.

\begin{lemma}
\label{lem:dichotomy}
Exactly one of the following holds: $\alpha\equiv0$, $\alpha\equiv1$, or $0<\alpha(u)<1$ for every $u\in\mathbbm{R}$. In particular, condition~5 holds on $[-k,k]$ as soon as $\alpha(u_0)\in(0,1)$ at a single $u_0$.
\end{lemma}

\begin{proof}
Write $L_u=\mathrm dP_u/\mathrm dP_0=\exp(uS/\sigma-Mu^2/2)$, which is strictly positive $P_0$-almost surely. Suppose $\alpha(u_0)=0$ for some $u_0$. Then $0=E_{u_0}[W]=E_0[WL_{u_0}]$, and a nonnegative random variable with zero expectation vanishes almost surely. Since $L_{u_0}>0$ $P_0$-a.s., this forces $W=0$ $P_0$-a.s., whence $\alpha(u)=E_0[WL_u]=0$ for every $u$. Suppose instead $\alpha(u_0)=1$. Applying the same argument to $1-W\ge0$, $0=E_{u_0}[1-W]=E_0[(1-W)L_{u_0}]$ gives $W=1$ $P_0$-a.s., so $\alpha(u)=E_0[L_u]=1$ for every $u$, because $L_u$ is a probability density. If neither degenerate case occurs, then $0<\alpha(u)<1$ everywhere, since $0\le\alpha\le1$ always. A nominal calibration target in $(0,1)$ does not by itself establish non-degeneracy.
\end{proof}

The probit transform gives the form the certificate uses. The next lemma applies a Neyman-Pearson rearrangement to obtain the universal Lipschitz constant on that scale.

\begin{lemma}
\label{lem:rearrangement}
Let $Z\sim N(0,1)$ and let $V$ be any random variable on the same probability space with $0\le V\le1$ and $E(V)=a\in(0,1)$. Then
\[
  |E(VZ)|\le\varphi\{\Phi^{-1}(a)\},
\]
with equality if and only if $V$ is almost surely the indicator of an upper or lower tail of $Z$ with probability $a$.
\end{lemma}

\begin{proof}
We compare with a threshold test of equal expectation, as in the Neyman-Pearson lemma~\citep{NeymanPearson1933}. Let $z=\Phi^{-1}(1-a)$, which is finite because $a\in(0,1)$, and set $V^\ast=\mathbbm{1}\{Z>z\}$. Then $E(V^\ast)=P(Z>z)=1-\Phi(z)=a=E(V)$. The pointwise inequality
\[
  (V^\ast-V)(Z-z)\ge0
\]
holds in each sign case. If $Z>z$, then $V^\ast-V=1-V\ge0$ and $Z-z>0$. If $Z<z$, then $V^\ast-V=-V\le0$ and $Z-z<0$. If $Z=z$, the product is zero. Taking expectations and using $E(V^\ast)=E(V)$ to cancel the threshold term,
\[
  0\le E[(V^\ast-V)(Z-z)]=E(V^\ast Z)-E(VZ),
\]
so $E(VZ)\le E(V^\ast Z)$. The truncated-normal expectation is evaluated with $\varphi'(u)=-u\varphi(u)$:
\[
  E(V^\ast Z)=\int_z^\infty u\varphi(u)\,\mathrm du=\big[-\varphi(u)\big]_z^\infty=\varphi(z).
\]
The same argument applied to $V_\ast=\mathbbm{1}\{Z<-z\}$, for which $E(V_\ast)=\Phi(-z)=1-\Phi(z)=a$ and $(V-V_\ast)(Z+z)\ge0$, gives $E(VZ)\ge E(V_\ast Z)=-\varphi(z)$. Combining the two tails, $|E(VZ)|\le\varphi(z)$, and since $z=\Phi^{-1}(1-a)=-\Phi^{-1}(a)$ with $\varphi$ even, $\varphi(z)=\varphi\{\Phi^{-1}(a)\}$. Equality forces the pointwise product to vanish almost surely, so $V$ coincides almost surely with the corresponding upper- or lower-tail indicator.
\end{proof}

\subsection{Proof of the Proposition and the Coverage Statement}
\label{sec:proof_fixed_certificate}

\begin{proof}[Proof of Proposition~\ref{thm:probit_lipschitz} (included for completeness)]
By condition~5, $\alpha(u)\in(0,1)$ on $[-k,k]$, so $g=\Phi^{-1}\circ\alpha$ is well defined and differentiable with
\[
  g'(u)=\frac{\alpha'(u)}{\varphi\{g(u)\}}.
\]
Applying Lemma~\ref{lem:rearrangement} with $V=W$ and $Z=Z_u$ under $P_u$, Lemma~\ref{lem:score} gives
\[
  |\alpha'(u)|\le\sqrt M\,\varphi[\Phi^{-1}\{\alpha(u)\}]=\sqrt M\,\varphi\{g(u)\},
\]
hence $|g'(u)|\le\sqrt M$ throughout the interval, and equation~\eqref{eq:probit_lipschitz} follows from the mean value theorem. For sharpness, consider the fixed one-sided test $W=\mathbbm{1}(S>s)$. By Lemma~\ref{lem:esscher}, $\alpha(u)=\Phi\{\sqrt M\,u-s/(\sqrt M\sigma)\}$, so $g(u)=\sqrt M\,u-s/(\sqrt M\sigma)$ has slope exactly $\sqrt M$.
\end{proof}

\begin{corollary}
\label{cor:certificate}
Fix a threshold $q$, locations $u_1<\cdots<u_m$ in $[-k,k]$, and pointwise Clopper-Pearson budgets $\delta_1,\dots,\delta_m$. Then, with probability at least $1-\bar\delta$ over the validation simulations, with $\bar\delta$ as in equation~\eqref{eq:certificate_coverage},
\[
  \sup_{u\in[-k,k]}\alpha(u)\;\le\;\mathrm{CERT}(\theta,q,k),
\]
with $\mathrm{CERT}$ as in equation~\eqref{eq:certificate}.
\end{corollary}

\begin{proof}[Proof of Corollary~\ref{cor:certificate}]
Exact binomial (Clopper-Pearson) coverage \citep{ClopperPearson1934} gives $P\{\alpha(u_i)>\bar\alpha_i\}\le\delta_i$ for each $i$. In the degenerate case $x_i=n_i$ the bound $\bar\alpha_i=1$ cannot fail. By Proposition~\ref{thm:probit_lipschitz}, $g$ is continuous on $[-k,k]$ and attains its maximum at some $u^*$, which depends only on the fixed design and threshold, not on the validation simulations. Let $I^*$ consist of the grid points adjacent to $u^*$: $u_i$ and $u_{i+1}$ for a segment $[u_i,u_{i+1}]$ containing $u^*$, or $u_1$ alone if $u^*\in[-k,u_1]$, or $u_m$ alone if $u^*\in[u_m,k]$. By a union bound, the pointwise bounds at the points of $I^*$ hold with probability at least $1-\bar\delta$. On this event, Proposition~\ref{thm:probit_lipschitz} gives
\[
  g(u^*)\le g(u_j)+\sqrt M\,|u^*-u_j|\le\bar g_j+\sqrt M\,|u^*-u_j|,\qquad u_j\in I^*.
\]
If $u^*\in[u_i,u_{i+1}]$, write $d=u_{i+1}-u_i$ and $t=u^*-u_i$. Then
\[
  g(u^*)\le\min\{\bar g_i+\sqrt M\,t,\;\bar g_{i+1}+\sqrt M\,(d-t)\}\le\tfrac12(\bar g_i+\bar g_{i+1})+\tfrac{\sqrt M}{2}\,d,
\]
because the minimum of two numbers is at most their mean. On the edge segments the single anchoring cone gives $g(u^*)\le\bar g_1+\sqrt M\,(u_1+k)$ or $g(u^*)\le\bar g_m+\sqrt M\,(k-u_m)$. In every case $\sup_{u\in[-k,k]}g(u)=g(u^*)\le\bar g_{\mathrm{saw}}(\theta,q,k)$, and applying the increasing map $\Phi$ proves the coverage claim.
\end{proof}

\subsection{Validity of the Staged Search and the Familywise Budget}
\label{sec:proof_staged_family}

\begin{proposition}
\label{prop:staged}
Let the design under certification carry the budget $\delta_{\mathrm{cell}}$, divided as in Web Appendix~\ref{sec:staged_bisection} into $K$ stage budgets of $\delta_{\mathrm{cell}}/K$. Allow the stage-$s$ candidate threshold $q_s$ to depend arbitrarily on the results of earlier stages, but let the stage-$s$ validation simulations be independent of everything used to choose $q_s$. Let $B_s$ denote the event that the stage-$s$ certificate miscovers, that is, $\sup_{u}\alpha_{\theta,q_s}(u)>\mathrm{CERT}_s$. Then
\[
  P(B_1\cup\cdots\cup B_K)\le\delta_{\mathrm{cell}},
\]
and on the complement of this event every reported certificate, in particular that of the returned threshold $q^{\mathrm{cert}}$, is a valid upper bound.
\end{proposition}

\begin{proof}
Condition on the information available before stage $s$. The candidate $q_s$ is then a fixed threshold, and the stage-$s$ simulations are fresh, so Corollary~\ref{cor:certificate} applies conditionally with $\bar\delta=\delta_{\mathrm{cell}}/K$ and yields $P(B_s\mid\text{past})\le\delta_{\mathrm{cell}}/K$. Taking expectations gives $P(B_s)\le\delta_{\mathrm{cell}}/K$, and the union bound over the $K$ prespecified stages gives the claim. No independence between stages is needed beyond fresh validation data at each stage, and the data-dependent selection of the reported threshold among the certified stages is harmless because every stage's bound holds simultaneously outside $B_1\cup\cdots\cup B_K$.
\end{proof}

\begin{proposition}
\label{prop:family}
Let designs $d=1,\dots,D$ receive certification budgets $\delta_{(d)}$ with $\sum_d\delta_{(d)}\le\delta$. Then the probability that at least one design in the family miscovers, that is, reports a $\mathrm{CERT}$ value below its true interval supremum, is at most $\delta$.
\end{proposition}

\begin{proof}
This follows immediately from the union bound applied to the per-design miscoverage events of Proposition~\ref{prop:staged}. No independence across designs is needed.
\end{proof}

In the production configuration of Web Appendix~\ref{sec:cert_protocol}, the price of the simultaneous familywise guarantee is paid in the width of the individual Clopper-Pearson bounds at the very small per-location, per-stage budget $\delta/(2DK)$, which the large per-location simulation budget compensates.

\subsection{Planning Guarantee for the Screening Level}
\label{sec:planning_proof}

The screening level $\alpha_{\mathrm{plan}}$ of Web Appendix~\ref{sec:alpha_plan} targets the following deterministic pass condition and controls the accompanying planning probability.

Fix the selected design and one threshold candidate, with $m$ equally spaced validation locations $-k=u_1<\cdots<u_m=k$ of spacing $h=2k/(m-1)$, $N$ fresh null trials per location, and pointwise Clopper-Pearson budget $\rho$. Write $\varepsilon_{\mathrm{mesh}}=\sqrt M\,h/2=\sqrt M\,k/(m-1)$ for the probit-scale mesh allowance, $\bar\alpha_i=\mathrm{CP}(x_i;N,\rho)$ for the one-sided upper bound at $x_i$ rejections, and
\[
  x^\ast=\max\bigl\{x\in\{0,\dots,N\}:\Phi^{-1}(\mathrm{CP}(x;N,\rho))+\varepsilon_{\mathrm{mesh}}\le\Phi^{-1}(\alpha)\bigr\},
\]
assumed nonempty. Let $J$ be the number of location and stage pairs entering the planning bound and, with a planning tolerance $\eta\in(0,1)$,
\[
  \alpha_{\mathrm{plan}}=\sup\bigl\{p\in[0,\alpha]:P(\mathrm{Bin}(N,p)\le x^\ast)\ge1-\eta/J\bigr\}.
\]

\begin{proposition}
\label{prop:planning}
(i) If $x_i\le x^\ast$ at every location $i$, then $\mathrm{CERT}\le\alpha$. (ii) If the true rejection probability is at most $\alpha_{\mathrm{plan}}$ at each of the $J$ location and stage pairs, then $P(\mathrm{CERT}\le\alpha)\ge1-\eta$.
\end{proposition}

\begin{proof}
\emph{(i) Deterministic pass condition.} Because the grid contains both endpoints, the edge terms in equation~\eqref{eq:sawtooth} are $\bar g_1$ and $\bar g_m$, and every interior term satisfies $\tfrac12(\bar g_i+\bar g_{i+1})+\tfrac{\sqrt M}{2}(u_{i+1}-u_i)\le\max_j\bar g_j+\varepsilon_{\mathrm{mesh}}$, whence $\bar g_{\mathrm{saw}}(\theta,q,k)\le\max_i\bar g_i+\varepsilon_{\mathrm{mesh}}$. The Clopper-Pearson upper limit $\mathrm{CP}(x;N,\rho)$ is nondecreasing in $x$ and $\Phi^{-1}$ is increasing, so $x_i\le x^\ast$ gives $\bar g_i=\Phi^{-1}(\mathrm{CP}(x_i;N,\rho))\le\Phi^{-1}(\mathrm{CP}(x^\ast;N,\rho))\le\Phi^{-1}(\alpha)-\varepsilon_{\mathrm{mesh}}$ for every $i$. Combining the two bounds gives $\bar g_{\mathrm{saw}}(\theta,q,k)\le\Phi^{-1}(\alpha)$, and applying the increasing map $\Phi$ gives $\mathrm{CERT}\le\alpha$. No probability has entered.

\emph{(ii) Planning probability.} The map $f(p):=P(\mathrm{Bin}(N,p)\le x^\ast)$ is a polynomial in $p$, hence continuous, and is nonincreasing by the coupling $\mathbbm{1}\{U_r\le p\}\le\mathbbm{1}\{U_r\le p'\}$ for $p\le p'$ with $U_r$ iid uniform \citep{Strassen1965}. Since $f(0)=1$, the upper level set $\{p:f(p)\ge1-\eta/J\}$ is a nonempty interval, and continuity forces $f(\alpha_{\mathrm{plan}})\ge1-\eta/J$. If the true rejection probability at a location and stage pair is at most $\alpha_{\mathrm{plan}}$, then by monotonicity of $f$ the conditional binomial count obeys $P(x_i>x^\ast)=1-f(\text{true prob})\le\eta/J$. A union bound over the $J$ pairs gives $P(\exists\text{ pair}:x_i>x^\ast)\le\eta$, so with probability at least $1-\eta$ every $x_i\le x^\ast$, and part~(i) yields $\mathrm{CERT}\le\alpha$.
\end{proof}

The planning level affects certification efficiency and power, but not the validity of a passing certificate.

\section{Empirical Validation of the Certification Procedure}
\label{sec:cert_outcomes}
\label{sec:cert_empirical_validation}

To check the implementation of the fixed-threshold certificate of Corollary~\ref{cor:certificate}, we applied it to a fixed BRAR design under the null. This experiment has its own simulation budget, distinct from the production configuration of Web Appendix~\ref{sec:cert_protocol}. The design used $T=140$, $N_{\mathrm{init}}=60$ (30 per arm, randomly ordered), $c=0.3$, no clipping, common priors centered at $m_{0,0}=m_{0,1}=1.5$ with $\mathrm{ESS}_0=3$, $\mathrm{ESS}_1=2$, and $\sigma=0.9$. Relative to $\mu_{\mathrm{ref}}=0$, the certification interval was $u\in[-1,1]$ ($\mu\in[-0.9,0.9]$, $k=1$). All trials were simulated under the null, so the alternative was not used. The test statistic was $\mathrm{AP}^{\mathrm{next}}_T$, with rejection defined as $c\,\mathrm{logit}(\pi_{T+1,1})>q$.

To test the guarantee against a genuinely unsafe design, we then constructed a deliberately lowered critical value. At a fixed location $u^{*}=-0.7722$ ($\mu^{*}=-0.695$), $200{,}000$ pilot trials were used to set a critical value targeting a rejection probability of $0.027$. An independent confirmation sample of $500{,}000$ trials confirmed the value as unsafe, with one-sided $99\%$ Clopper-Pearson bounds above $\alpha=0.025$ and below the prespecified $0.030$ guardrail. Repeating the fixed-threshold validation procedure independently $1{,}000$ times at this deliberately unsafe $q$ produced no false certification, consistent with the theoretical false-certification bound $\delta=0.025$ of Corollary~\ref{cor:certificate}. Web Table~\ref{tab:lipschitz-delta-calibration} reports the results.

\begin{table}[H]
\centering
\caption{Implementation check of the Lipschitz certificate for a deliberately
lowered, unsafe critical value ($\alpha=0.025$, $\delta=0.025$).}
\label{tab:lipschitz-delta-calibration}
\begin{tabular}{@{}p{0.38\linewidth}p{0.52\linewidth}@{}}
\toprule
Quantity & Lowered stress-test value \\
\midrule
Critical value $q$ (log-odds scale) & 1.250246 \\
Common-null mean $\mu^*$ & $-0.6950$ \\
Estimated rejection probability & 0.027132 \\
Validation uncertainty & one-sided 99\% CP bounds 0.026600 and 0.027671 \\
CERT & 0.031555 (SD 0.000179) \\
Certificate computation & $360\times100{,}000$ per repetition, tail $\delta/2$ per location \\
Independent fixed-$q$ repetitions & 1,000 \\
False certifications & 0 of 1,000 \\
One-sided 95\% upper bound & 0.002991 \\
\bottomrule
\end{tabular}

\vspace{0.4em}
\begin{minipage}{0.96\linewidth}
\footnotesize
Clopper-Pearson limits are separate one-sided $99\%$ bounds. The experiment is pointwise and conditional on the fixed critical value.
\end{minipage}
\end{table}

\section{Optimization Details and Results}
\label{sec:candidate_search}
\label{sec:appendixD}

Phase~A seeks design candidates for both testing procedures at the standardized common-null shifts $u\in\{-k,0,k\}$, with robustness radius $k$, using the three-point screening rule of equation~\eqref{eq:endpoint_critical} only for the AP test with $k>0$.

\subsection{Three-Point Screening for the AP Test: Motivation and Limitations}
\label{sec:endpoint_limitations}

The counterexample of Web Appendix~\ref{sec:type1_nonmonotone} bears directly on the screening rule in equation~\eqref{eq:endpoint_critical}, a computational device rather than a structural property of the AP test. Because the rejection probability
\[
  u\longmapsto\alpha_{\theta,q}(u)
  =P_u\{\mathcal T_\theta>q\}
\]
need not be monotone in the standardized common-null shift $u$, even when all other design parameters and the rejection threshold are held fixed, neither the larger of two endpoint estimates nor the larger of two endpoint-specific critical values alone establishes control at unsampled interior points.

\subsection{Optimizer Selection and Candidate-Search Implementation}
\label{sec:appendixOptImpl}

\begin{figure}[H]
  \centering
  \includegraphics[width=0.7\textwidth]{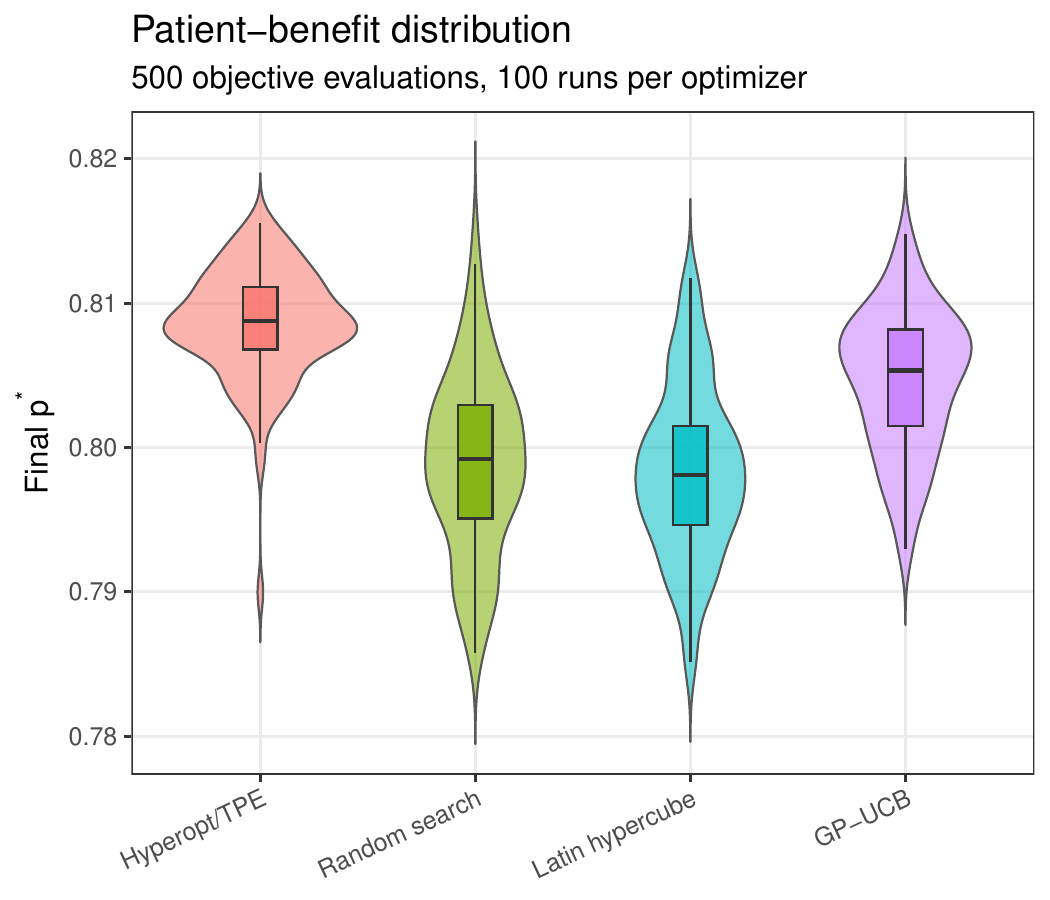}
  \caption{Final patient benefit $p^{*}$ over $100$ repetitions per optimizer.}
  \label{fig:optimizer-comparison}
\end{figure}

Hyperopt was chosen in a small separate pre-study that, unlike the main optimization, evaluates the objective only at the single assumed null center $u=0$, without the robustness interval or post-selection certificate. It searched $m_{0,0}=m_{0,1}\in[-4,4]$, $N_{\mathrm{init}}\in[4,100]$, and $c\in[0.01,4]$ with $500$ function evaluations per run, the first $50$ of them random or space-filling. Four optimizers, Hyperopt/TPE, random search, Latin hypercube sampling, and GP-UCB, were each repeated $100$ times under common random numbers. The pre-study used the planning design of the main text with $\mathrm{ESS}_0=\mathrm{ESS}_1=2$, even values of $N_{\mathrm{init}}$, and $50{,}000$ simulated trials under the null and under the alternative per evaluation. The candidate selected in each run was re-evaluated once on fresh simulations, and Web Figure~\ref{fig:optimizer-comparison} shows these re-evaluated values.
The Latin hypercube and GP-UCB comparators follow \citet{McKay1979} and \citet{Srinivas2010}, respectively.

Hyperopt/TPE attained the largest mean and the smallest between-run spread of the patient benefit $p^*$ (Web Figure~\ref{fig:optimizer-comparison}), ahead of GP-UCB, random search, and Latin hypercube sampling. We therefore use it throughout.

All candidate searches use a Julia objective function accessed from Python~3.12.3~\citep{vanRossum2009} through \texttt{PythonCall.jl} and its \texttt{juliacall} interface~\citep{PythonCall}, with the search driven by the \texttt{hyperopt} package~\citep{bergstra2013hyperopt}. Hyperopt minimizes the simulated loss $-T\bar{p}^*(\theta)+1000\max\{0,\,0.80-\min_j P_j\}$, and the evaluated candidate with the largest $\bar{p}^*(\theta)$ among those with $\min_j P_j\ge0.80$ is selected.

The grid and reliability studies use $m_{0,0}=m_{0,1}\in[-4,4]$, $N_{\mathrm{init}}\in\{4,6,\ldots,100\}$, and $c\in[0.01,2.0]$. Each grid-cell search and each AP reliability run uses 500 Hyperopt evaluations at $u\in\{-k,0,k\}$, with a single point at $k=0$. Per scenario and evaluation, the AP test uses 50{,}000 MC replications and is screened at $q^{\mathrm{end}}$. The randomization test uses 10{,}000 replications with $B=1{,}000$ rerandomizations per trial. The larger AP budget accounts for the additional critical-value estimation component of its MCSE (Web Appendix~\ref{sec:mcse}).

Final power is estimated on 100{,}000 fresh replications per alternative for both tests. For certified AP designs, the threshold is fixed at $q^{\mathrm{cert}}$. At $k=0$, the AP threshold is recalibrated on 100{,}000 fresh null replications at $u=0$. The randomization test again uses $B=1{,}000$ rerandomizations per trial.

\subsection{Post-Selection Certification Results for AP-Test Candidates}
\label{sec:cert_results}

The prespecified protocol of Web Appendix~\ref{sec:cert_protocol} certified all 90 selected AP-test candidates with $k>0$: each returned $\mathrm{CERT}\le0.025$ at $q^{\mathrm{cert}}$, with bounds ranging from $0.0236$ to $0.0250$. By Proposition~\ref{prop:family} and the budget arithmetic of Web Appendix~\ref{sec:cert_protocol}, the displayed AP design surface is therefore simultaneously certified with familywise confidence at least $97.5\%$. Web Table~\ref{tab:ap-cert-by-k} summarizes the outcome by robustness radius and Web Table~\ref{tab:ap-cert-full} reports every cell. Certified thresholds above $5$ occur in ten designs with $c$ between $0.87$ and $1.94$ (median $1.59$, against $0.36$ in the other designs), $m_{0,i}$ between $2.53$ and $3.47$ and $N_{\mathrm{init}}$ between $76$ and $82$. On the posterior-probability scale, $\mathrm{logistic}(q^{\mathrm{cert}}/c)$, their cutoffs lie between $0.997$ and $0.9997$, within the range of the other designs. Across the three evaluated alternatives, these ten designs allocate on average at least $99.4\%$ of post-burn-in patients, $(T\bar p^*-N_{\mathrm{init}}/2)/(T-N_{\mathrm{init}})$, to the superior arm, and nine have lower $\bar p^*$ than their randomization-test counterparts.

The loss columns of both tables quantify the price of the guarantee. The comparator is the three-point rule at the nominal level $\alpha$, whose critical value is calibrated at $u\in\{0,\pm k\}$ only. It differs from the certified test only in the extent of the guarantee, making it the relevant reference. Against it, $q^{\mathrm{cert}}$ is the higher threshold in 90 of 90 cells, by a median of $0.062$ on the log-odds scale, and costs a median of $2.0$ percentage points of power, at most $3.6$. The cost tends to grow with the interval width, from a mean of $1.5$ percentage points at $k=0.1$ to $2.5$ at $k=1.0$. This threshold ordering is imposed by the bracket. The three-point baseline uses $20{,}000$ pilot trials, with a Monte Carlo standard error of roughly $0.3$ percentage points, and the screening baseline the $50{,}000$ search trials, both on seed streams separate from the $100{,}000$ trials behind the power at $q^{\mathrm{cert}}$. The smallest per-cell values are therefore not precise to the digit shown.

Measured against the screening threshold instead, the sign reverses. Here $q^{\mathrm{cert}}\le q^{\mathrm{end}}$ in 89 of 90 cells, and final power exceeds the power attributed during screening in 88 cells, by a median of $0.9$ percentage points and at most $1.5$, with the two exceptions losing $1.1$ and $0.2$. This second comparison absorbs the planning reserve of Web Appendix~\ref{sec:alpha_plan}, which the staged refinement returns. Because it describes the candidate search rather than the certificate, only the comparison against the three-point rule isolates the price of the interval guarantee.

\begin{table}[H]
  \centering
  \caption{Post-selection Lipschitz certification of the AP designs, aggregated over the nine values of $\mathrm{ESS}_0 \in \{2,\dots,10\}$ for each $k$. $\mathrm{CERT}$ is the certified upper bound on $\sup_{u\in[-k,k]} \alpha_{\theta,q}(u)$. The power loss is the minimum power under the three-point rule of the simulation pilot minus the minimum power at $q^{\mathrm{cert}}$, in percentage points.}
  \label{tab:ap-cert-by-k}
  \small
  \setlength{\tabcolsep}{4pt}
  \begin{tabular}{rrrrrrrc}
    \toprule
    $k$ & Cells & \shortstack{$\min$\\$\mathrm{CERT}$} & \shortstack{$\max$\\$\mathrm{CERT}$} & \shortstack{mean power\\loss (pp)} & \shortstack{$\max$ power\\loss (pp)} & \shortstack{$\min$ final\\power} & \shortstack{all\\certified} \\
    \midrule
    0.1 & 9 & 0.0248 & 0.0250 & 1.5 & 2.2 & 0.806 & yes \\
    0.2 & 9 & 0.0245 & 0.0249 & 2.0 & 3.2 & 0.806 & yes \\
    0.3 & 9 & 0.0245 & 0.0250 & 1.6 & 2.5 & 0.802 & yes \\
    0.4 & 9 & 0.0236 & 0.0250 & 1.8 & 2.9 & 0.794 & yes \\
    0.5 & 9 & 0.0247 & 0.0250 & 1.8 & 2.8 & 0.800 & yes \\
    0.6 & 9 & 0.0248 & 0.0250 & 2.0 & 2.7 & 0.805 & yes \\
    0.7 & 9 & 0.0247 & 0.0250 & 2.3 & 3.3 & 0.803 & yes \\
    0.8 & 9 & 0.0248 & 0.0250 & 2.2 & 2.9 & 0.806 & yes \\
    0.9 & 9 & 0.0248 & 0.0250 & 2.4 & 3.6 & 0.802 & yes \\
    1.0 & 9 & 0.0247 & 0.0250 & 2.5 & 3.4 & 0.801 & yes \\
    \bottomrule
  \end{tabular}
\end{table}

{\footnotesize\setstretch{1}
\setlength{\tabcolsep}{3.5pt}
\begin{longtable}{rrrrrrrrrrr}
  \caption{Post-selection Lipschitz certification of all 90 AP designs with $k>0$ on the $k \times \mathrm{ESS}_0$ grid, with the selected $m_{0,i}$, $N_{\mathrm{init}}$ and $c$. $q^{\mathrm{end}}$ is the screening threshold, $q^{\mathrm{cert}}$ the certified threshold. Three-point power and loss as in Web Table~\ref{tab:ap-cert-by-k}. Thresholds are on the log-odds scale of the AP statistic.} \label{tab:ap-cert-full} \\
  \toprule
  $k$ & $\mathrm{ESS}_0$ & $m_{0,i}$ & $N_{\mathrm{init}}$ & $c$ & $q^{\mathrm{end}}$ & $q^{\mathrm{cert}}$ & $\mathrm{CERT}$ & three-point power & final power at $q^{\mathrm{cert}}$ & loss (pp) \\
  \midrule
  \endfirsthead
  \multicolumn{11}{l}{\textit{Web Table \ref{tab:ap-cert-full} continued}} \\
  \toprule
  $k$ & $\mathrm{ESS}_0$ & $m_{0,i}$ & $N_{\mathrm{init}}$ & $c$ & $q^{\mathrm{end}}$ & $q^{\mathrm{cert}}$ & $\mathrm{CERT}$ & three-point power & final power at $q^{\mathrm{cert}}$ & loss (pp) \\
  \midrule
  \endhead
  \midrule
  \multicolumn{11}{r}{\textit{Continued on the next page}} \\
  \endfoot
  \bottomrule
  \endlastfoot
  0.1 & 2 & -0.94 & 12 & 0.46 & 1.6253 & 1.5872 & 0.0249 & 0.828 & 0.811 & 1.7 \\
  0.1 & 3 & -1.04 & 40 & 0.77 & 2.3044 & 2.2853 & 0.0249 & 0.828 & 0.806 & 2.2 \\
  0.1 & 4 & -0.53 & 8 & 0.55 & 1.8381 & 1.7980 & 0.0249 & 0.833 & 0.813 & 2.0 \\
  0.1 & 5 & -0.37 & 18 & 0.60 & 2.0169 & 1.9980 & 0.0248 & 0.826 & 0.808 & 1.8 \\
  0.1 & 6 & -0.13 & 4 & 0.50 & 1.8657 & 1.8347 & 0.0248 & 0.833 & 0.816 & 1.7 \\
  0.1 & 7 & -0.63 & 24 & 0.89 & 2.3096 & 2.2650 & 0.0249 & 0.830 & 0.812 & 1.8 \\
  0.1 & 8 & -0.04 & 4 & 0.54 & 2.0664 & 2.0229 & 0.0250 & 0.829 & 0.813 & 1.6 \\
  0.1 & 9 & -0.10 & 14 & 0.65 & 2.3252 & 2.2884 & 0.0248 & 0.821 & 0.814 & 0.7 \\
  0.1 & 10 & 0.04 & 4 & 0.55 & 2.1975 & 2.1600 & 0.0248 & 0.819 & 0.815 & 0.4 \\
  0.2 & 2 & -0.74 & 36 & 0.46 & 1.7355 & 1.7050 & 0.0247 & 0.838 & 0.815 & 2.3 \\
  0.2 & 3 & -0.73 & 8 & 0.45 & 1.5506 & 1.5277 & 0.0248 & 0.825 & 0.811 & 1.4 \\
  0.2 & 4 & -0.36 & 42 & 0.51 & 1.8896 & 1.8498 & 0.0249 & 0.840 & 0.816 & 2.4 \\
  0.2 & 5 & -0.14 & 36 & 0.48 & 1.8519 & 1.8451 & 0.0248 & 0.838 & 0.806 & 3.2 \\
  0.2 & 6 & -0.72 & 32 & 0.61 & 1.7623 & 1.7332 & 0.0249 & 0.826 & 0.817 & 0.9 \\
  0.2 & 7 & -0.59 & 24 & 0.55 & 1.6367 & 1.5957 & 0.0248 & 0.832 & 0.817 & 1.5 \\
  0.2 & 8 & -0.62 & 40 & 0.68 & 1.8951 & 1.8507 & 0.0245 & 0.836 & 0.811 & 2.5 \\
  0.2 & 9 & -0.39 & 6 & 0.49 & 1.5574 & 1.5181 & 0.0246 & 0.837 & 0.817 & 2.0 \\
  0.2 & 10 & -0.38 & 16 & 0.53 & 1.6391 & 1.6167 & 0.0247 & 0.831 & 0.813 & 1.8 \\
  0.3 & 2 & 1.07 & 36 & 0.41 & 1.8046 & 1.7795 & 0.0250 & 0.827 & 0.808 & 1.9 \\
  0.3 & 3 & 1.33 & 36 & 0.34 & 1.6174 & 1.5876 & 0.0248 & 0.838 & 0.820 & 1.9 \\
  0.3 & 4 & 1.81 & 36 & 0.31 & 1.6303 & 1.6103 & 0.0250 & 0.827 & 0.816 & 1.2 \\
  0.3 & 5 & -0.58 & 18 & 0.39 & 1.3220 & 1.2977 & 0.0245 & 0.829 & 0.809 & 2.0 \\
  0.3 & 6 & 2.66 & 52 & 0.33 & 2.1085 & 2.0937 & 0.0248 & 0.821 & 0.813 & 0.8 \\
  0.3 & 7 & 2.01 & 72 & 0.54 & 3.6879 & 3.6503 & 0.0249 & 0.816 & 0.802 & 1.4 \\
  0.3 & 8 & 2.30 & 62 & 0.32 & 2.4183 & 2.3900 & 0.0249 & 0.836 & 0.811 & 2.5 \\
  0.3 & 9 & 2.79 & 58 & 0.27 & 2.2469 & 2.2106 & 0.0249 & 0.833 & 0.813 & 2.0 \\
  0.3 & 10 & 3.29 & 74 & 0.51 & 4.5128 & 4.4873 & 0.0247 & 0.815 & 0.808 & 0.7 \\
  0.4 & 2 & 0.97 & 24 & 0.34 & 1.5141 & 1.4799 & 0.0248 & 0.839 & 0.815 & 2.4 \\
  0.4 & 3 & 1.82 & 44 & 0.40 & 1.9726 & 1.9502 & 0.0249 & 0.821 & 0.808 & 1.3 \\
  0.4 & 4 & 2.13 & 46 & 0.37 & 2.0151 & 1.9980 & 0.0250 & 0.818 & 0.809 & 1.0 \\
  0.4 & 5 & 2.09 & 58 & 0.41 & 2.4001 & 2.3808 & 0.0247 & 0.833 & 0.804 & 2.9 \\
  0.4 & 6 & 2.55 & 58 & 0.35 & 2.2323 & 2.2029 & 0.0248 & 0.840 & 0.816 & 2.4 \\
  0.4 & 7 & 2.39 & 60 & 0.36 & 2.4932 & 2.5228 & 0.0236 & 0.821 & 0.794 & 2.8 \\
  0.4 & 8 & 3.03 & 76 & 1.61 & 12.1477 & 12.1273 & 0.0248 & 0.810 & 0.805 & 0.5 \\
  0.4 & 9 & 3.47 & 78 & 1.94 & 15.7831 & 15.6697 & 0.0249 & 0.826 & 0.807 & 1.9 \\
  0.4 & 10 & 3.83 & 64 & 0.28 & 2.4234 & 2.4022 & 0.0249 & 0.825 & 0.813 & 1.2 \\
  0.5 & 2 & 0.79 & 18 & 0.33 & 1.4456 & 1.4431 & 0.0249 & 0.827 & 0.800 & 2.8 \\
  0.5 & 3 & 2.20 & 10 & 0.27 & 1.3244 & 1.2981 & 0.0249 & 0.825 & 0.814 & 1.2 \\
  0.5 & 4 & 2.00 & 46 & 0.35 & 1.8647 & 1.8470 & 0.0249 & 0.826 & 0.812 & 1.5 \\
  0.5 & 5 & 2.53 & 78 & 1.56 & 9.0447 & 8.9933 & 0.0250 & 0.822 & 0.806 & 1.5 \\
  0.5 & 6 & 2.80 & 44 & 0.28 & 1.7990 & 1.7807 & 0.0250 & 0.835 & 0.813 & 2.2 \\
  0.5 & 7 & 3.12 & 40 & 0.23 & 1.5801 & 1.5650 & 0.0247 & 0.836 & 0.817 & 1.9 \\
  0.5 & 8 & 2.74 & 58 & 0.29 & 2.1955 & 2.1668 & 0.0250 & 0.823 & 0.811 & 1.1 \\
  0.5 & 9 & 3.16 & 78 & 1.11 & 9.0138 & 8.9338 & 0.0250 & 0.824 & 0.809 & 1.5 \\
  0.5 & 10 & 3.29 & 62 & 0.27 & 2.3694 & 2.3465 & 0.0250 & 0.837 & 0.815 & 2.2 \\
  0.6 & 2 & 1.05 & 32 & 0.37 & 1.6284 & 1.6183 & 0.0248 & 0.831 & 0.806 & 2.5 \\
  0.6 & 3 & 1.99 & 30 & 0.33 & 1.6406 & 1.6241 & 0.0250 & 0.820 & 0.805 & 1.5 \\
  0.6 & 4 & 2.18 & 36 & 0.30 & 1.6196 & 1.6023 & 0.0249 & 0.841 & 0.814 & 2.7 \\
  0.6 & 5 & 2.45 & 44 & 0.30 & 1.7781 & 1.7490 & 0.0250 & 0.831 & 0.813 & 1.8 \\
  0.6 & 6 & 3.08 & 80 & 1.69 & 10.7520 & 10.6524 & 0.0249 & 0.831 & 0.812 & 1.9 \\
  0.6 & 7 & 2.98 & 78 & 0.87 & 6.0832 & 6.0175 & 0.0248 & 0.834 & 0.808 & 2.6 \\
  0.6 & 8 & 3.02 & 80 & 1.73 & 13.0076 & 12.9068 & 0.0249 & 0.822 & 0.810 & 1.1 \\
  0.6 & 9 & 3.51 & 68 & 0.35 & 2.8501 & 2.8359 & 0.0248 & 0.823 & 0.805 & 1.8 \\
  0.6 & 10 & 3.44 & 54 & 0.22 & 1.9641 & 1.9476 & 0.0248 & 0.835 & 0.811 & 2.5 \\
  0.7 & 2 & 1.33 & 48 & 0.44 & 1.9595 & 1.9217 & 0.0249 & 0.831 & 0.810 & 2.1 \\
  0.7 & 3 & 1.92 & 18 & 0.29 & 1.4095 & 1.3885 & 0.0247 & 0.837 & 0.811 & 2.6 \\
  0.7 & 4 & 2.30 & 48 & 0.36 & 1.9348 & 1.9099 & 0.0250 & 0.844 & 0.811 & 3.3 \\
  0.7 & 5 & 2.56 & 52 & 0.34 & 1.9622 & 1.9474 & 0.0248 & 0.841 & 0.815 & 2.6 \\
  0.7 & 6 & 2.64 & 56 & 0.31 & 1.9601 & 1.9428 & 0.0249 & 0.836 & 0.818 & 1.9 \\
  0.7 & 7 & 2.81 & 62 & 0.32 & 2.2241 & 2.1753 & 0.0248 & 0.838 & 0.815 & 2.3 \\
  0.7 & 8 & 3.15 & 56 & 0.27 & 2.0424 & 2.0247 & 0.0249 & 0.837 & 0.814 & 2.3 \\
  0.7 & 9 & 3.21 & 78 & 1.74 & 14.1406 & 14.1050 & 0.0247 & 0.820 & 0.803 & 1.8 \\
  0.7 & 10 & 3.32 & 78 & 0.53 & 4.6660 & 4.6162 & 0.0249 & 0.828 & 0.812 & 1.7 \\
  0.8 & 2 & 1.34 & 32 & 0.36 & 1.5986 & 1.5714 & 0.0249 & 0.837 & 0.812 & 2.5 \\
  0.8 & 3 & 1.75 & 40 & 0.33 & 1.5660 & 1.5534 & 0.0250 & 0.848 & 0.818 & 2.9 \\
  0.8 & 4 & 2.30 & 56 & 0.39 & 2.0617 & 2.0256 & 0.0250 & 0.831 & 0.817 & 1.4 \\
  0.8 & 5 & 2.15 & 46 & 0.27 & 1.5219 & 1.5179 & 0.0249 & 0.832 & 0.816 & 1.6 \\
  0.8 & 6 & 3.02 & 40 & 0.24 & 1.5245 & 1.5118 & 0.0250 & 0.842 & 0.813 & 2.8 \\
  0.8 & 7 & 2.95 & 68 & 0.39 & 2.7055 & 2.6785 & 0.0248 & 0.827 & 0.810 & 1.7 \\
  0.8 & 8 & 3.24 & 56 & 0.26 & 1.9351 & 1.9192 & 0.0248 & 0.840 & 0.815 & 2.6 \\
  0.8 & 9 & 3.38 & 80 & 1.39 & 11.2535 & 11.2005 & 0.0249 & 0.833 & 0.806 & 2.7 \\
  0.8 & 10 & 3.20 & 46 & 0.18 & 1.5955 & 1.5864 & 0.0249 & 0.831 & 0.812 & 1.9 \\
  0.9 & 2 & 1.46 & 50 & 0.45 & 1.9743 & 1.9506 & 0.0250 & 0.838 & 0.811 & 2.7 \\
  0.9 & 3 & 1.82 & 28 & 0.31 & 1.5215 & 1.5134 & 0.0249 & 0.837 & 0.802 & 3.6 \\
  0.9 & 4 & 2.25 & 38 & 0.27 & 1.4281 & 1.4044 & 0.0248 & 0.851 & 0.823 & 2.7 \\
  0.9 & 5 & 2.76 & 62 & 0.39 & 2.2975 & 2.2747 & 0.0250 & 0.833 & 0.809 & 2.4 \\
  0.9 & 6 & 2.82 & 68 & 0.43 & 2.7428 & 2.7220 & 0.0248 & 0.826 & 0.806 & 2.1 \\
  0.9 & 7 & 2.97 & 64 & 0.33 & 2.2821 & 2.2588 & 0.0248 & 0.839 & 0.813 & 2.7 \\
  0.9 & 8 & 3.15 & 82 & 1.51 & 11.2739 & 11.2071 & 0.0248 & 0.838 & 0.812 & 2.7 \\
  0.9 & 9 & 3.18 & 58 & 0.25 & 2.0045 & 1.9953 & 0.0249 & 0.821 & 0.812 & 0.9 \\
  0.9 & 10 & 3.32 & 70 & 0.31 & 2.6688 & 2.6459 & 0.0248 & 0.828 & 0.811 & 1.7 \\
  1.0 & 2 & 1.32 & 56 & 0.46 & 2.0062 & 1.9768 & 0.0248 & 0.833 & 0.814 & 1.9 \\
  1.0 & 3 & 1.66 & 56 & 0.38 & 1.8210 & 1.7832 & 0.0247 & 0.846 & 0.812 & 3.4 \\
  1.0 & 4 & 2.33 & 58 & 0.40 & 2.1271 & 2.1113 & 0.0248 & 0.837 & 0.808 & 2.9 \\
  1.0 & 5 & 2.93 & 38 & 0.24 & 1.3498 & 1.3335 & 0.0249 & 0.833 & 0.816 & 1.7 \\
  1.0 & 6 & 2.70 & 48 & 0.26 & 1.6530 & 1.6383 & 0.0249 & 0.842 & 0.811 & 3.1 \\
  1.0 & 7 & 3.12 & 74 & 0.51 & 3.5386 & 3.5327 & 0.0250 & 0.823 & 0.801 & 2.2 \\
  1.0 & 8 & 3.05 & 76 & 0.45 & 3.3534 & 3.3202 & 0.0250 & 0.826 & 0.805 & 2.1 \\
  1.0 & 9 & 3.13 & 22 & 0.14 & 1.1442 & 1.1286 & 0.0250 & 0.831 & 0.811 & 2.0 \\
  1.0 & 10 & 3.56 & 68 & 0.27 & 2.2946 & 2.2735 & 0.0249 & 0.843 & 0.815 & 2.8 \\
\end{longtable}
}

\subsection{Realized Patient Benefit in an Optimized Design}
\label{sec:inferior_allocation}

\begin{figure}[H]
    \centering
    \includegraphics[width=\textwidth]{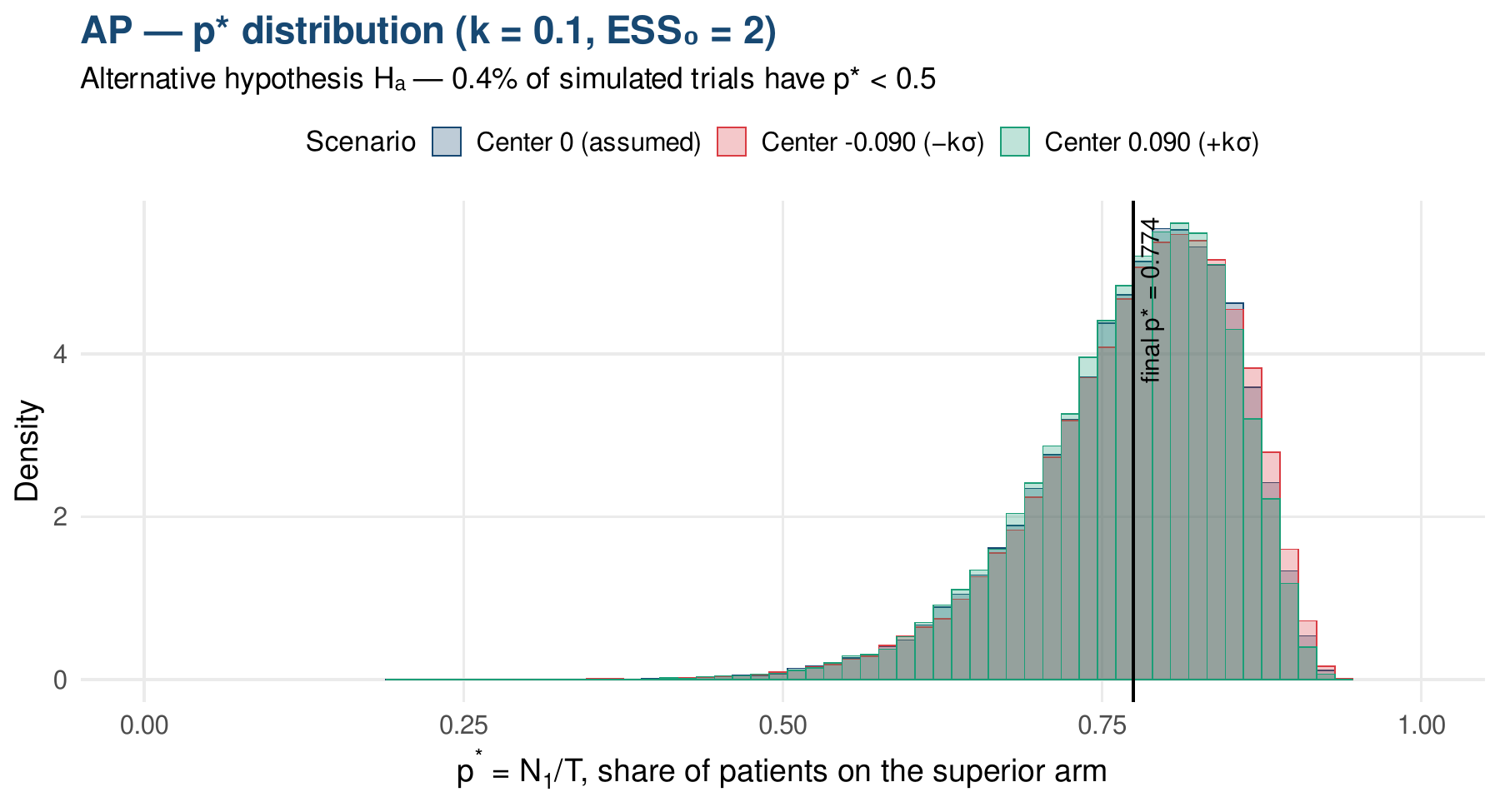}
    \caption{Distribution of the realized proportion $P^*_T$ allocated to the superior arm for an optimized AP design with $k=0.1$ and $\mathrm{ESS}_0=2$ under alternative scenarios centered at $-k\sigma$, $0$, and $+k\sigma$, based on 50{,}000 simulated trials per scenario.}
    \label{fig:inferior_allocation}
\end{figure}

Web Figure~\ref{fig:inferior_allocation} shows the distribution of the realized proportion $P^*_T$ allocated to the superior arm for one optimized AP design at $k=0.1$ and $\mathrm{ESS}_0=2$. Despite an expected patient benefit of $\bar p^*=0.774$, individual trials can allocate fewer than half of the patients to the superior arm. In this example, only $0.4\%$ of simulated trials did so.

\clearpage
\titleformat{\section}[block]{\normalfont\Large\bfseries\setstretch{1}\raggedright}{\thesection}{0.5em}{}
\setstretch{1}

\end{document}